\documentclass[twocolumn]{aastex701}

\usepackage{amsmath}
\usepackage{colortbl}
\usepackage{enumitem}
\setlist{leftmargin=*}   %
\graphicspath{{figures/}}

\newcommand{\grbA}{GRB~251115A}
\newcommand{\grbB}{GRB~251214B}

\shorttitle{GRB 251115A / GRB 251214B}
\shortauthors{Veres et al.}

\defcitealias{Buccellato2026}{B26}

\usepackage{xcolor}

\begin{document}

\newcommand{\given}{\,\vert\,}

\title{
A Gravitationally Lensed Gamma-Ray Burst Pair Observed with Fermi and Swift }

\author[orcid=0000-0002-2149-9846,gname=P\'eter,sname=Veres]{P\'eter Veres}
\affiliation{Department of Space Science, University of Alabama in Huntsville, Huntsville, AL 35899, USA}
\affiliation{Center for Space Plasma and Aeronomic Research, University of Alabama in Huntsville, Huntsville, AL 35899, USA}
\email{peter.veres@uah.edu}

\author[orcid=0000-0002-0173-6453,gname=Nissim,sname=Fraija]{Nissim Fraija}
\affiliation{Instituto de Astronom\'ia, Universidad Nacional Aut\'onoma de M\'exico, Circuito Exterior, C.U., A. Postal 70-264, 04510, CDMX, Mexico}
\email{nifraija@astro.unam.mx}

\author[orcid=0000-0002-0587-7042,gname=Adam,sname=Goldstein]{Adam Goldstein}
\affiliation{Science and Technology Institute, Universities Space Research Association, Huntsville, AL 35805, USA}
\email{AGoldstein@usra.edu}

\author[orcid=0000-0002-2942-3379,gname=Eric,sname=Burns]{Eric Burns}
\affiliation{Department of Physics \& Astronomy, Louisiana State University, Baton Rouge, LA 70803, USA}
\email{ericburns@lsu.edu}

\author[orcid=0000-0002-5814-4061,gname={V. Ashley},sname=Villar]{V. Ashley Villar}
\affiliation{Center for Astrophysics $|$ Harvard \& Smithsonian, 60 Garden Street, Cambridge, MA 02138, USA}
\email{ashleyvillar@cfa.harvard.edu}

\author[orcid=0000-0002-0216-3415,gname=Rosa Leticia,sname=Becerra]{Rosa Leticia Becerra}
\affiliation{Instituto de Astronom\'ia, Universidad Nacional Aut\'onoma de M\'exico, Circuito Exterior, C.U., A. Postal 70-264, 04510, CDMX, Mexico}
\email{rbecerra@astro.unam.mx}

\author[orcid=0009-0005-4754-8836,gname=Thomas,sname=Freeman]{Thomas Freeman}
\affiliation{Department of Space Science, University of Alabama in Huntsville, Huntsville, AL 35899, USA}
\email{trf0011@uah.edu}

\author[orcid=0000-0003-2105-7711,gname={Michael S.},sname=Briggs]{Michael S. Briggs}
\affiliation{Department of Space Science, University of Alabama in Huntsville, Huntsville, AL 35899, USA}
\affiliation{Center for Space Plasma and Aeronomic Research, University of Alabama in Huntsville, Huntsville, AL 35899, USA}
\email{briggsms@uah.edu}

\author[orcid=0009-0009-8068-6324,gname=Angus,sname=Jameson]{Angus Jameson}
\affiliation{Department of Space Science, University of Alabama in Huntsville, Huntsville, AL 35899, USA}
\email{abj0023@uah.edu}

\author[orcid=0009-0000-0365-5940,gname=Marianna,sname={Daf\v{c}\'ikov\'a}]{Marianna Daf\v{c}\'ikov\'a}
\affiliation{Department of Theoretical Physics and Astrophysics, Faculty of Science, Masaryk University, Kotl\'a\v{r}sk\'a 2, Brno 611 37, Czech Republic}
\email{mdafcikova@mail.muni.cz}

\author[orcid=0000-0002-4593-0792,gname=Oindabi,sname=Mukherjee]{Oindabi Mukherjee}
\affiliation{Science and Technology Institute, Universities Space Research Association, Huntsville, AL 35805, USA}
\email{omukherjee@usra.edu}

\author[orcid=0000-0001-7916-2923,gname={P. Narayana},sname=Bhat]{P. Narayana Bhat}
\affiliation{Center for Space Plasma and Aeronomic Research, University of Alabama in Huntsville, Huntsville, AL 35899, USA}
\email{bhatn@uah.edu}

\begin{abstract} 
{GRB 251115A and GRB 251214B, two long gamma-ray bursts (GRBs) 29.23~days apart, appear to be two manifestations of one burst, strongly lensed by a galaxy at photometric redshift $z_{\rm phot}\approx0.70$. C. Buccellato found the pair in an AI-assisted search. We test the lensing hypothesis with data from the Fermi Gamma-ray Burst Monitor (GBM) and the Swift Burst Alert Telescope (BAT). Both lightcurves show a broad first episode with a shoulder, a sharp second pulse and a soft tail. A single four-pulse shape, scaled in amplitude, describes both bursts better than two independent shapes, with a Bayes factor of $\ln{\rm BF}=+29.6$, or odds of $\approx10^{13}$:1, ``very strong evidence'' in everyday parlance. The afterglow of GRB 251214B lies only $2'$ from the center of the Fermi Large Area Telescope (LAT) error circle of GRB 251115A. An unrelated burst would match the lightcurve, spectrum, position and time this well with a probability of only $(0.7$--$1.6)\times10^{-11}$ ($6.6$--$6.8\sigma$); after accounting for a search of the GBM and Swift catalogs, the significance is $\approx5\sigma$. GRB 251115A, the first image, is $3.14^{+0.26}_{-0.23}$ times brighter than the second, with no significant dependence on energy. The time delay is  measured to $\pm0.010$~s (statistical) and $\pm0.03$~s (systematic). Empirical relations and the ultraviolet detection of the afterglow suggest a source redshift of $z\approx2.5$. An elliptical lens with an Einstein radius of $\approx0.7''$, typical of a massive galaxy, reproduces the delay and the flux ratio, and predicts the first image $\approx0.9''$ from the galaxy center. Rubin images taken before the bursts show a faint blue source near this position, which may be the lensed host galaxy of the GRB. With burst and lens positions measured to $\sim0.005''$ and spectroscopic redshifts, the delay could yield the Hubble constant to $\approx4$--16\%.} 
\end{abstract}


\section{Introduction} \label{sec:intro}
\begin{figure*}
\plotone{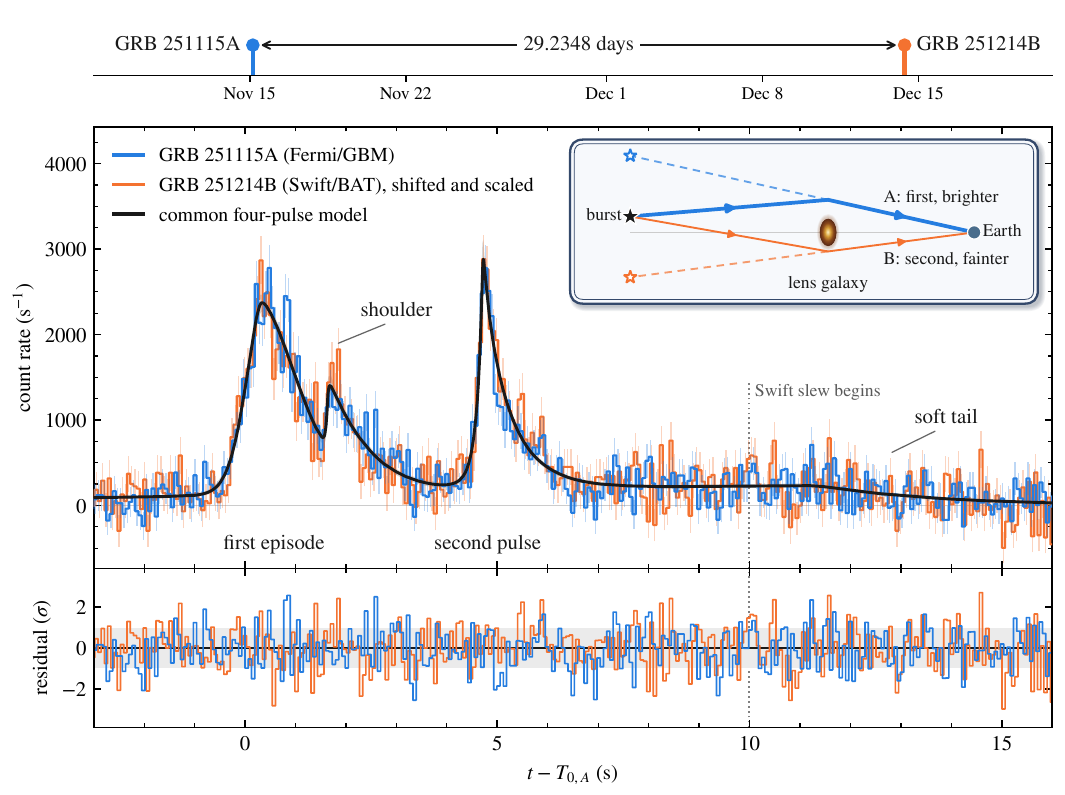}
\caption{{The same gamma-ray burst seen two times.} {The Fermi/GBM lightcurve of \grbA{} (blue) and the Swift/BAT lightcurve of
\grbB{} (orange). \grbB{} is shifted in time and scaled in rates. Black: the common shape of four pulses fitted to both
bursts (Section~\ref{sec:bayes}).} {Inset: lens illustration; the light of \grbB{} passes closer to the galaxy and arrives second. Dashed: apparent image directions. Line-of-sight distances are to scale (comoving, $z_{\rm L}=0.70$, $z_{\rm S}=2.6$ as in the lens fit, Section~\ref{sec:lens}); angles  exaggerated.} \label{fig:showcase}}
\end{figure*}

Strong gravitational lensing of gamma-ray bursts (GRBs) was predicted soon
after GRBs were proposed to be cosmological
\citep{Paczynski1986,Mao1992}.
{A galaxy can produce multiple images of a GRB with angular
separations of order $1''$ and delays of days to months} \citep{Mao1992,Oguri2019}.
{Gamma-ray monitors cannot resolve the images on the sky but may
record them as separate bursts} \citep{Ahlgren2020,Levan2025}.
{In geometric optics, lensing is energy independent. If both sight lines
sample the same emission from a compact source and differential
propagation effects are negligible, the gamma-ray lightcurves and
spectra should have exactly the same shape, except a scaling factor} \citep{Oguri2019,Levan2025}.

Early searches in the BATSE data
\citep{Nemiroff1994,Marani1999}
{found no convincing lensed pair. Searches with Konus-Wind and
the Interplanetary Network} \citep{Hurley2019}, {with the Fermi
Gamma-ray Burst Monitor (GBM)} \citep{Veres2009,Ahlgren2020},
{reached similar conclusions.}
A search for GRBs behind galaxy clusters found  candidates that may be magnified, but no confirmed multiple images \citep{Ryczanowski2026}.
\citet{Hurley2019} limit the lensing optical depth of GRBs to $<0.0033$ or
fewer than about 1 in 300 GRBs are strongly lensed.
{Millilensing candidates with delays of seconds, where the lensing mass is $\sim10^6M_\odot$ have been
reported within individual bursts} \citep[e.g.,][]{Paynter2021,Veres2021}.
\citet{Bloom2022} considered whether lensing by a compact object in our Galaxy could have amplified the exceptionally bright GRB~221009A.
{For a recent review, see} \citet{Levan2025}.

{The difficulty in identifying lensed GRBs is that unrelated GRBs with smooth pulses can look alike, especially at low signal-to-noise ratios. A more stringent test is whether one delay and flux ratio reproduce the timing, pulse widths, and relative
amplitudes of several features across energy bands.}

The pair \grbA{}/\grbB{} was identified by C. Buccellato in an AI-assisted, blind search of the Fermi and Swift catalogs for bursts with consistent positions and similar lightcurves. The initial report on the Skydex platform \citep{skydex508,xpost} described a delay of 29.2~d, a count ratio of about 2.6, and a candidate lens galaxy near the afterglow of \grbB{} {(see also \citealt{Buccellato2026}, hereafter \citetalias{Buccellato2026})}. The lightcurve morphology  of {both bursts shows a broad first pulse with a shoulder at its decay, followed by a sharp second pulse, and a soft tail (Figure~\ref{fig:showcase}).}

{We independently compare the localizations, lightcurves, and spectra (Section~\ref{sec:obs}), fit lensed and unlensed pulse models (Section~\ref{sec:bayes}), and assess the probability of a chance match and the posterior probability of lensing (Section~\ref{sec:sig}). We then test whether the candidate galaxy can account for the delay and flux ratio (Section~\ref{sec:lens}) and discuss the implications for the source and lens (Section~\ref{sec:impl}).}

We emphasize the difference between the count-rate lightcurves and the flux lightcurves.
Because the two bursts were recorded by different detectors at different times, their count-rate
lightcurves 
need not have the same amplitude even if they are identical GRBs. The photon-flux lightcurves account for the spacecraft responses and measure the physical flux of the GRBs. 
\emph{We therefore
measure the flux ratio of the lens {from the photon-flux lightcurves and spectra of GBM and BAT (Section~\ref{sec:specratio})}. We measure the time delay using the count
rates, which keep the full time resolution of the data %
(Section~\ref{sec:bcat}).}

Throughout, we adopt the flat $\Lambda$CDM cosmology of
\citet{Planck2020VI}, with $H_0=67.4$~km~s$^{-1}$~Mpc$^{-1}$ and
$\Omega_m=0.315$, and the usual physical constant notations in cgs.
{We call the echoes of a lensed GRB ``images'', as is usual in lensing, even though gamma-ray detectors do not form images.
For brevity, we occasionally write A for \grbA{} and B for \grbB{}.}

\section{Observations and data analysis} \label{sec:obs}
\subsection{GRB 251115A}

Fermi-GBM triggered on \grbA{} at {$T_{0,A}=$ 03:20:02.667~UT on 2025 November 15} (trigger bn251115139) \citep{GCN42692,GCN42792}. The GBM duration is $T_{90}=12.8\pm1.6$~s (50--300~keV) and the 10--1000~keV fluence is $(3.62\pm0.04)\times10^{-6}$~erg~cm$^{-2}$. {For a redshift of $z=2.6$ (Section~\ref{sec:z}), the isotropic-equivalent energy is $E_{\rm iso}=(7.0\pm0.4)\times10^{52}$~erg (rest-frame 1--$10^4$~keV, from the joint Band fit in Table~\ref{tab:pulsespec}; not corrected for the lensing magnification).} {The Fermi Large Area Telescope (LAT) localized \grbA{} to} $(\mathrm{RA},\mathrm{Dec})=(330.18^\circ,-9.18^\circ)$ {(J2000), with a 90\% statistical error radius of $0.36^\circ$} \citep{GCN42696}. {Figure~\ref{fig:xrt} shows the LAT lightcurve.}

{LAT detected significant high-energy emission temporally associated with the GBM trigger with photon flux above 100~MeV  $(1.04\pm0.34)\times10^{-5}$~photons~cm$^{-2}$~s$^{-1}$, and photon  index of $-2.5\pm0.4$ ($dN/dE\propto E^\Gamma$) \citep{GCN42696}.}

Swift did not trigger on \grbA{}; however, the Swift X-Ray Telescope (XRT) tiled the LAT region from $T_{0,A}+35.6$ to $T_{0,A}+80.1$~ks. XRT identified 6 possible counterparts, but none showed significant fading \citep{GCN42733}.
Based on their location, source~4 (observed 0.3--10~keV XRT flux $(3.6^{+1.6}_{-1.2})\times10^{-13}$~erg~cm$^{-2}$~s$^{-1}$) is the only possible X-ray counterpart of \grbA{} consistent with the candidate lens galaxy (Figure~\ref{fig:loc}), and we will consider it as the tentative afterglow. A month later the X-ray flux from the afterglow measurement of \grbB{}  was lower, which tentatively points to fading of source 4 (Section~\ref{sec:agA}). We note that only one tile (1.1~ks, from $T_{0,A}+35.6$ to $T_{0,A}+36.7$~ks) covers source~4.

The Swift Ultraviolet/Optical Telescope (UVOT) $u$-band image shows a faint excess near the galaxy \citepalias{Buccellato2026}, which we analyze in Section~\ref{sec:uvotA}. MASTER-OAFA observed the GBM error box from 80~s after the trigger (unfiltered limit 18.6~mag) \citep{GCN42694}. {These early limits do not constrain the afterglow: on the MASTER coverage map\footnote{\url{https://master.sai.msu.ru/site/master2/observ.php?id=3042754}} the position of the candidate lens galaxy lies at the very edge of the first field.} 

\subsection{GRB 251214B}

GBM triggered on \grbB{} at {$T_{0,B}=$ 09:02:18.028~UT on 2025 December 14} (bn251214377) \citep{GCN43088,GCN43120}. {The GBM duration is} $T_{90}=15.4\pm4.1$~s {(50--300~keV) and the 10--1000~keV fluence is} $(8.1\pm0.3)\times10^{-7}$~erg~cm$^{-2}$. {With the same assumptions as for \grbA{}, $E_{\rm iso}=(2.2\pm0.2)\times10^{52}$~erg.} Swift-BAT also triggered on the burst (trigger 1423875) \citep{GCN43089,GCN43129}. The BAT duration is $T_{90}=9.38\pm0.73$~s (15--350~keV). The burst was independently detected by GECAM-B with $T_{90}=17.7^{+1.8}_{-1.2}$~s \citep{GCN43113}. 

Both XRT and UVOT detected the afterglow. {The refined UVOT position is} $(\mathrm{RA},\mathrm{Dec})=(330.21053^\circ,-9.16290^\circ)$ {(J2000), with a 90\% error radius of $0.43''$} \citep{GCN43105}. {The XRT photon-counting spectrum shows absorption in excess of the Galactic column density ($N_{\rm H,Gal}=4.0\times10^{20}$~cm$^{-2}$). For an absorber at $z=0$, the excess is $N_{\rm H,excess}=1.2^{+0.7}_{-0.6}\times10^{21}$~cm$^{-2}$} \citep{GCN43112}. {After $T_{0,B}=400$~s, a fit to the 0.3--10~keV Swift/XRT lightcurve} \citep{Evans2007} {gives $F_{\rm X}\propto t^{-\alpha_{\rm X}}$ with $\alpha_{\rm X}=1.24\pm0.05$ (Figure~\ref{fig:xrt}).}

{The optical counterpart of \grbB{} was detected by Swift/UVOT at 64~s after the BAT trigger ($white=17.21\pm0.03$), with detections in the $u$, $b$, and $v$ filters and upper limits in the three ultraviolet filters \citep{GCN43105}. Ground-based follow-up began approximately 10~min after the trigger with SVOM/C-GFT and continued with MASTER, Xinglong, LCO, DFOT, and Abastumani \citep{GCN43093,GCN43095,GCN43097,GCN43123,GCN43100,GCN43124}. Multiband Mephisto observations suggested a red afterglow ($g-z\approx2.5$~mag) \citep{GCN43134}.}
{Late-time COLIBR\'I observations at 16.5--18.3~h revealed significant contamination from the underlying galaxy, with the afterglow clearly detected above the galaxy contribution only in the $g$ band ($g=22.97\pm0.21$ for the combined emission). Comparison with the early C-GFT observations implied a temporal decay index of $\alpha_g\gtrsim1.08$ \citep{GCN43093,GCN43103}.}
{The galaxy at the afterglow position has a photometric redshift of}
$z_{\rm phot}=0.70\pm0.07$
\citep{GCN43103,GCN43123}.
{VLT/X-shooter spectroscopy showed a red continuum without
clear emission lines} \citep{GCN43131}.

\subsection{GBM data and detector selection} \label{sec:data}

We analyze the GBM data with the Gamma-ray Data Tools
\citep[\texttt{GDT};][]{GDT}.
We use time-tagged event (\texttt{TTE}) data for the lightcurves and spectra,
measuring time from each GBM trigger. For timing we use sodium iodide (NaI) detectors
\texttt{n6}, \texttt{n7}, and \texttt{n8} for \grbA{} and \texttt{n3} and \texttt{n4} for \grbB{}, all at incidence angles
below $60^\circ$ at trigger time. We include the bismuth
germanate (BGO) detectors in the spectral fits to extend the energy
coverage. Figure~\ref{fig:lc} shows the NaI and BGO lightcurves.

\subsection{Localization } \label{sec:loc}

\begin{figure*}
\plotone{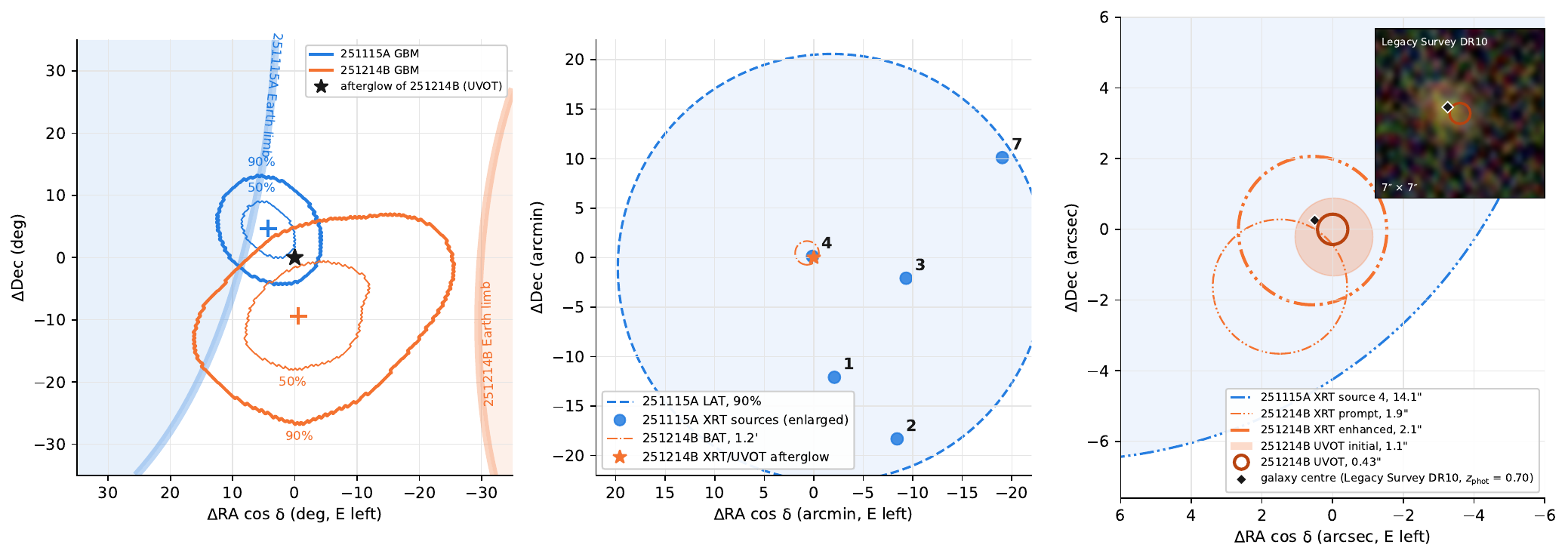}
\caption{Localizations of \grbA{} (blue) and \grbB{} (orange); the line style
identifies the instrument. Left: GBM localizations. Middle: LAT 90\% circle
of \grbA{} (dashed), Swift/XRT sources of \grbA{} (filled, enlarged), and
the refined BAT position of \grbB{} (dash-dot). Right: XRT source~4 of
\grbA{}, the prompt and enhanced XRT positions of \grbB{}, the initial
(filled) and refined (dark-orange circle) UVOT positions of \grbB{}, and
the center of the galaxy from Legacy Survey DR10 (black diamond).
Inset: Legacy Survey DR10 $g,r,z$ image.
\label{fig:loc}}
\end{figure*}

{The UVOT afterglow position of \grbB{}} \citep{GCN43105}
{lies within both GBM 90\% credible regions (Figure~\ref{fig:loc})
and only $2.1'$ from the center of the LAT localization of \grbA{}}
\citep{GCN42696}.
{It is $10.8''$ from the centroid of XRT source~4, within its
$14.1''$ error radius (90\% confidence)} \citep{GCN42733}.

\subsection{Lightcurves and cross-correlation} \label{sec:lc}

{We cross-correlate the background-subtracted 8--900~keV NaI lightcurves at the three resolutions in Table~\ref{tab:ccf}. We maximize the Pearson correlation coefficient $r_{\rm P}$ over $[-3,20]$~s relative to the trigger of \grbA{}, scanning lags $\tau$ from $-3$ to $+3$~s in 16~ms steps. A positive lag shifts \grbB{} to later times.}

\begin{figure*}
\gridline{\fig{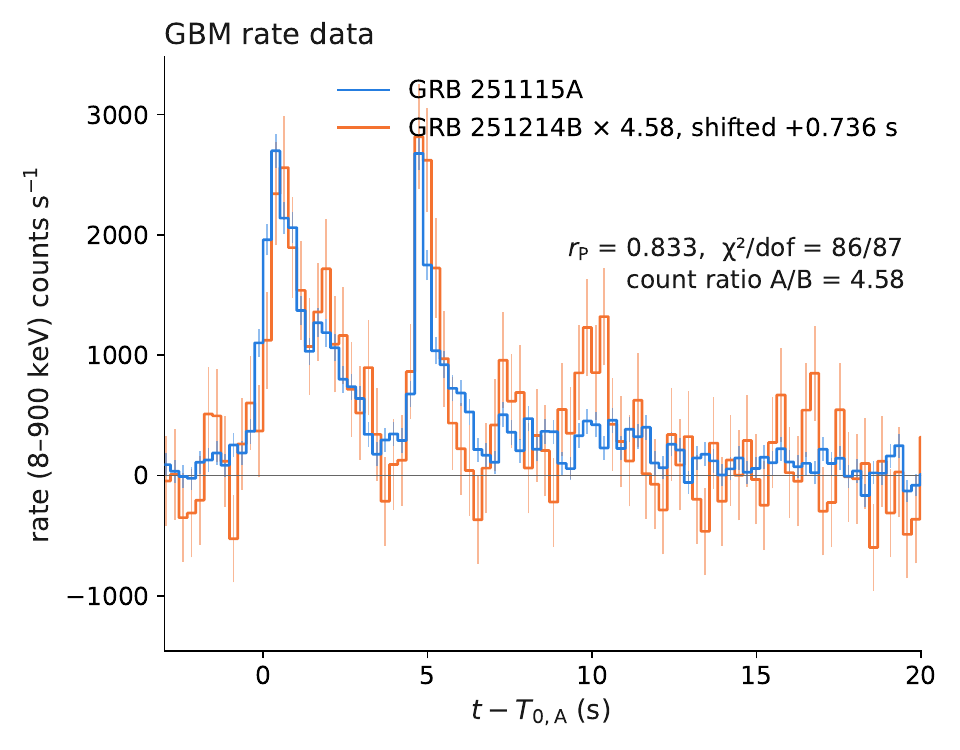}{0.33\textwidth}{(a)}
          \fig{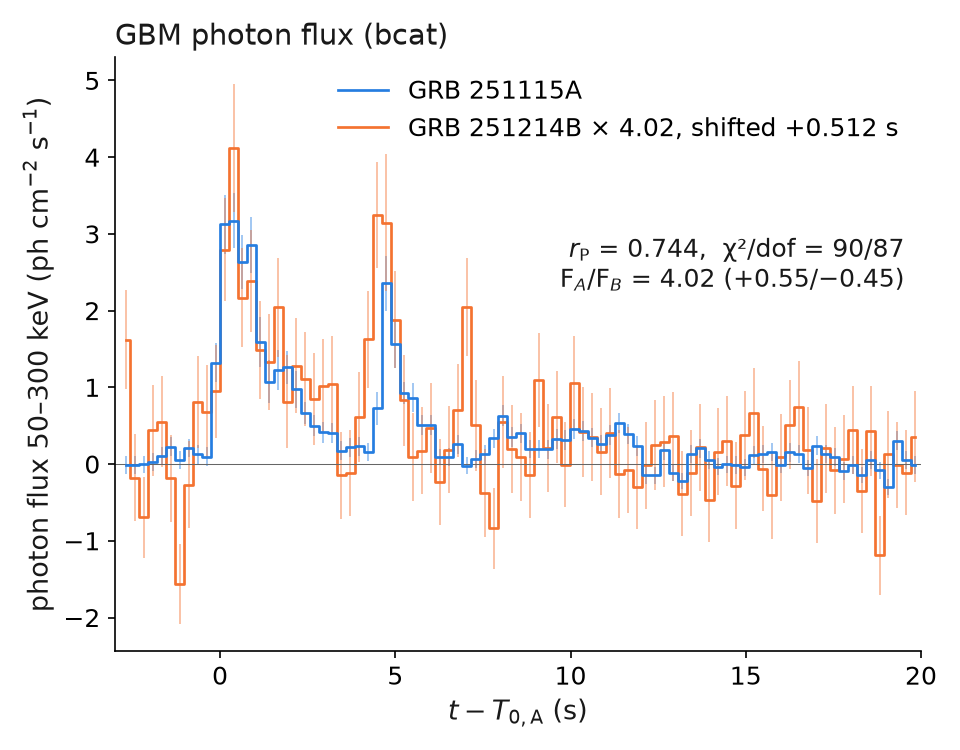}{0.33\textwidth}{(b)}
          \fig{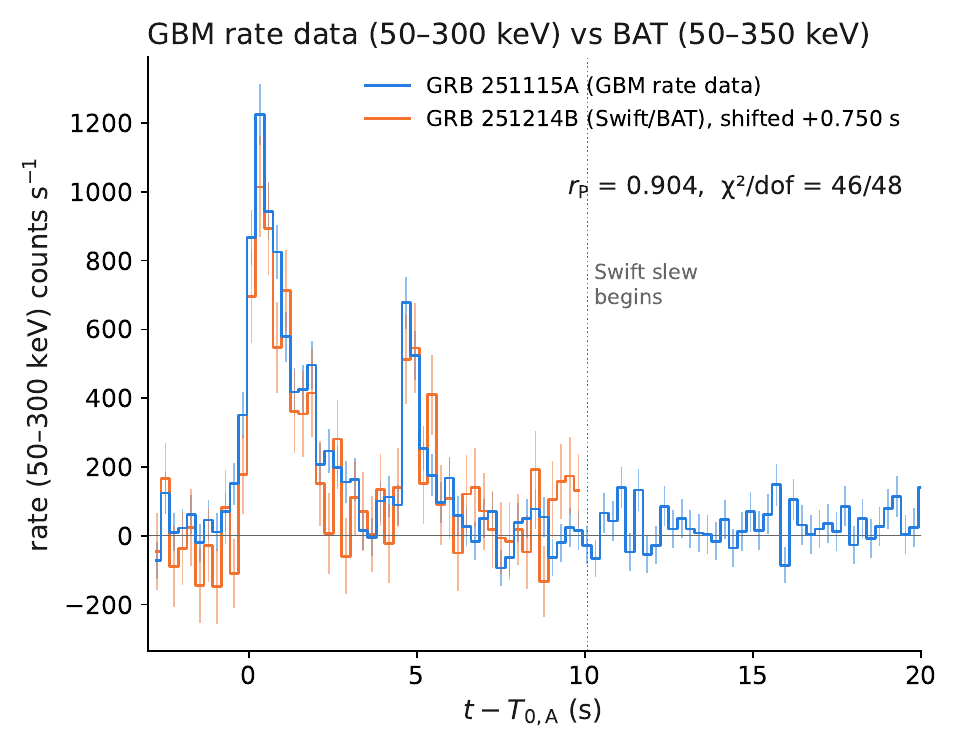}{0.33\textwidth}{(c)}}
\caption{The lightcurves of the two bursts at 256~ms. \grbB{} (orange)
is shifted by the best cross-correlation lag and multiplied by the
fitted ratio. (a) GBM rate data: background-subtracted NaI counts.
(b) GBM photon flux (BCAT): burst-catalog photon flux in 50--300~keV,
unfolded through the response of each burst. (c) GBM rate data of
\grbA{} (50--300~keV) and the Swift/BAT lightcurve of \grbB{}
(50--350~keV). {The BAT data are used up to the start of the Swift slew (dotted).}
\label{fig:match}\label{fig:bcat256}\label{fig:bat}}
\end{figure*}

{We also compute $\chi^2$ for the scaled count-rate model $C_{\rm B}(t-\tau)=R_{\rm C}\,C_{\rm A}(t)$, including uncertainties in the counts and background. Table~\ref{tab:ccf} gives the count ratio $1/R_{\rm C}$. At all three resolutions, a shift of about $+0.7$~s and a constant rescaling bring the lightcurves into agreement (Figures~\ref{fig:match}a and~\ref{fig:ccf}). The lag agrees with that used by} \citet{skydex508}.

{We calculate the minimum variability timescales
(MVTs)} \citep{Golkhou2014,Golkhou2015,Bala2026}
{of $0.124\pm0.038$~s for \grbA{} and $0.292\pm0.100$~s for
\grbB{}. We scaled the signal of \grbA{} by the ratio of the net counts of the two bursts, and added Poisson noise. This gives a simulated MVT 68\% interval of}
0.06--0.35~s. This is in line with the MVT of \grbB{},
so their difference can be explained by its lower signal-to-noise ratio, and it is consistent with the lensing scenario.

The spectral lags between 15--25 and 50--100~keV, from the cross-correlation of the lightcurves, agree between the two images, as lensing requires: $114\pm48$~ms (\grbA{}) and $100\pm64$~ms (\grbB{}).

\begin{deluxetable}{lcccc}
\tablecaption{GBM cross-correlation,  8--900~keV \label{tab:ccf}}
\tablehead{\colhead{Bin} & \colhead{Lag (s)} & \colhead{$r_{\rm P}$} & \colhead{$\chi^2$/dof} & \colhead{$C_{\rm A}/C_{\rm B}$}}
\startdata
64~ms    & $0.69\pm0.09$ & 0.61 & 342/356 & $4.9\pm0.4$ \\
128~ms   & $0.69\pm0.05$ & 0.74 & 165/177 & $4.6\pm0.3$ \\
256~ms   & $0.71\pm0.10$ & 0.83 & 86/87 & $4.6\pm0.3$ \\
\enddata
\tablecomments{$C_{\rm A}/C_{\rm B}$ is a count ratio between different detector sets (Section~\ref{sec:bcat}).}
\end{deluxetable}

\begin{figure*}
\gridline{\fig{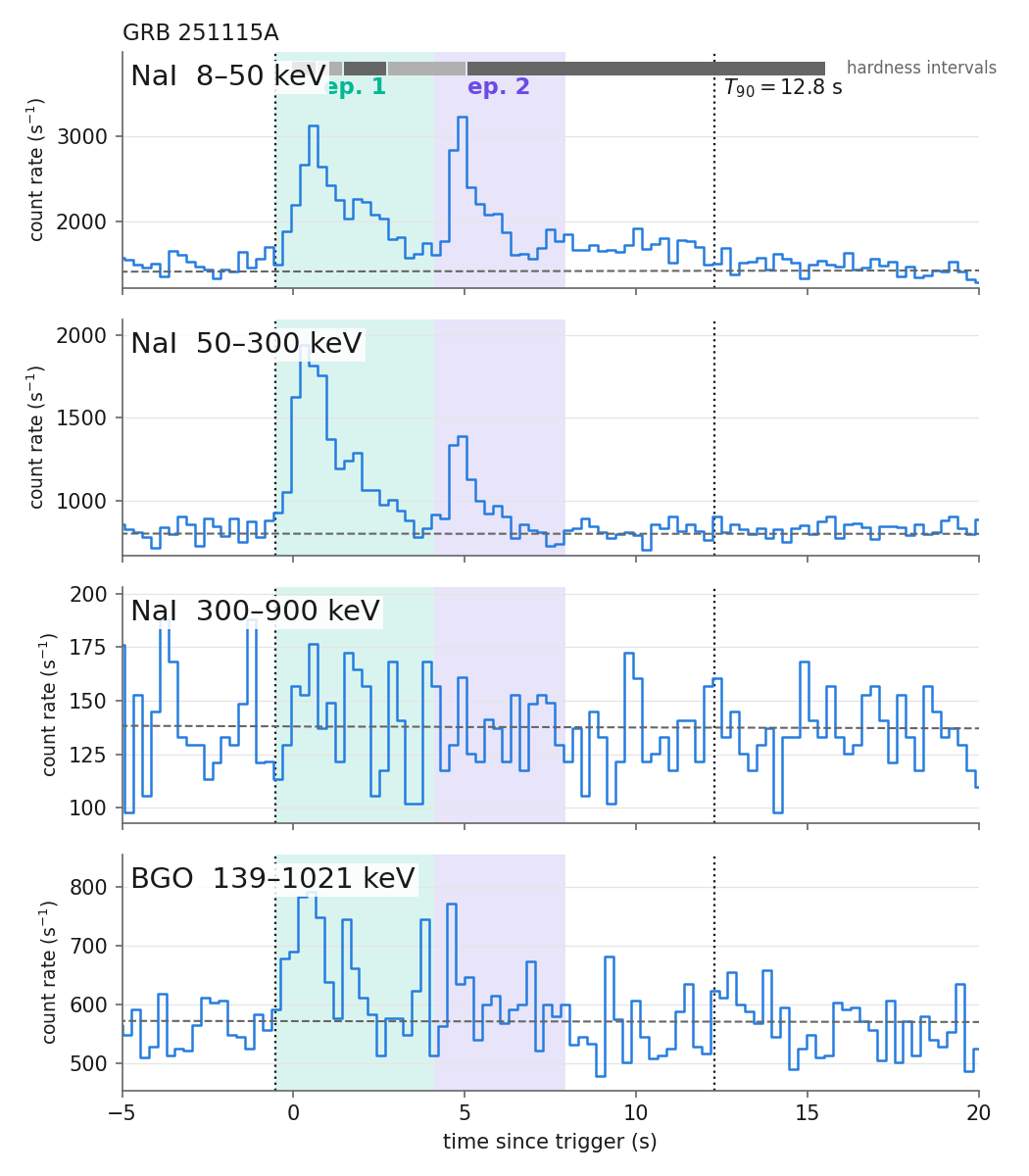}{0.33\textwidth}{(a) \grbA{}}
          \fig{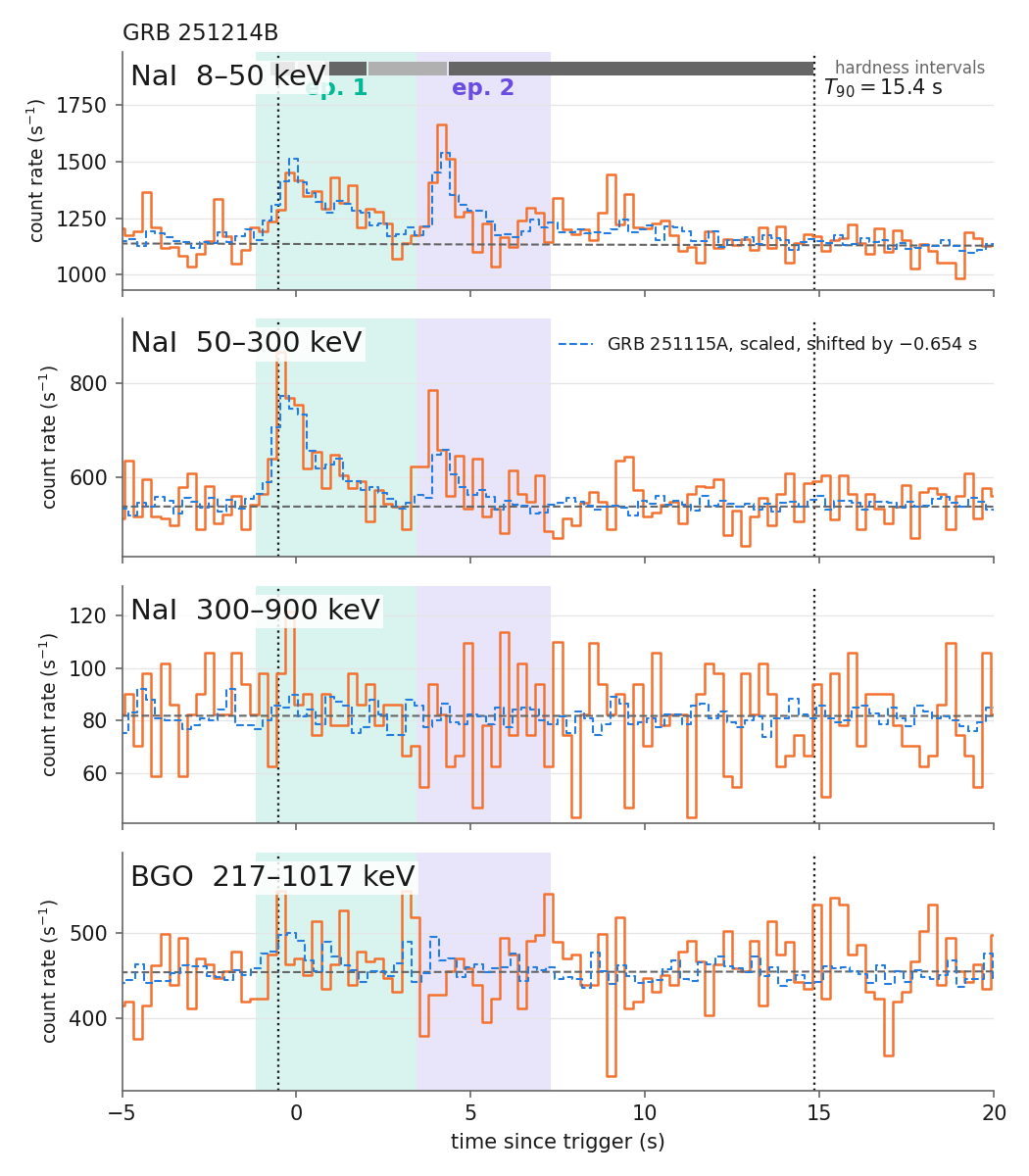}{0.33\textwidth}{(b) \grbB{}}
          \fig{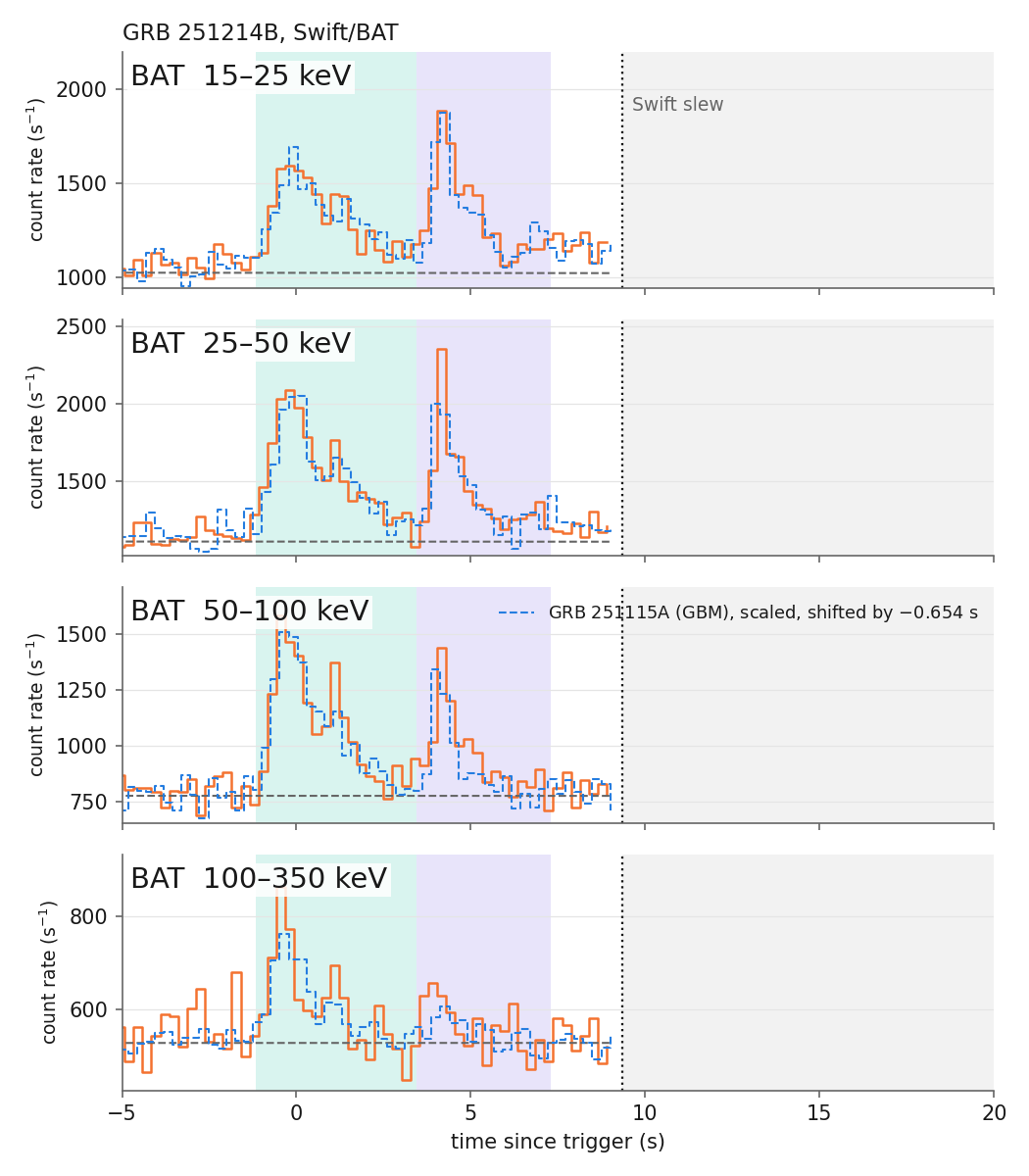}{0.33\textwidth}{{(c) \grbB{}, Swift/BAT}}}
\caption{GBM lightcurves (256~ms) in three NaI bands and in BGO up to 1~MeV for \grbA{} and \grbB{}; dashed: background model. Shaded: the two emission episodes used for the pulse spectra (Table~\ref{tab:pulsespec}; moved {0.654}~s earlier for \grbB{}); bars at the top: {the intervals of the hardness-ratio test (Section~\ref{sec:hr})}{; dotted lines: start and end of $T_{90}$}.
{(c) Swift/BAT energy resolved lightcurves of \grbB{}.} {Blue dashed in (b){ and (c)}: \grbA{} shifted and scaled.}
\label{fig:lc}} 
\end{figure*}

\subsubsection{Swift/BAT lightcurve of \grbB{}} \label{sec:bat}

For \grbB{}, BAT provides a higher signal-to-noise lightcurve than GBM. We use the mask-weighted 64~ms BAT lightcurve up to the slew, 9.3~s after {the GBM} trigger.  The Swift clock drifts with respect to UTC; we correct the BAT times with the UTC correction factor given in the FITS header (UTCF $=-36.859$~s, including 5 leap seconds). We then add 18.2 ms (light-travel delay) to align it to Fermi. In Figure~\ref{fig:match}c, the BAT lightcurve, shifted by $+0.750$~s and rescaled, reproduces both the shoulder and the sharp second pulse of \grbA{}. Using cross-correlation, from $-3$~s relative to the trigger of \grbA{} to the end of the pre-slew data, we find a correlation coefficient $r_{\rm P}=0.90$ and $\chi^2/\mathrm{dof}=46/48$.

\subsection{Detector-independent photon-flux lightcurves} \label{sec:bcat}

Lensing predicts that the two images have the same \emph{photon-flux} {lightcurve} up to a constant factor. The two bursts were recorded by different detectors at different angles, and the NaI effective area depends on energy and incidence angle. This means identical photon lightcurves could result in count-rate lightcurves with different amplitudes. For this reason the count ratio $C_{\rm A}/C_{\rm B}$ will not necessarily match the flux ratio. One of the standard products of the GBM team \citep{vonKienlin2020} is a 64~ms resolution photon flux from a spectral fit through the time-varying \texttt{.rsp2} responses of the selected detectors (\texttt{BCAT} files). Here the assumed spectral shape is the Comptonized model. This also means that the photon lightcurves are model-dependent.

{We repeat the comparison of Section~\ref{sec:lc} with photon fluxes, in the 50--300~keV and 10--1000~keV energy intervals. A shift and
a constant rescaling again bring the two lightcurves into agreement at 64, 128 and 256~ms (Figures~\ref{fig:match}b
and~\ref{fig:ccf}). At 256~ms, $\chi^2/{\rm dof}=90/87$ and $r_{\rm P}=0.74$ in 50--300~keV, and $\chi^2/{\rm dof}=86/87$ and $r_{\rm P}=0.77$
in 10--1000~keV. The lag is $+0.52$ to $+0.54$~s ($\pm0.13$--0.14~s) in 50--300~keV and $+0.72$ to $+0.76$~s
($\pm0.07$--0.10~s) in 10--1000~keV, consistent with the lag from the count rates (Table~\ref{tab:ccf}). The scale factor is
now the photon-flux ratio, which we discuss in Section~\ref{sec:ratio}.}

\subsection{Flux ratio and achromaticity} \label{sec:ratio}

\begin{figure}
\centering\includegraphics[width=\columnwidth]{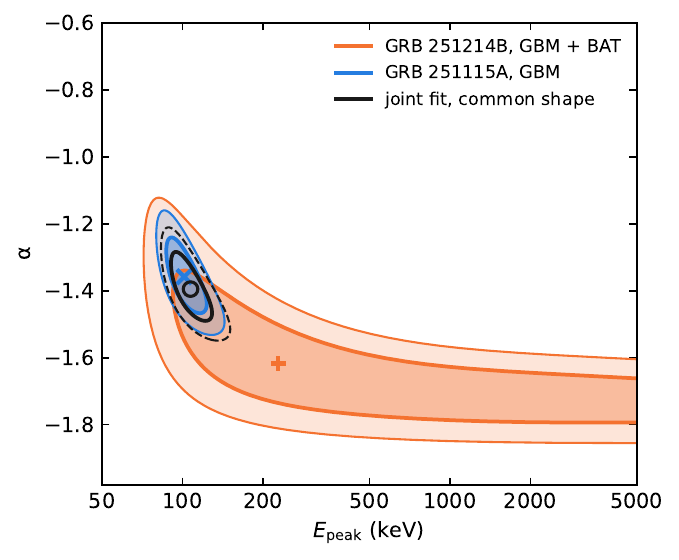}
\caption{Time-integrated Comptonized fits in the $E_{\rm peak}$--$\alpha$ plane,
{using \texttt{XSPEC}}. Blue: \grbA{} (GBM); orange: \grbB{} (GBM and BAT){; black: the joint fit of both bursts with a common
$E_{\rm peak}$ and $\alpha$}. Contours:
{68\% (thick) and 95\% (thin or dashed) confidence}\label{fig:speccont}}
\end{figure}

Gravitational lensing is achromatic, so the flux ratio of the two images must be independent of energy. 
From the
256~ms photon-flux lightcurves we find $F_{\rm A}/F_{\rm B}=3.22^{+0.42}_{-0.35}$ (10--1000~keV) and
$4.02^{+0.55}_{-0.45}$ (50--300~keV). The catalog fluence (time integrated flux) ratios are $4.45\pm0.16$ (10--1000~keV) and
$4.28\pm0.18$ (50--300~keV), but these are integrated over different time intervals for the two bursts.

The spectral fits of Section~\ref{sec:spec} give a consistent amplitude ratio, $3.3$ and {$3.1$} for the first and second pulses, respectively. The lensed pulse models of Section~\ref{sec:bayes} give 2.9 (10--1000~keV) and 3.1--3.3 (50--300~keV; and ${3.33^{+0.52}_{-0.42}}$ in the {photon-flux pulse fit}). All photon-flux estimates thus lie at $r\approx2.9$--4.0 and are mutually consistent within $\approx2\sigma$. {Our main result is the joint spectral fit (Section~\ref{sec:specratio}).} 

{{Figure~\ref{fig:ratioE} shows the ratio as a function of energy, from the separate time-integrated spectral fits of the two bursts (Comptonized; Section~\ref{sec:specratio}). We integrate the two fitted spectra over the four \texttt{CTIME} energy channels between 11.5 and 296~keV (\grbB{} has no detectable counts above 300~keV), and take the ratio of the photon fluxes. We find
$3.02^{+0.32}_{-0.25}$, $3.33^{+0.39}_{-0.27}$, $3.38^{+0.46}_{-0.32}$ and $2.73^{+0.53}_{-0.31}$, from low to high energies. The slope is $-0.3\pm0.4$ per decade of energy. The ratio does not change with energy within the errors, which is consistent with the lensing scenario.

For comparison, Figure~\ref{fig:ratioE} also shows the counts ratio per detector. We get $3.2\pm0.4$, $3.0\pm0.5$, $3.4\pm0.7$ and $2.4\pm0.5$ in the four channels. A constant fits the four values well and gives $3.00\pm0.25$ ($\chi^2=1.8$ for dof=3), in agreement with the flux ratio. }

\begin{figure}
\plotone{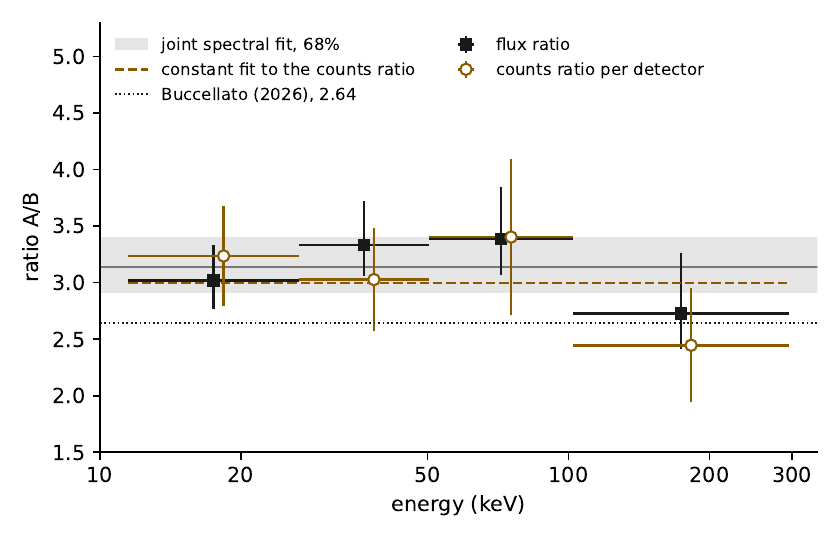}
\caption{{Ratio of \grbA{} to \grbB{} in the \texttt{CTIME} energy channels ($[-0.512, 7.936]$~s in the time of \grbA{}; $1\sigma$ errors). Black squares: time-integrated photon flux ratios. Open circles (counts ratio per detector), shifted by 5\% in energy for clarity. Dashed: constant fit to the open circles. Line and shading: the flux ratio of the joint spectral fit with a common shape (68\%; Section~\ref{sec:specratio}). Dotted: the count-based value 2.64 of \citet{skydex508}.} \label{fig:ratioE}}
\end{figure}
\subsection{Spectral analysis} \label{sec:spec}
We carry out time-integrated and time-resolved spectral analysis separately for both GRBs using GBM data, and including Swift data for \grbB{}.

\subsubsection{Method}
We use the \texttt{TTE} data with the appropriate detector responses. We fit a Comptonized model, with differential photon number flux $N(E)=A\,(E/100~{\rm keV})^{\alpha}\exp[-(2+\alpha)E/E_{\rm
peak}]$, and the PGSTAT statistic (Poisson data with a Gaussian background)
implemented in \texttt{GDT} and \texttt{XSPEC}. $A$ here is the amplitude at 100 keV, $\alpha$ the photon index, and $E_{\rm
peak}$ is the peak of the $\nu F\nu$ spectrum. {We quote the fit statistic as $PG=-2\ln L$
.} %

\subsubsection{Pulse spectra and the common-shape test}
We fit  the two emission episodes using the Comptonized model: $[-0.512, 4.096]$~s and
$[4.096, 7.936]$~s in the time of \grbA{}, and the same intervals moved {$0.654$~s earlier } for \grbB{} {(Figure~\ref{fig:lc})}. The results are listed in Table~\ref{tab:pulsespec}.
\grbA{} evolves from {$E_{\rm peak}=137^{+16}_{-15}$ to
$36\pm3$~keV}.  \grbB{} is weaker, and 
{$E_{\rm peak}$ is only weakly constrained (a lower limit in the first episode)}.

The direct test of a common spectrum is to fit \grbB{} with the spectral shape of \grbA{} for the same episode, leaving only the amplitude free. This raises PGSTAT by only {3.5} (first episode) and {2.9} (second episode) for two fewer free parameters, so \grbB{} is consistent with the spectral shape of \grbA{} in both episodes. The fitted amplitude ratios, $A_{\rm A}/A_{\rm B}=3.3$ and {$3.1$}, agree with the photon-flux ratio of Section~\ref{sec:ratio}. 

{The same test applies to the time-integrated spectra, which \citet{Ahlgren2020} compared in the $E_{\rm peak}$--$\alpha$ plane; here \grbB{} is fitted with GBM and BAT together. Integrated over the two pulses ($[-0.512, 7.936]$~s)}, the Comptonized model fits (Figure~\ref{fig:speccont}) give {$E_{\rm peak}=101^{+13}_{-10}$~keV and $\alpha=-1.36^{+0.08}_{-0.07}$ for \grbA{}, and $E_{\rm peak}>112$~keV (best fit 228~keV) and $\alpha=-1.62^{+0.18}_{-0.14}$ for \grbB{}}; \grbA{} lies inside the 68\% {likelihood contour ($\Delta(-2\ln L)<2.3$)} of \grbB{}. {With $\alpha$ fixed to the value of \grbA{}, \grbB{} gives $E_{\rm peak}=106^{+24}_{-20}$~keV, in agreement with \grbA{}.} The common shape raises $-2\ln L$ by only {1.8} for two fewer parameters, and is preferred over independent shapes by {$\ln{\rm BF}=+2.1\pm0.1$} (Section~\ref{sec:bayes}).

Uniquely, we can fit a common spectrum for GRBs that happened a month apart. Over the full window, $[-1.024, 14.848]$~s, a joint fit to both GRBs with one spectral shape and a free flux ratio gives
$F_{\rm A}/F_{\rm B}={3.18^{+0.34}_{-0.23}}$ (Comptonized) and {$3.16^{+0.34}_{-0.23}$} (Band; Table~\ref{tab:pulsespec}). The flux ratio and the consistency of the two spectra do not depend on the chosen spectral model.}

\begin{deluxetable*}{lllccccc}
\tablecaption{Spectral fits: the two emission episodes and the time-integrated spectra \label{tab:pulsespec}}
\tablehead{\colhead{Burst} & \colhead{Interval} & \colhead{Model} & \colhead{$E_{\rm peak}$ (keV)} & \colhead{$\alpha$} &
\colhead{$\beta$} & \colhead{$\Delta(-2\ln L)$\tablenotemark{a}} & \colhead{$F_{\rm A}/F_{\rm B}$}}
\startdata
\grbA{} & episode 1 & Comp. & $137^{+16}_{-15}$ & $-1.12^{+0.09}_{-0.08}$ & \nodata & 68.6 & \nodata \\
\grbA{} & episode 2 & Comp. & $36\pm3$ & $-1.14^{+0.27}_{-0.22}$ & \nodata & 27.3 & \nodata \\
\grbB{} & episode 1 & Comp. & $>190$ & $-1.63^{+0.25}_{-0.10}$ & \nodata & 1.5 & \nodata \\
\grbB{} & episode 2 & Comp. & $79^{+312}_{-33}$ & $-1.46^{+0.78}_{-0.38}$ & \nodata & 1.2 & \nodata \\
\hline
\grbA{} & full\tablenotemark{b} & Comp. & $77^{+9}_{-10}$ & $-1.52^{+0.10}_{-0.07}$ & \nodata & \nodata & \nodata \\
\grbB{}\tablenotemark{c} & full & Comp. & $>112$ & $-1.80^{+0.13}_{-0.08}$ & \nodata & \nodata & \nodata \\
joint\tablenotemark{d} & full & Comp. & $82^{+10}_{-11}$ & $-1.56^{+0.09}_{-0.06}$ & \nodata & \nodata & $3.18^{+0.34}_{-0.23}$ \\
\grbA{} & full & Band & $34^{+11}_{-9}$ & $-0.66^{+1.08}_{-0.46}$ & $-2.11^{+0.08}_{-0.14}$ & 8.8 & \nodata \\
\grbB{}\tablenotemark{c} & full & Band & $>55$ & $-1.80^{+0.13}_{-0.09}$ & \nodata & 0.0 & \nodata \\
joint\tablenotemark{d} & full & Band & $42^{+9}_{-14}$ & $-1.02^{+0.85}_{-0.25}$ & $-2.13^{+0.11}_{-0.10}$ & 7.3 & $3.16^{+0.34}_{-0.23}$ \\
\enddata
\tablecomments{Best fits with $1\sigma$ uncertainties ($\Delta(-2\ln L)=1$).}
\tablenotetext{a}{Improvement over the simpler model, Band $\rightarrow$ Comptonized $\rightarrow$ power law.}
\tablenotetext{b}{$[-1.024, 14.848]$~s in the time of \grbA{}; \grbB{} shifted by the delay.}
\tablenotetext{c}{GBM and BAT (effective area correction $1.29^{+0.16}_{-0.10}$ for the Comptonized model).}
\tablenotetext{d}{The amplitude of \grbB{} is a free fraction of that of \grbA{}.}
\end{deluxetable*}

\begin{figure}
\plotone{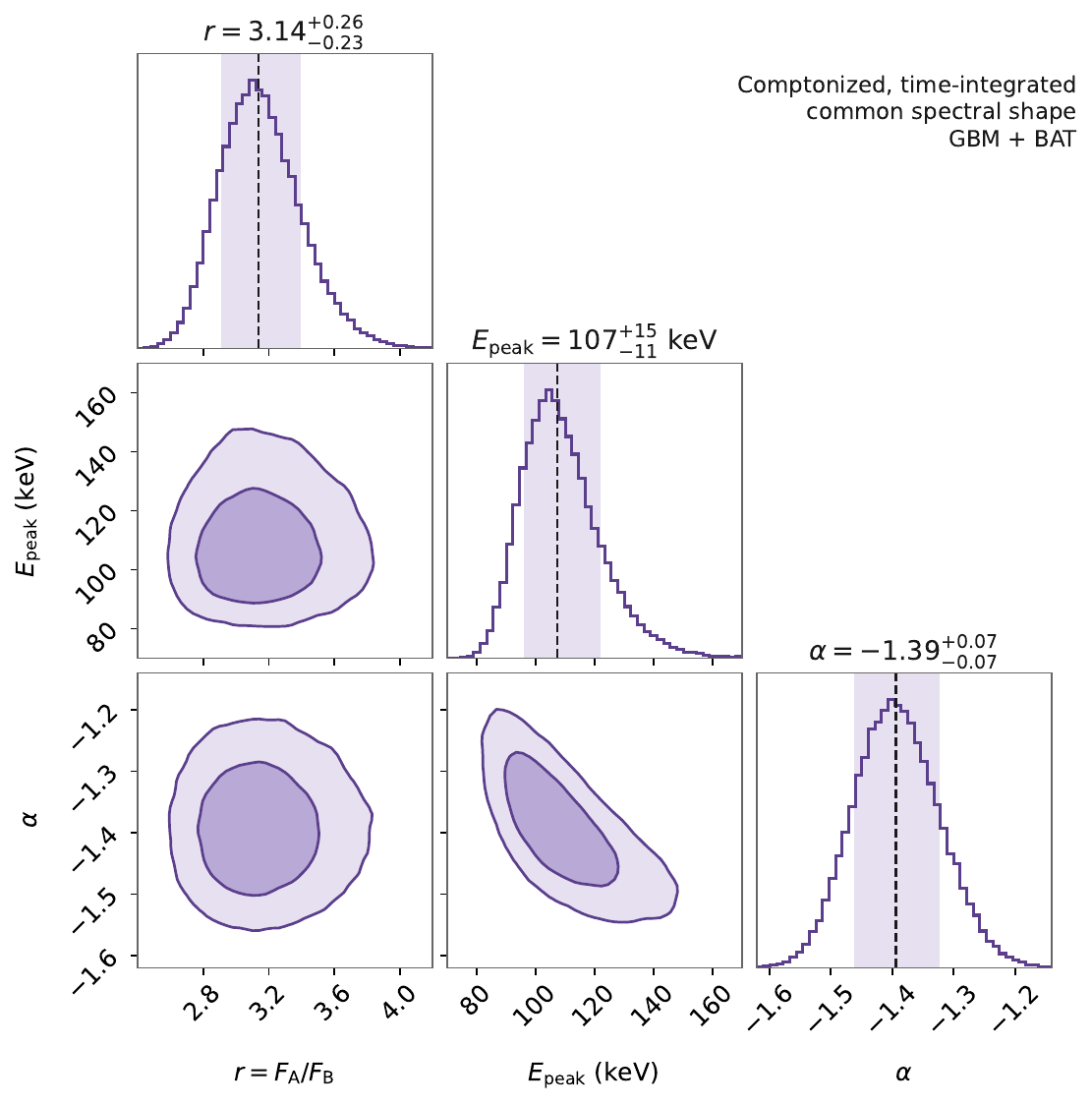}
\caption{{Posterior distribution of the flux ratio, $E_{\rm peak}$ and $\alpha$ for the time-integrated Comptonized fit with a common spectral shape (GBM and BAT). Contours: 68\% and 95\%. Dashed lines and shading: median and 68\% interval.  We used
the affine-invariant sampler \citep{GoodmanWeare2010} of \texttt{XSPEC}, with priors uniform in $\ln r$ and in all other parameters.}\label{fig:cornerratio}}
\end{figure}

{\subsubsection{Flux ratio from the spectra}\label{sec:specratio}
We measure the flux ratio from the spectra in two ways, for each of the two pulses (episodes 1 and 2 above) and for both together.

\emph{Free spectral shape.} We fit \grbA{} (GBM) and \grbB{} (GBM and BAT) separately, as if they were not a lensed pair, and take the ratio of their 10--1000~keV photon fluxes. 

\emph{Common spectral shape.} We fit all the data of both bursts at the same time with one spectrum. The model for \grbB{} is the model for \grbA{} divided by $r$, and $r$ is fitted together with the spectrum. This is what lensing would predict, and it gives a single ratio for all energies.

The two methods agree: for the time-integrated spectra (Comptonized) we find $r=3.02^{+0.28}_{-0.21}$ with free shapes, and with a common shape
\begin{equation}
\boldsymbol{r=F_{\rm A}/F_{\rm B}=3.14^{+0.26}_{-0.23}}.
\end{equation}
With a common spectral shape, the two pulses give $3.35^{+0.32}_{-0.24}$ and $2.92^{+0.30}_{-0.25}$, consistent with each other. The Band function changes $r$ by less than 0.1.  Figure~\ref{fig:cornerratio} shows the posterior distribution for this fit. We note that the ratio is not correlated with $E_{\rm peak}$ or $\alpha$.}

{\subsubsection{Hardness-ratio evolution}\label{sec:hr} 
Lensing is achromatic, so the two bursts must show the same hardness evolution. We fit five common intervals (from $-0.77$~s to $+14.85$~s after the trigger of \grbB{}, shifted by $0.69$~s, for \grbA{}; Figure~\ref{fig:hr}). The hardness ratio, $H=F_{50\mbox{--}300}/F_{10\mbox{--}50}$ does not depend on the detectors. In case the fit does not constrain both $E_{\rm peak}$ and $\alpha$, we fix $\alpha=-1$ (the value of \grbA{}) in its first three intervals.

The hardness of \grbA{} falls from $H=3.1\pm0.2$ in the first interval to $0.22^{+0.09}_{-0.06}$ at later times. The hardness of \grbB{} falls from $4.3^{+1.2}_{-1.2}$ to $0.09^{+0.06}_{-0.06}$ in the same way, and agrees with \grbA{} in every interval (differences of $-1.7\sigma$ to $+1.2\sigma$ in $\ln H$; $\chi^2=5.5$ for 5 intervals, $p=0.36$). Clear hard-to-soft evolution is present in \grbB{} itself, and follows that of \grbA{}. This behavior is also consistent with lensing.

\begin{figure}
\plotone{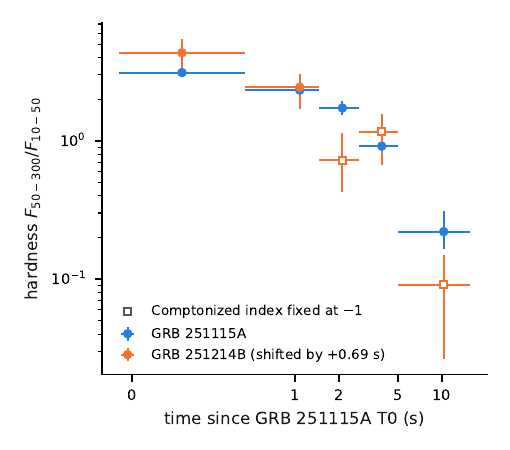}
\caption{Spectral hardness, the ratio of the energy flux in 50--300~keV to that in 10--50~keV,
in five common intervals for \grbA{} (blue) and \grbB{} (orange).  Open squares: unconstrained $\alpha$, fixed
at $-1$.\label{fig:hr}}
\end{figure}}

\section{Bayesian comparison of lensed and unlensed pulse models} \label{sec:bayes}

\subsection{Method} 

Following \citet{Paynter2021} \citep[see also, e.g.][]{Veres2021}, we describe each lightcurve as a sum of $K$ pulses. One of our pulse shapes is that of \citet{Norris2005} (hereafter N05), {$I(t)=A\,\lambda\exp[-\tau_1/(t-t_s)-(t-t_s)/\tau_2]$ for $t>t_s$, with $\lambda=\exp(2\sqrt{\tau_1/\tau_2})$,} where $A$ is the peak value, $t_s$ the start time, and $\tau_1$ and $\tau_2$ set the rise and decay. {The pulse peaks at $t_s+\sqrt{\tau_1\tau_2}$. We sample in $t_s$, $\tau=\sqrt{\tau_1\tau_2}$ and $\xi=\sqrt{\tau_1/\tau_2}$.} We also use the {pulse shape of \citet{Norris1996} (hereafter N96)}, $I(t)=A\exp[-(|t-t_{\rm max}|/\sigma)^{\nu}]$ with $\sigma=\sigma_{\rm r}$ before and $\sigma_{\rm d}$ after the peak{, and $\nu$ setting the peakedness}.

{We use Bayesian evidence to compare different models. $Z=\int L(\boldsymbol{d}\,|\,\boldsymbol{\theta})\,\pi(\boldsymbol{\theta})\,d\boldsymbol{\theta}$ is the probability of the data $\boldsymbol{d}$ for a given model, i.e.\ the likelihood $L$ averaged over the priors ($\pi$) of its parameters $\boldsymbol{\theta}$. In practice, a model with more parameters than the data require spreads its prior over regions of low likelihood and so has a lower $Z$.}
The two scenarios are:
\begin{itemize}
\item \emph{Not lensed}: each burst has its own $K$ pulses {($2\times4K$ parameters for the N05 shape and $2\times5K$ for the N96 shape)}.
The evidence is $\ln Z_{\rm NL}=\ln Z_{\rm A}+\ln Z_{\rm B}$, since the data sets are independent.
\item \emph{Lensed}: both bursts share the overall lightcurve shape with $K$ pulses. 
If the lightcurve of \grbA{} is modeled by  $S(t)$, then  \grbB{} is
{$S(t+\Delta t)/r$}, where $t$ is the time since each burst's own trigger, $\Delta t$ is a residual shift
{($\Delta t>0$: the features of \grbB{} come $\Delta t$ earlier after its trigger than those of \grbA{})} and $r$ is the
flux ratio, $r=F_{\rm A}/F_{\rm B}$ ($4K+2$ or $5K+2$ parameters) and  $S(t)=\sum_{k=1}^{K}I_k(t)$. Its evidence is $\ln Z_{\rm L}$.
\end{itemize}
{The logarithm of the Bayes factor,} $\ln{\rm BF}=\ln Z_{\rm L}-\ln Z_{\rm NL}${,} is positive when lensing is favored
\citep{KassRaftery1995,Thrane2019}.

For the counts data the likelihood is Poisson. For
the photon-flux (\texttt{BCAT}) data it is Gaussian with correlated noise, since adjacent bins are correlated. With $z_i=(y_i-m_i)/(s\,\sigma_i)$,
\begin{equation}
\begin{split}
\ln L=&-\frac12\Big[z_0^2+\sum_{i\geq1}\frac{(z_i-\rho z_{i-1})^2}{1-\rho^2}\Big]\\
&-\sum_i\ln(s\sigma_i)-\frac{n-1}{2}\ln(1-\rho^2)-\frac n2\ln2\pi,
\end{split}
\end{equation}
where {$\rho$ is the correlation coefficient of adjacent bins and $s$ the standard deviation of $y_i/\sigma_i$, both measured where there is no source} for each burst. 
We fit $[-5,25]$~s around each trigger (468 bins). The priors are
identical in all fits: log-uniform amplitudes, $t_s$ uniform in $[-5,20]$~s, $\tau$ log-uniform in $[0.01,20]$~s,
$\xi$ log-uniform in $[0.05,100]$ {(N05); $t_{\rm max}$ uniform in $[-3,20]$~s, $\sigma_{\rm r}$ and $\sigma_{\rm d}$ log-uniform in $[0.01,20]$~s, $\nu$ uniform in $[0.3,4]$ (N96)}; pulses ordered by peak time; $r$ log-uniform in $[0.1,100]$ and $\Delta t$ uniform in
$[-4,4]$~s. Evidences are computed with \texttt{bilby} \citep{Ashton2019} and the \texttt{dynesty} nested sampler
\citep{Speagle2020}; the sampling uncertainty of each $\ln Z$ is
0.1--0.35.

\subsection{Results}
\begin{figure}
\plotone{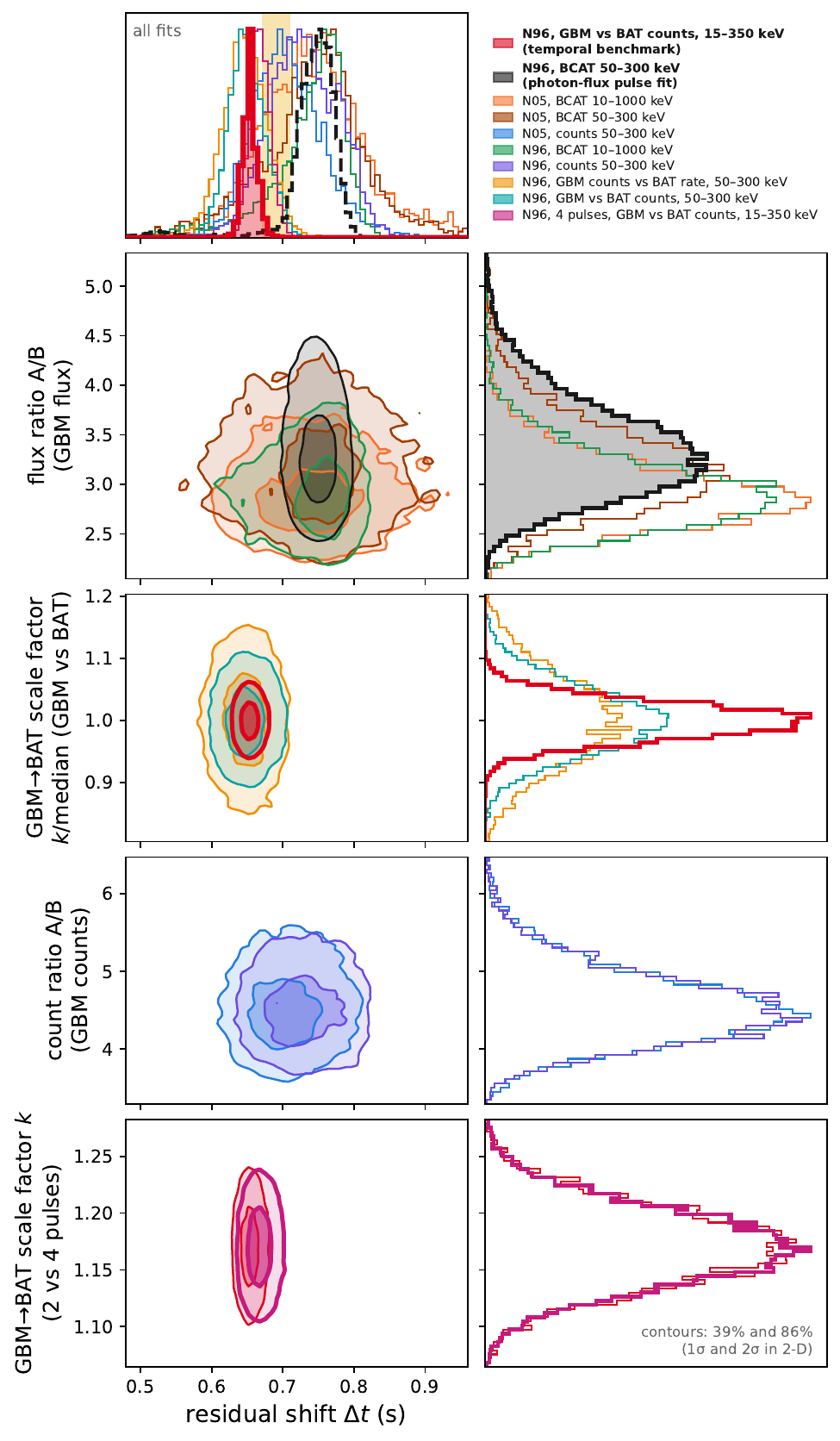}
\caption{Posteriors of the delay and ratio parameters in the lensed fits of Table~\ref{tab:bayes} (contours:
1$\sigma$ and 2$\sigma$; side panels: marginals). Top: $\Delta t$ of all fits, scaled to their peaks; red, thick:
temporal benchmark; black, dashed: {photon-flux pulse fit}; yellow: \citetalias{Buccellato2026} $\pm0.02$~s. Second
row: GBM photon-flux fits, $\Delta t$ and flux ratio (black: {photon-flux pulse fit}). Third row: GBM (\grbA{}) against
BAT (\grbB{}), $\Delta t$ and scale factor (red: temporal benchmark). Fourth row: GBM count fits, $\Delta t$ and count
ratio. Bottom: the temporal-benchmark data fitted with four pulses (magenta) and two pulses (red). \label{fig:bayespost}}
\end{figure}

Table~\ref{tab:bayes} lists the results, and Figure~\ref{fig:bayespost} shows the lens parameters. Each burst is modeled with two pulses, one per emission episode. With N05 pulses, the
photon-flux lightcurves (the appropriate data for this test; Section~\ref{sec:bcat}) favor the lensed model by
$\ln{\rm BF}=+7.8$ in 10--1000~keV and $+5.2$ in 50--300~keV, and the 50--300~keV counts by $+8.9$: very strong
evidence that the two bursts share one lightcurve \citep{KassRaftery1995}. All GBM fits give consistent lens parameters
(Figure~\ref{fig:bayespost}): a residual shift of 0.70--0.75~s, consistent with the cross-correlation lag, and the
flux ratios discussed in Section~\ref{sec:ratio}.

\paragraph{Pulse shape.} The N96 pulse, with separate rise and decay times and a peakedness parameter, gives
even stronger preferences: $+10.7$ (10--1000~keV photon flux), $+11.1$ (50--300~keV counts) and $+7.4\pm0.3$
(50--300~keV photon flux). We adopt the last fit, in the band where the flux is most reliably measured, as the
{\emph{photon-flux pulse fit}}: $r=3.33^{+0.52}_{-0.42}$ and
$\Delta t=0.748^{+0.022}_{-0.026}$~s (Figures~\ref{fig:ampbench} and~\ref{fig:bayespost}).

\paragraph{GBM and BAT.} The test can also be performed across instruments, comparing the GBM lightcurve of \grbA{}
with the Swift/BAT lightcurve of \grbB{}. The lensed model then multiplies \grbA{} by a factor $k$ that converts GBM
to BAT counts. In 50--300~keV the lensed model is preferred by $+15.3$ (BAT mask-weighted rate) and $+16.9$ (BAT
counts), more than in any single-instrument comparison.

{The delay is best measured with event counts, which keep the full time resolution, in the widest common band.
With GBM and BAT counts in 15--350~keV and 16~ms bins, the lensed model is preferred by $\ln{\rm BF}=+23.6\pm0.4$,
with $\Delta t=0.654^{+0.009}_{-0.010}$~s. This is our \emph{temporal
benchmark}, the reference for the delay. It is 0.037~s ($1.7\sigma$) shorter than the lag of
\citetalias{Buccellato2026} ($0.691\pm0.02$~s). Other bin sizes and energy bands {below 100~keV} give 0.638--0.683~s, so we adopt a
systematic uncertainty of $\approx\pm0.03$~s. GBM data alone give slightly longer delays, 0.71--0.72~s
(1--2$\sigma$ higher). Fitting the GBM and BAT lightcurves of \grbB{} against each other gives an offset of the same
size, $0.036^{+0.034}_{-0.039}$~s, consistent with zero. This confirms the matching of the BAT times to the Fermi
frame (Section~\ref{sec:bat}) to $\approx0.04$~s, within the systematic uncertainty.}

\paragraph{Four pulses.} Two pulses describe the two episodes but not the finer features that make these
lightcurves distinctive: the shoulder on the decay of the first episode and the soft tail
(Section~\ref{sec:intro}). Adding an N96 pulse for each (peaking at 1.65 and 11.1~s) improves the fit of the
temporal-benchmark data substantially, and the lensed model is then preferred by $\ln{\rm BF}=+29.6\pm0.5$, the
strongest evidence of all our fits (Figure~\ref{fig:showcase}). The shoulder is thus a separate pulse, present in
both bursts at the same delay. The delay, $0.667^{+0.015}_{-0.013}$~s, and the scale factor, $k=1.170\pm0.034$,
agree with the two-pulse fit (Figure~\ref{fig:bayespost}, bottom). Letting the time axis of \grbB{} stretch by a
factor $s$ gives $s=1.011\pm0.007$ (\citetalias{Buccellato2026}: $1.01\pm0.03$): the two images have the same time
scale to $\approx2\%$, as lensing requires. We keep the two-pulse fits as the {reference}, so that all data sets of
Table~\ref{tab:bayes} are compared with the same model.

\begin{deluxetable*}{lllcccccc}
\tablecaption{Bayesian comparison of the lensed and unlensed models \label{tab:bayes}}
\tablehead{\colhead{Pulse} & \colhead{Data} & \colhead{Band (keV)} & \colhead{$\ln Z_{\rm A}$} &
\colhead{$\ln Z_{\rm B}$} & \colhead{$\ln Z_{\rm L}$} & \colhead{$\ln{\rm BF}$} & \colhead{$F_{\rm A}/F_{\rm B}$} &
\colhead{$\Delta t$ (s)}}
\startdata
N05 & Photon flux & 10--1000 & $-652.4$ & $-699.5$ & $-1344.1$ & $+7.8\pm0.5$ & $2.88^{+0.38}_{-0.30}$ & $0.74\pm0.07$ \\
N05 & Photon flux & 50--300  & $108.0$ & $62.2$ & $175.4$ & $+5.2\pm0.5$ & $3.15^{+0.48}_{-0.40}$ & $0.75^{+0.06}_{-0.08}$ \\
N05 & Counts      & 50--300  & $-1623.3$ & $-1542.8$ & $-3157.2$ & $+8.9\pm0.3$ & $4.52^{+0.51}_{-0.42}$\tablenotemark{a} & $0.70\pm0.05$ \\
\hline
N96 & Photon flux & 10--1000 & $-643.7$ & $-700.3$ & $-1333.2$ & $+10.7\pm0.5$ & $2.90^{+0.40}_{-0.32}$ & $0.75^{+0.03}_{-0.06}$ \\
N96\tablenotemark{b} & Photon flux & 50--300 & $118.2$ & $61.3$ & $186.8$ & $+7.4\pm0.3$ & $3.33^{+0.52}_{-0.42}$ & $0.748^{+0.022}_{-0.026}$ \\
N96 & Counts      & 50--300  & $-1618.8$ & $-1543.0$ & $-3150.7$ & $+11.1\pm0.4$ & $4.52^{+0.49}_{-0.42}$\tablenotemark{a} & $0.73\pm0.05$ \\
\hline
N96\tablenotemark{c} & Counts / BAT rate & 50--300\tablenotemark{e} & $-1618.6$ & $451.5$ & $-1151.9$ & $+15.3\pm0.4$ & \nodata & $0.647\pm0.030$ \\
N96\tablenotemark{c} & Counts & 50--300 & $-1618.9$ & $-1769.9$ & $-3371.9$ & $+16.9\pm0.4$ & \nodata & $0.648^{+0.027}_{-0.024}$ \\
N96\tablenotemark{c,d} & Counts & 15--350 & $-6073.7$ & $-6739.1$ & $-12789.2$ & $+23.6\pm0.4$ & \nodata & $0.654^{+0.009}_{-0.010}$ \\
\enddata
\tablenotetext{a}{Count ratio between different detector sets; not a flux ratio.}
\tablenotetext{b}{{Photon-flux pulse fit} (Section~\ref{sec:bayes}).}
\tablenotetext{c}{GBM (\grbA{}) against Swift/BAT (\grbB{}; rate: to the slew at 9.3~s, counts: to 25~s); BAT times corrected by $+18.2$~ms for the light travel time (Section~\ref{sec:bat}). GBM: NaI counts (Poisson). BAT: mask-weighted rate (Gaussian, pipeline errors) or counts (variance $1.30\,\mu$). The scale factor is not a flux ratio.}
\tablenotetext{d}{Temporal benchmark (GBM and BAT counts in the common band, 16~ms bins; BAT variance $1.20\,\mu$). With 64~ms bins: $\ln{\rm BF}=+24.6\pm0.4$, $\Delta t=0.683^{+0.010}_{-0.033}$~s.}
\tablenotetext{e}{BAT rate in 50--350~keV.}
\tablecomments{Two pulses per burst. N05 and N96 pulses (Section~\ref{sec:bayes}): 4 and 5 parameters each. $\ln Z$ of the photon-flux fits include the Gaussian normalization and are not comparable to those of the
count fits. Ratios and delays: posterior median and 68\% interval. $\Delta t$ is relative to the trigger-time
difference. Uncertainties of $\ln{\rm BF}$ are from the nested-sampling estimates.}
\end{deluxetable*}

{\subsection{The time delay{ and the flux ratio}}\label{sec:delay}}
{The delay is the difference of the trigger times minus the fitted lag of the temporal benchmark (0.654~s) measured at a common reference frame. In the Solar System barycenter, it is $\Delta t=2525886.507^{+0.010}_{-0.009}$~s $=29.2348$~d (systematic $\approx\pm0.03$~s), 0.04~s longer than that of \citetalias{Buccellato2026}. The barycentric correction, $-248.2$~s, comes almost entirely from the motion of the Earth. The orbit of Fermi adds $+8.6$~ms, and other effects are $\lesssim1$~ms.

In the CMB frame of a cosmological lens model the delay is $1.1\times10^{-3}$ shorter (29.2018~d), because the Solar System {barycenter moves at 369.8~km~s$^{-1}$ relative to the CMB, toward $(l,b)=(264.0^\circ,48.3^\circ)$} \citep{Planck2020}{. This direction is $156^\circ$ from the source, so the barycenter recedes from it at $338$~km~s$^{-1}$}; the peculiar velocities of the lens and the source contribute similar amounts, still far below the uncertainty of any lens model.

The fractional precision, $\sim10^{-8}$, is unprecedented for a lensed transient: the best lensed-supernova delays are uncertain by days (1.5\% for SN Refsdal; \citealt{Kelly2023}; see also \citealt{Pierel2024,Dhawan2020}), and lensed-quasar delays by a few per cent \citep{TreuMarshall2016}, because they rest on slowly varying lightcurves.}

{The flux ratio from the joint spectral fit, $r=3.14^{+0.26}_{-0.23}$ (Section~\ref{sec:specratio}), uses
both GBM and BAT over the full energy range, and it includes the uncertainties of the spectral shape and of the BAT effective area. The photon-flux pulse fit (Table~\ref{tab:bayes}), which uses only GBM
in 50--300~keV, gives $r=3.33^{+0.52}_{-0.42}$, consistent within $0.5\sigma$. We do not combine the two, because they
share the same GBM photons.}

\section{Significance of the pair} \label{sec:sig}

\subsection{How often does an unrelated burst match?} \label{sec:chance}

{We compare two hypotheses: {L, ``the two bursts are lensed images of the same burst'', and U, ``\grbB{} is
unrelated to \grbA{}''.} For each property of the pair (the lightcurve, the spectrum, the position and time) we define a
test, and $D$ denotes its outcome: {``\grbB{} matches \grbA{} at least as well as observed''}. For each test we
estimate two numbers. The first is
\begin{equation}
p=P(D\given{\rm U}),
\end{equation}
the probability that an unrelated burst matches \grbA{} {at least as well as observed}, by chance. This is the
$p$-value of hypothesis U; we measure it by scaling real GBM bursts to the properties of \grbB{}. The second number, $P(D\given{\rm L})$, is the probability that a lensed copy of \grbA{} matches this well. We measure it with simulated lensed copies. The ratio of these numbers,
\begin{equation}
{\rm LR}=\frac{P(D\given{\rm L})}{P(D\given{\rm U})},
\end{equation}
is the likelihood ratio of the test: how many times more likely the observed match is if the pair is lensed than if
it is not. For completeness, we note that $p=P(D\given{\rm U})$ is not the probability that the bursts are unrelated, but $P({\rm U}\given D)$ is.
We calculate $P({\rm U}\given D)$ using Bayes' theorem and the prior probability of lensing (Section~\ref{sec:post}).

We label the tests $D_1$ (photon-flux lightcurve), $D_2$ (energy-resolved lightcurve), $D_3$ (spectrum) and $D_4$
(position and time), and write $D_1D_2$ for passing both $D_1$ and $D_2$. The probability of passing all of them
follows from the multiplication rule of conditional probabilities,
\begin{equation}
\begin{aligned}
P(D_1D_2D_3D_4\given{\rm U})=\;&P(D_1\given{\rm U})\,P(D_2\given D_1,{\rm U})\\
&\times P(D_3\given D_1D_2,{\rm U})\\
&\times P(D_4\given D_1D_2D_3,{\rm U}).
\end{aligned}
\label{eq:chain}
\end{equation}
Each factor after the first is a probability among the bursts that already pass the earlier tests, so that a burst
that resembles \grbA{} is not counted as a coincidence twice. We therefore measure $D_2$ and $D_3$ only on the bursts
that pass $D_1$. For the spectrum we use $P(D_3\given D_1,{\rm U})$, which is no smaller than $P(D_3\given D_1D_2,{\rm
U})$ (see the spectral test below), so the product is, if anything, too large. The position and time do not depend on
the lightcurve or the spectrum, so the last factor is simply $P(D_4\given{\rm U})$. For a lensed pair the tests differ
only in the noise, and we take $P(D_1D_2D_3D_4\given{\rm L})$ as the product of the values of the individual tests;
if passing one test made passing another more likely, the true value would be larger and the likelihood ratio higher.
The results are collected in Table~\ref{tab:pvalues}.}

\paragraph{Lightcurve.} We simulated faint copies of real GBM bursts {(call them GRB $C$)} and compared them with \grbA{} in the same way as the observed pair. We use the $\chi^2$ method, as the Bayesian comparison {(Section~\ref{sec:bayes})} of a large number of pairs is unfeasible. We considered 4175 GBM bursts from 2008 July to 2025 December with photon flux lightcurves in 10--1000 and 50--300~keV (\grbA{} and \grbB{} excluded). We scaled each burst so that its brightest 23~s window has the same fluence as \grbB{} in that window. We added noise so that it equals that of \grbB{}.  {We drew 300 noise realizations per burst, with the same noise in both bands. We kept the 2923 bursts that are long enough and, once scaled, not noisier than \grbB{}.}

Each realization was compared with \grbA{} at 256~ms over $-3$ to $20$~s (90 bins). The lag was searched within $\pm5$~s  of the brightest 23~s windows. Because $C$ has been scaled to the fluence of \grbB{}, a lensed copy must equal $r_{\rm BA}\,S_{\rm A}(t-\Delta t)$ with $r_{\rm BA}=F_{\rm B}/F_{\rm A}=1/r$ fixed by the fluences ($r_{\rm BA}=0.318$ in 10--1000~keV and 0.292 in 50--300~keV); only the lag is fitted. The statistic is $\chi^2=\sum_i[C_i-r_{\rm BA}A_i]^2/(\sigma_{C,i}^2+r_{\rm BA}^2\sigma_{A,i}^2)$. 

To calibrate the statistic we made 5000 lensed copies of \grbA{}: a noise-free model of \grbA{} (maximum-likelihood fit  N96 pulses; Section~\ref{sec:bayes}), multiplied by $r_{\rm BA}$, plus noise like that of \grbB{}. Their median $\chi^2$ is 84 in both bands, and 13\% (10--1000~keV) and {39\%} (50--300~keV) of them have $\chi^2$ at or below the observed value{ (13\% in both bands)}. The observed match is therefore typical of a lensed pair.

\begin{figure}
\plotone{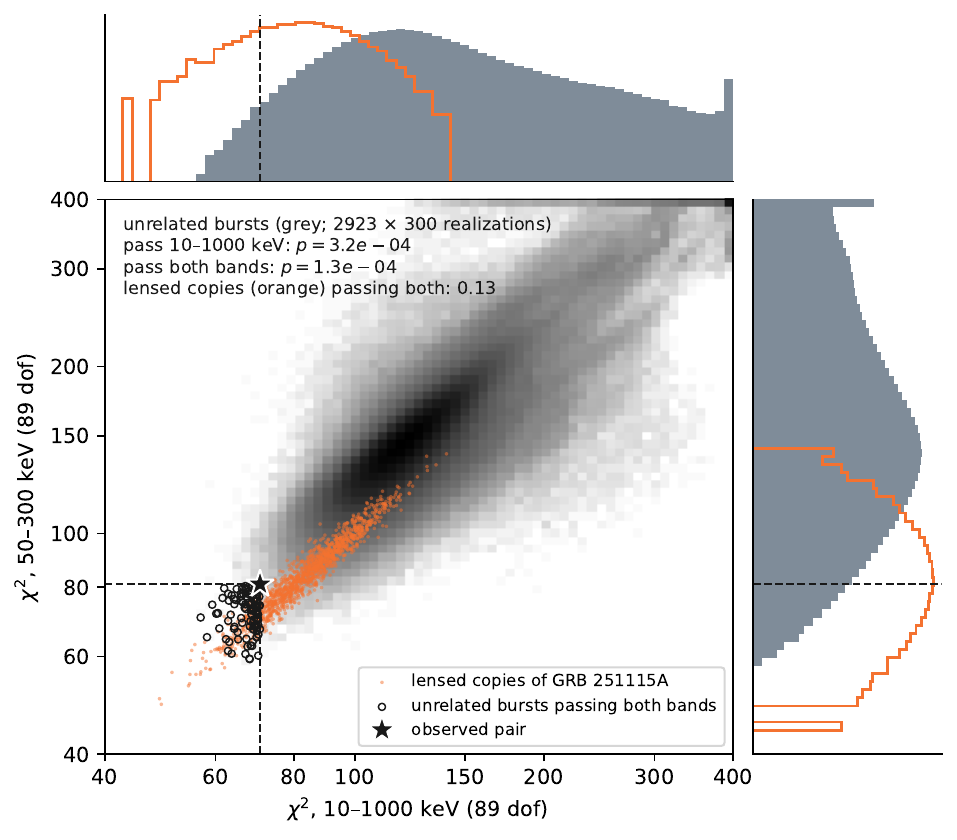}
\caption{Chance of a lightcurve match. {$\chi^2$ of the comparison with \grbA{} in the two bands
(10--1000 and 50--300~keV) for 2923 unrelated GBM bursts (2008--2025), each scaled to the fluence of \grbB{} with \grbB{}-like noise added (300 realizations each; gray, logarithmic density), and for 5000 lensed copies of \grbA{} (orange). Open circles are 110 unrelated realizations that match at least as well in both bands; their fraction is $P_{\rm lc}$, the $p$-value of the hypothesis that \grbB{} is unrelated to \grbA{}. } \label{fig:chance}}
\end{figure}

We find that unrelated bursts rarely match as well as the synthetic lensed version of \grbA{} (Figure~\ref{fig:chance}). In 10--1000~keV a fraction $(3.2\pm0.2)\times10^{-4}$ of the 876\,900 realizations have $\chi^2\le70.7$ (from 200 bursts), and in 50--300~keV a fraction $1.2\times10^{-3}$ have $\chi^2\le81.0$. 

If a pair is lensed it will match in both bands; an unrelated burst usually matches in one or the other. Requiring a match in both bands gives $P_{\rm lc}=1.25^{+0.13}_{-0.11}\times10^{-4}$ (110 realizations from 76 different bursts). The likelihood ratio of the lightcurve rises from 410 (10--1000~keV alone) to 1030. No burst passes in more than 10 of its 300 realizations (trigger bn221215673), meaning they are noise fluctuations and not similar events. Trigger bn090831317, which matches in 50--300~keV in 55\% of its realizations, passes in both bands in
only 4. {Neither burst is positionally consistent with the pair.}

\paragraph{Energy-resolved lightcurves.} The photon fluxes of the burst catalog come from one spectral fit per bin, so the two bands are not independent and carry little information on how the pulse shapes change with energy. For the 200 bursts that pass the 10--1000~keV test we therefore also compared count-rate lightcurves in three bands, 12--50, 50--100 and 100--290~keV, with those of \grbA{}.  Each band of $C$ was scaled to the counts of \grbB{} in the appropriate band, so that the test compares only the \emph{shapes} and not the spectrum, which is tested separately. We added noise here as well to reach the noise level of \grbB{} (2000 realizations per burst). The statistic is the sum of $\chi^2$ over the three bands (270 bins of 256~ms, the flux ratio fixed in each band). The observed pair gives $\chi^2=266$ {(the individual energy bands are shown in Figure~\ref{fig:lc}b)}. Of the {76} bursts that pass both photon-flux tests, {74 have \texttt{CTIME} data that, once scaled, are not noisier than \grbB{} (the remaining two passed in one realization each)}; 9 of these pass this test in at least one realization (Figure~\ref{fig:ctimetop}{ in Appendix~\ref{app:ctimetop}}). Weighted by their number of photon-flux passes, a fraction $P_{\rm E}=0.0035$ (68\%: 0.0007--0.0059) of their realizations pass. {$P_{\rm E}$ constructed this way is a conditional probability: the chance that a burst that already matches the photon-flux lightcurves also matches in the three bands. The product $P_{\rm lc}P_{\rm E}$ is the probability of passing both tests.} The noise realizations of the two tests are independent. The lightcurve $p$-value becomes $P_{\rm lc}P_{\rm E}=(4.4$--$7.4)\times10^{-7}$ ($4.8$--$4.9\sigma$). 

\paragraph{Spectrum.} Over $-0.5$ to 7.9~s the spectrum of \grbA{} lies at the {77\%} level of the posterior of \grbB{}
(GBM and BAT; Section~\ref{sec:spec}){; the level is this high because the posterior of \grbB{} extends to large $E_{\rm peak}$, which its data does not exclude}. As the population of unrelated spectra we took the time-integrated Comptonized
fits of the 3341 long ($T_{90}>2$~s) bursts in the GBM burst catalog. For each, the posterior of \grbB{} was moved to
that burst's $E_{\rm peak}$ and $\alpha$, plus a random offset drawn from the same posterior (50 draws per burst),
and we recorded the level at which \grbA{} lies. A fraction {0.067} lies at or inside the observed level: the soft
spectrum of \grbA{} ($\alpha\approx-1.3$, $E_{\rm peak}\approx100$~keV) is {somewhat} uncommon among GBM bursts. {Of the 74 bursts
that pass the two-band lightcurve test and have catalog spectra,
weighted by their number of passes, 15\%
of 2000 draws per burst pass; we use this conditional value so that the tests can be combined. 

{A spectral match is not more common among the bursts that also pass the energy-resolved test (0.10), so we keep the more conservative 0.15.
To check the method, we folded catalog spectra (unrelated) and posterior draws of \grbA{} (lensed) through the responses of \grbB{}; fractions of 0.049 and
0.60 pass. Scaling 0.15 by $0.049/0.067$ gives 0.11, so we use $P_{\rm spec}=0.11$--0.15 and $P({\rm match}\given{\rm lensed})=0.60$.
The hardness ratios (Section~\ref{sec:hr}) carry the same information and are not counted separately.}}

\paragraph{Position and time.} The GBM localizations alone (assuming neither burst had a better position) give a relatively weak test for lensing. {The UVOT position of \grbB{} lies at the 63\% credible level of the GBM map of \grbA{} (Section~\ref{sec:loc}); the region at that level or better covers 81~deg$^2$, a fraction $2.0\times10^{-3}$ of the sky. Of the $n\approx15$ well-localized bursts expected within $\pm30$~d (below), at least one falls in this region with probability $P_{\rm GBM}=1-(1-2.0\times10^{-3})^{15}=0.029$, or 0.015 if only the $\approx46$ GBM-detected well-localized bursts per year are counted. If the pair is lensed, the credible level of the true position is uniformly distributed, so it lies at the 63\% level or better with probability 0.63, and the likelihood ratio is 22--43 (Table~\ref{tab:pvalues}). This is the positional test of a search with GBM localizations, such as the one that found the pair (Section~\ref{sec:trials}).}

The UVOT afterglow of \grbB{} lies inside the LAT 90\% circle of \grbA{} {(radius $0.36^\circ$, area $\Omega=\pi\,(0.36^\circ)^2=0.41$~deg$^2$, a fraction $\Omega/41\,253~{\rm deg}^2=9.9\times10^{-6}$ of the sky)}, 29~d later. With $R_{\rm GRB}\approx90$ Swift-localized bursts per year{ (the average detection rate of BAT; \citealt{Lien2016})}, {$R_{\rm GRB}\times60/365.25\approx15$ fall within $\pm30$~d, and} an unrelated well-localized burst falls inside this circle within $\pm30$~d with probability {$P_{\rm pos}=15\times9.9\times10^{-6}=1.5\times10^{-4}$}; a lensed counterpart does so in 90\% of cases{, so the likelihood ratio is $0.90/1.5\times10^{-4}\approx6.2\times10^{3}$}. {The GBM trigger catalog has 40--52 GBM-detected bursts per year localized to $\le0.36^\circ$ by other instruments in 2008--2024 (59--69 in 2025); with these rates in place of $R_{\rm GRB}$, $P_{\rm pos}=(0.7$--$1.1)\times10^{-4}$; we keep the conservative value.}

\paragraph{Combined $p$-value and the search.} The lightcurve and spectral tests are nearly independent (see above; {the energy-resolved test compares shapes only, each band being scaled to the fluence of \grbB{}}), and the position is independent of both. An unrelated burst passes the lightcurve and spectral tests with probability {$P_{\rm lc}P_{\rm E}P_{\rm spec}=(0.5$--$1.1)\times10^{-7}$ ($5.2$--$5.3\sigma$)}, and also coincides with \grbA{} in position and time with probability {$(0.7$--$1.6)\times10^{-11}$ ($6.6$--$6.8\sigma$)}. These are $p$-values for this pair. The trials factor for the search that found it is accounted for in Section~\ref{sec:trials}.

\begin{table*}
\centering\footnotesize
\caption{Chance of a match: $p$-values and calibration}\label{tab:pvalues}
\begin{tabular}{llccc}
\hline\hline
Test & Match criterion & $p$ & $P({\rm match}\given{\rm lensed})$ & LR \\
\hline
Lightcurve & $\chi^2\le70.7$, 81.0 (two photon-flux bands) & $1.25\times10^{-4}$ & 0.13 & 1030 \\
Lightcurve, energy-resolved & $\chi^2\le266$ (three count bands) & $0.0035$--$0.0059^{b}$ & 0.43 & 70--120 \\
Spectrum & \grbA{} within the {77\%} region of \grbB{} & {$0.11$--$0.15^{a}$} & {0.60} & {4--6} \\
Position, time & in the LAT 90\% circle, $\pm30$~d & $1.5\times10^{-4}$ & 0.90 & 6200 \\
{Position, time (GBM)} & {in the 63\% region of the GBM map, $\pm30$~d} & {$0.015$--$0.029$} & {0.63} & {22--43} \\
\hline
Lightcurve + spectrum & & {$(0.5$--$1.1)\times10^{-7}$} & {0.033} & \\
All & & {$(0.7$--$1.6)\times10^{-11}$} & {0.030} & \\
\hline
\end{tabular}
\par\smallskip
\parbox{0.9\textwidth}{\footnotesize $p=P({\rm match}\given{\rm unrelated})$, the $p$-value of the hypothesis that the
bursts are unrelated; LR: likelihood ratio, $P({\rm match}\given{\rm lensed})/p$. $^{a}$Among the bursts that pass
the lightcurve test; {0.067} for all long bursts ({0.049} simulated); the {lower} value is scaled by the simulation. $^{b}$Among the bursts that pass the photon-flux test in both bands; best value and upper 68\% value.}
\end{table*}

\subsection{Probability that the pair is lensed}\label{sec:post}
{The $p$-values {indicate how unusual it would be} to see a pair as similar as \grbA{}/\grbB{} if the bursts were unrelated. The probability that the pair is
lensed, given the observed matches $D$ (all tests together), follows from Bayes' theorem. By the definition of
conditional probability, $P({\rm L}\given D)=P(D\given{\rm L})\,P({\rm L})/P(D)$. The probability of the data,
$P(D)$, follows from the law of total probability, since the pair is either lensed or unrelated:
$P(D)=P(D\given{\rm L})P({\rm L})+P(D\given{\rm U})P({\rm U})$. Together,
\begin{equation}
P({\rm L}\given D)=\frac{P(D\given{\rm L})\,P({\rm L})}{P(D\given{\rm L})\,P({\rm L})+P(D\given{\rm U})\,P({\rm U})}.
\end{equation}
Dividing by the same expression for U, $P(D)$ cancels and the result is simplest in terms of odds,
\begin{equation}
\underbrace{\frac{P({\rm L}\given D)}{P({\rm U}\given D)}}_{\rm posterior\ odds}
=\underbrace{\frac{P({\rm L})}{P({\rm U})}}_{\rm prior\ odds}\times
\underbrace{\frac{P(D\given{\rm L})}{P(D\given{\rm U})}}_{\rm likelihood\ ratio},
\label{eq:odds}
\end{equation}
and by Equation~(\ref{eq:chain}) the likelihood ratio of all tests is the product of the likelihood ratios of the
individual tests (Table~\ref{tab:pvalues}). Posterior odds $O$ give the probability $P({\rm L}\given D)=O/(1+O)$.
Since each test asks for a match \emph{at least} as good as observed, its likelihood ratio is an average over all
such matches rather than the value at the observed one; for a decreasing likelihood ratio this overestimates it,
probably by a factor of a few, which is small compared with the result below.}
(The Bayes factors of Section~\ref{sec:bayes} are likelihood ratios of the same lightcurve data within the pulse
models; we use the simulation-based ratio here to avoid counting the lightcurve twice.) The prior odds, per
LAT-localized burst, are the fraction $f$ of GRBs strongly lensed by galaxies times the probability that the
counterpart is seen as \grbB{} was: a delay under 30~d ($\approx0.5$), inside the BAT field of view ($\approx0.11$),
and bright enough to trigger ($\approx0.8$), together $\approx0.044$; for GBM detection alone, $\approx0.3$. For galaxy
lenses $f$ is of order $10^{-4}$--$10^{-3}$. {The search of \citetalias{Buccellato2026} covered 3619 bursts; if the
other image is detected by GBM or BAT with probability $\approx0.5$, the search should contain $\approx0.2$--2 lensed
pairs. Finding one is therefore consistent with the expected rate, and a delay of a month is typical of galaxy lenses
\citep{Mao1992}.}

{As an example, take the prior odds per LAT-localized burst, $f\times0.044=4.4\times10^{-6}$ to
$4.4\times10^{-5}$ for $f=10^{-4}$ to $10^{-3}$. The position and time (likelihood ratio 6200) give posterior odds
$O=0.027$--0.27, i.e.\ $P({\rm L}\given D)=O/(1+O)=3$--21\%. The photon-flux lightcurve multiplies the odds by 1030, the
energy-resolved lightcurve by 70--120 and the spectrum by 4--6, so that
\begin{equation}
\begin{aligned}
O&=(4.4\times10^{-6}\ {\rm to}\ 4.4\times10^{-5})\times6200\\
&\quad\times1030\times(70\ {\rm to}\ 120)\times(4\ {\rm to}\ 6)\\
&\approx8\times10^{3}\ {\rm to}\ 2\times10^{5},
\end{aligned}
\end{equation}

and $P({\rm L}\given D)=0.9999$--0.99999.} The positional coincidence alone does not establish a lens: strongly lensed bursts are so rare that a chance coincidence in a $0.4$~deg$^2$ circle within a month is still $\approx4$--40 times more likely than a lensed counterpart. {No GBM trigger matches the extra images that a four-image lens would produce (Section~\ref{sec:lens}). If lensed, the fits give four images in {$\approx36\%$ of cases (33--55\%)}, and both extra images would be missed (Earth occultation, SAA) with probability {$\approx0.17$} (Section~\ref{sec:extra}), so the non-detection has probability {$1-0.36\times0.83=0.70$} if lensed and 1 if unrelated; with it the probability of lensing is {0.9998--0.99999}.} Even with GBM localizations only, the lightcurve and spectrum give {0.995--0.9999}. The estimate is limited by the prior, uncertain by an order of magnitude, and it considers only the alternative of an unrelated burst. {A source that produces two similar bursts a month apart can be tested separately. If \grbB{} were a second, unlensed burst of the same source, intrinsically fainter by $r=3.14$, the relations of Section~\ref{sec:z} would predict a peak energy lower by $r^{0.49}\approx1.8$ (from 101 to $\approx58$~keV; Comptonized fit to the two pulses) and a spectral lag longer by $r^{0.90}\approx2.8$ (from 114 to $\approx320$~ms). Lensing predicts no change in either. The lag of \grbB{} is $100\pm64$~ms, and its spectrum is consistent with the peak energy of \grbA{}. Taken together the two are $\approx6$--10 times more likely if the pair is lensed, with the scatter of the relations included (0.2~dex in each; $\approx80$--130 without it). This disfavors a repeating source but does not exclude it, and it relies on relations found for different bursts, not for repeated bursts of one source.} An instrumental coincidence is not included.

{\subsection{Trials factor of the search}\label{sec:trials} 
{The $p$-values of Section~\ref{sec:chance} give the probability that two unrelated bursts match at least as well as \grbA{} and \grbB{} do. There we consider this pair alone, as if no other pair had been examined. In reality, the pair was identified in a search of a large number of pairs, and it was singled out {because of} its favorable lensing indicators. Even if each unrelated pair has only a small probability of matching by chance, the probability that \emph{some} pair will match grows with the number of pairs examined (the ``look-elsewhere effect''). The $p$-value of a single pair therefore overstates the significance of the discovery, and has to be corrected for the number of trials.

The relevant quantity is the number of unrelated pairs expected to pass all of our tests anywhere in the search, $N_{\rm false}$. If $N_{\rm false}\ll1$, a chance match is unlikely even after the entire search is taken into account; if $N_{\rm false}\gtrsim1$, a pair like this one would be expected without any lensing. We calculate $N_{\rm false}$ in three steps: the probability that a given burst has an unrelated counterpart at a compatible position and time, the number of such coincidences among all the bursts searched, and the fraction of these that also match in lightcurve and spectrum.

\emph{Step 1: one template.} Take one burst of the search as the template (the role of \grbA{}). If $R_{\rm GRB}$ well-localized
bursts are detected per year, and we accept delays up to $\pm T$, the number of possible counterparts is
\begin{equation}
n=2\,T R_{\rm GRB} .
\label{eq:ncand}
\end{equation}
An unrelated counterpart falls inside a circle as small as the LAT 90\% circle of \grbA{} with probability $q=\Omega/41\,253~{\rm deg}^2=9.9\times10^{-6}$ (Section~\ref{sec:chance}), and misses it with probability $1-q$. The probability that all $n$ bursts will miss our template is $(1-q)^n$. At least one will match the location with probability
\begin{equation}
P_{\rm pos}=1-(1-q)^{n}\approx n\,q .
\label{eq:ppos}
\end{equation}

\emph{Step 2: all templates.} \citetalias{Buccellato2026} compared 3619 GRBs from the Fermi and Swift catalogs, ranked by
the overlap of their localizations. We count each of them as a template, $N_{\rm temp}=3619$, and ask of each the same
positional coincidence as observed for \grbA{}. Their search required a LAT or Swift position for at least one burst of
each pair; counting all 3619 bursts as templates is therefore conservative. The expected number of unrelated pairs that are aligned this well is
\begin{equation}
N_{\rm align}=N_{\rm temp}\,P_{\rm pos}.
\label{eq:nalign}
\end{equation}

\emph{Step 3: the other tests.} An aligned but unrelated pair must also match in the lightcurve and in the spectrum. This has
probability $P_{\rm match}=P_{\rm lc}P_{\rm E}P_{\rm spec}={(0.5}$--${1.1)\times10^{-7}}$ (Section~\ref{sec:chance}), independent of the
position, so by Equation~(\ref{eq:chain})
\begin{equation}
N_{\rm false}=N_{\rm align}\,P_{\rm match}=N_{\rm temp}\,P_{\rm pos}\,P_{\rm lc}P_{\rm E}P_{\rm spec}.
\label{eq:nfalse}
\end{equation}
The number of chance pairs follows a Poisson distribution with this mean, so the probability that the search finds at least one is
\begin{equation}
P(\geq1\given{\rm U})=1-e^{-N_{\rm false}}\approx N_{\rm false},
\end{equation}
because $N_{\rm false}\ll1$. This is the post-trial $p$-value (the false-alarm probability) of the claim, which we convert to a
one-sided Gaussian significance as before.}

{\emph{The result.}} Galaxy scale lenses produce delays of up to about a year, so we take {$T=1$~yr. With $R_{\rm GRB}\approx90$~yr$^{-1}$ (Section~\ref{sec:chance}),
\begin{equation}
\begin{aligned}
n&=2\times1\times90=180,\\
P_{\rm pos}&=1-(1-9.9\times10^{-6})^{180}=1.78\times10^{-3},\\
N_{\rm align}&=3619\times1.78\times10^{-3}=6.4,\\
N_{\rm false}&=6.4\times{(0.47\mbox{--}1.09)\times10^{-7}}\\
&={(3.0\mbox{--}7.0)}\times10^{-7},
\end{aligned}
\end{equation}
or {$4.8$--$5.0\sigma$}. The search is expected to contain about six unrelated pairs aligned as well as this
one, but the chance that any of them also has the same lightcurve and spectrum is less than one in {a million}. With GBM
localizations only, 600--1080 unrelated pairs would be aligned as well as \grbA{} and \grbB{} are in the GBM map; the
LAT position of \grbA{} removes more than 99\% of them.

\emph{Effective number of trials.} The pre-trial value of Section~\ref{sec:chance}, $p=P_{\rm pos}(\pm30~{\rm d})\,P_{\rm match}={(0.7}$--${1.6)\times10^{-11}}$, is for one template and a $\pm30$~d window. Relative to it, the effective number of trials is
\begin{equation}
\frac{N_{\rm false}}{p}\approx3619\times\frac{365}{30}\approx4.4\times10^{4},
\end{equation}
the number of templates times the ratio of the delay windows.}

{\emph{Other delay windows.} The choice of $T$ enters only through $n$. The $\pm30$~d window, set after the delay was known, has $n\approx15$, $N_{\rm align}=0.53$ and $N_{\rm false}={(2.5}$--${5.8)}\times10^{-8}$ ({$5.3$--$5.4\sigma$}). Without any window, each template can be paired with all $n=90\times18.4\approx1660$ bursts of the 18.4~yr search ($6.0\times10^6$ pairs in total), which gives $N_{\rm align}\approx59$, consistent with the 42--94 that \citetalias{Buccellato2026} estimate for their overlap ranking, and $N_{\rm false}={(2.8}$--${6.4)}\times10^{-6}$ ({$4.4$--$4.5\sigma$}; {$4.3$--$4.6\sigma$} for 42--94).} If the ranking also used lightcurve similarity, this does not change $N_{\rm false}$: our tests are applied to every positional candidate in the same way, whatever the order in which the candidates were inspected.

\emph{Choices made in the tests.} We compared several bands, data products and pulse forms, and quote ranges rather than the
best values. The tests are strongly correlated, and we estimate that these choices are equivalent to a few
independent trials; {multiplying $N_{\rm false}$ by 3} lowers the $\pm1$~yr value to {$4.6$--$4.8\sigma$}.

The post-trial significance of the claim is therefore $\approx5\sigma$ for a search of the GBM and Swift catalogs with a
delay window of $\pm1$~yr. The trials factor does not apply to the probability of lensing (Section~\ref{sec:post}), which is computed for one LAT-localized burst.}

\subsection{Summary}\label{sec:signif}
Table~\ref{tab:signif} collects the measures of significance.

\begin{table*}
\centering\footnotesize
\caption{Significance of the pair: summary. Highlighted: the main values; all tests (lightcurve, spectrum, position and time) give the pre-trial, the search with a $\pm1$~yr delay window the post-trial significance.}\label{tab:signif}
\begin{tabular}{lllc}
\hline\hline
Measure & Data & Value & Section \\
\hline
\multicolumn{4}{l}{\emph{Bayes factor, common vs.\ independent shapes} ($>0$ favors a common shape; very strong if $>5$)} \\
\rowcolor{gray!20}\quad Photon-flux pulse fit & GBM photon flux, 50--300~keV & $\mathbf{+7.4\pm0.3}$ & \ref{sec:bayes} \\
\rowcolor{gray!20}\quad Temporal benchmark & GBM and BAT counts, 15--350~keV & $\mathbf{+23.6\pm0.4}$ & \ref{sec:bayes} \\
\quad Same data, four pulses & GBM and BAT counts, 15--350~keV & $+29.6\pm0.5$ & \ref{sec:bayes} \\
\quad Lightcurve, all photon-flux fits & GBM, 10--1000 and 50--300~keV & $+5.2$ to $+10.7$ & \ref{sec:bayes} \\
\quad Lightcurve, counts & GBM NaI, 50--300~keV & $+8.9$ to $+11.1$ & \ref{sec:bayes} \\
\quad Lightcurve, across instruments & GBM and Swift/BAT, 50--300~keV & $+15.3$ (rate), $+16.9$ (counts) & \ref{sec:bayes} \\
\quad Spectrum, time-integrated & GBM and BAT, $-0.5$ to 7.9~s & $+2.1\pm0.1$ & \ref{sec:spec} \\
\hline
\multicolumn{4}{l}{\emph{$p$-value: probability that an unrelated burst matches at least as well} (one-sided $\sigma$)} \\
\quad Lightcurve & GBM photon flux, two bands & $1.3\times10^{-4}$ ($3.7\sigma$) & \ref{sec:chance} \\
\quad + energy-resolved & GBM counts, three bands, 12--290~keV & $(4.4$--$7.4)\times10^{-7}$ ($4.8$--$4.9\sigma$) & \ref{sec:chance} \\
\quad Spectrum, among lightcurve matches & Comptonized, GBM and BAT & $0.11$--$0.15$ ($1.0$--$1.2\sigma$) & \ref{sec:chance} \\
\quad Position and time & afterglow in LAT 90\% circle, $\pm30$~d & $1.5\times10^{-4}$ ($3.6\sigma$) & \ref{sec:chance} \\
\quad Lightcurve and spectrum & & $(0.5$--$1.1)\times10^{-7}$ ($5.2$--$5.3\sigma$) & \ref{sec:chance} \\
\rowcolor{gray!20}\quad All tests (pre-trial) & & $\mathbf{(0.7}$--$\mathbf{1.6)\times10^{-11}}$ ($\mathbf{6.6}$--$\mathbf{6.8\sigma}$) & \ref{sec:chance} \\
\rowcolor{gray!20}\quad Search, delay window $\pm1$~yr (post-trial) & 3619 GRBs, chance pairs & $\mathbf{(3.0}$--$\mathbf{7.0)\times10^{-7}}$ ($\mathbf{4.8}$--$\mathbf{5.0\sigma}$) & \ref{sec:trials} \\
\quad same, $\pm30$~d & chance pairs & $(2.5$--$5.8)\times10^{-8}$ ($5.3$--$5.4\sigma$) & \ref{sec:trials} \\
\quad same, all pairs (18.4~yr) & chance pairs & $(2.8$--$6.4)\times10^{-6}$ ($4.4$--$4.5\sigma$) & \ref{sec:trials} \\
\hline
\multicolumn{4}{l}{\emph{Probability that the pair is lensed} (strong-lensing fraction $f=10^{-4}$--$10^{-3}$)} \\
\quad Position and time only & & 0.03--0.21 & \ref{sec:post} \\
\rowcolor{gray!20}\quad Position, time, lightcurve and spectrum & & $\mathbf{0.9999}$--$\mathbf{0.99999}$ & \ref{sec:post} \\
\quad + no further images detected & & {0.9998--0.99999} & \ref{sec:post} \\
\hline
\end{tabular}
\par\smallskip
\parbox{0.92\textwidth}{\footnotesize N05, N96: the pulse forms of Section~\ref{sec:bayes}. }
\end{table*}

\section{Lens models} \label{sec:lens}

We first describe the candidate lens galaxy, then derive what the delay and the flux ratio imply for the lens.

\begin{figure*}
\plotone{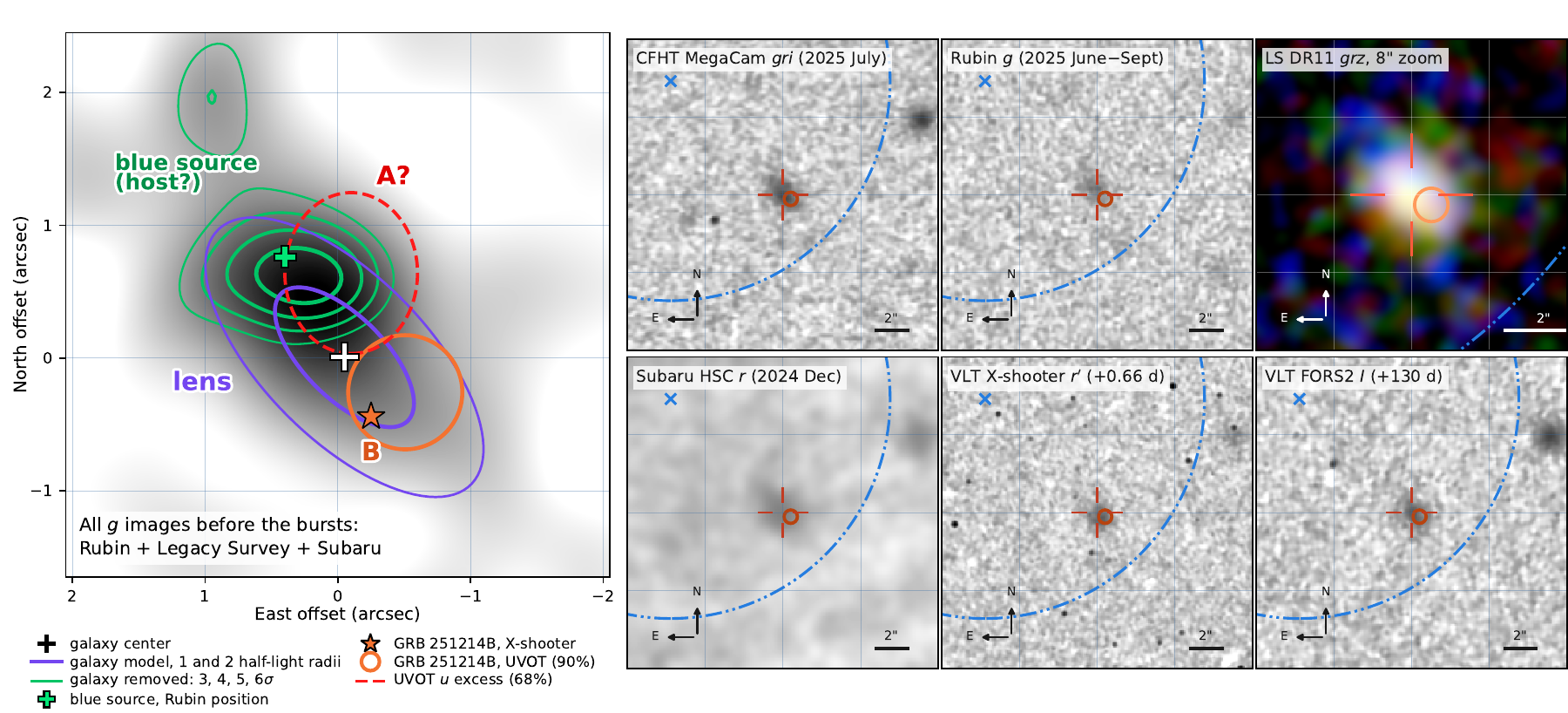}
\caption{{Images of the lens galaxy. Large panel: all the $g$-band images taken before the bursts, combined: Rubin DP2 (2025 June--September), Legacy Survey (LS) DR11 and Subaru HSC (2024 Dec.). Each image is weighted by its noise and sharpness, and the result has a resolution of $1.1''$.  Purple ellipses: the model of the galaxy, at one and two half-light radii. Green contours: the light left after the galaxy is removed, with scaled Rubin $i$ image subtracted, at 3, 4, 5 and 6 times the noise of the sky. Green cross: the blue source of Section~\ref{sec:second}.  Small panels : CFHT MegaCam $gri$, which we use for the lens models ($0.65''$ seeing), Rubin $g$, LS $grz$, Subaru $r$ (smoothed; $1.6''$ seeing), and the VLT acquisition images with X-shooter (0.66~d after \grbB{}, with the afterglow) and FORS2 (130~d after). All images except the VLT ones predate the bursts. In the small panels: blue dash-dot circle and cross is XRT source~4 of \grbA{} ($14.1''$).} \label{fig:imaging}}
\end{figure*}

\paragraph{The lens galaxy.}\label{sec:galaxy} {The galaxy at the UVOT position of \grbB{} is detected in archival images taken years before the bursts, so it can be securely identified without afterglow contamination (Figure~\ref{fig:imaging}). It is resolved in the Legacy Survey (exponential profile, half-light radius $0.70\pm0.04''$, axis ratio $\approx0.5$; $g=23.70$, $r=22.37$, $z=21.12$) and detected in the near- and mid-infrared ($K_s=18.0$ Vega, $W1=19.54$ AB), but not in the ultraviolet or radio. Its red colors ($g-K_s\approx3.8$ AB) fit an evolved or dusty galaxy at $z\approx0.7$  and  we will identify it as the lens. \citet{GCN43131} noted that the Legacy Survey counterpart may consist of two components $\sim1''$ apart. {The images of Figure~\ref{fig:imaging} do not resolve a second component, but when the galaxy is subtracted, the Rubin $g$ image shows a faint blue source to the north-east (Section~\ref{sec:second}). The Legacy Survey} $g$-band light is offset by {$0.33\pm0.09''$} {in the same direction}{, and \citetalias{Buccellato2026} find a similar offset ($0.48''$, $3.2\sigma$)}.}

\paragraph{Singular isothermal sphere (SIS).} {The SIS is the simplest model of a galaxy as a lens: a spherical mass distribution whose density falls as the inverse square of the distance from the center, so that the velocity dispersion of its stars is the same at all radii. {We use it as an intermediate step towards the more complete elliptical model below: it has simple formulas, and shows what mass and image positions the delay and the flux ratio require.}
The images lie on opposite sides of the lens at
$\theta_\pm=\theta_{\rm E}\pm\beta$, the leading image is the brighter one, as observed, with $r=\theta_+/\theta_-=3.14^{+0.26}_{-0.23}$ (Section~\ref{sec:specratio}),
and $\Delta t=8GM_{\rm E}(1+z_{\rm L})\,c^{-3}\,(r-1)/(r+1)$, where $M_{\rm E}$ is the projected mass inside the
Einstein radius $\theta_{\rm E}=4\pi(\sigma_v/c)^2D_{\rm LS}/D_{\rm S}$ ($\sigma_v$: velocity dispersion of the
lens; $D_{\rm S}$, $D_{\rm LS}$: angular-diameter distances to the source and from the lens to the source), and $\beta$ is the angular offset of the source from the lens center. At
$z_{\rm L}=0.70$, $M_{\rm E}=(7.3\pm0.4)\times10^{10}\,M_\odot$, largely independent of $z_{\rm S}$ (the uncertainty comes from the flux ratio, because the delay is known much more precisely; Section~\ref{sec:delay}); for $z_{\rm S}=1$--4 this gives $\theta_{\rm E}=0.3$--$0.5''$,
$\sigma_v\approx210$--160~km~s$^{-1}$ and an image separation of 0.6--1.0$''$, consistent with the $1.10\pm0.44''$ of
{\citetalias{Buccellato2026}}. The flux ratio is the ratio of the magnifications, $r=\mu_A/|\mu_B|$. For an SIS it also gives the magnification of each image, $\mu_A=2r/(r-1)=2.9\pm0.1$ and $|\mu_B|=2/(r-1)=0.9\pm0.1$. The errors include only the uncertainty of $r$; the elliptical model below allows a wider range.}

\begin{figure*}
\centering\includegraphics[width=\textwidth]{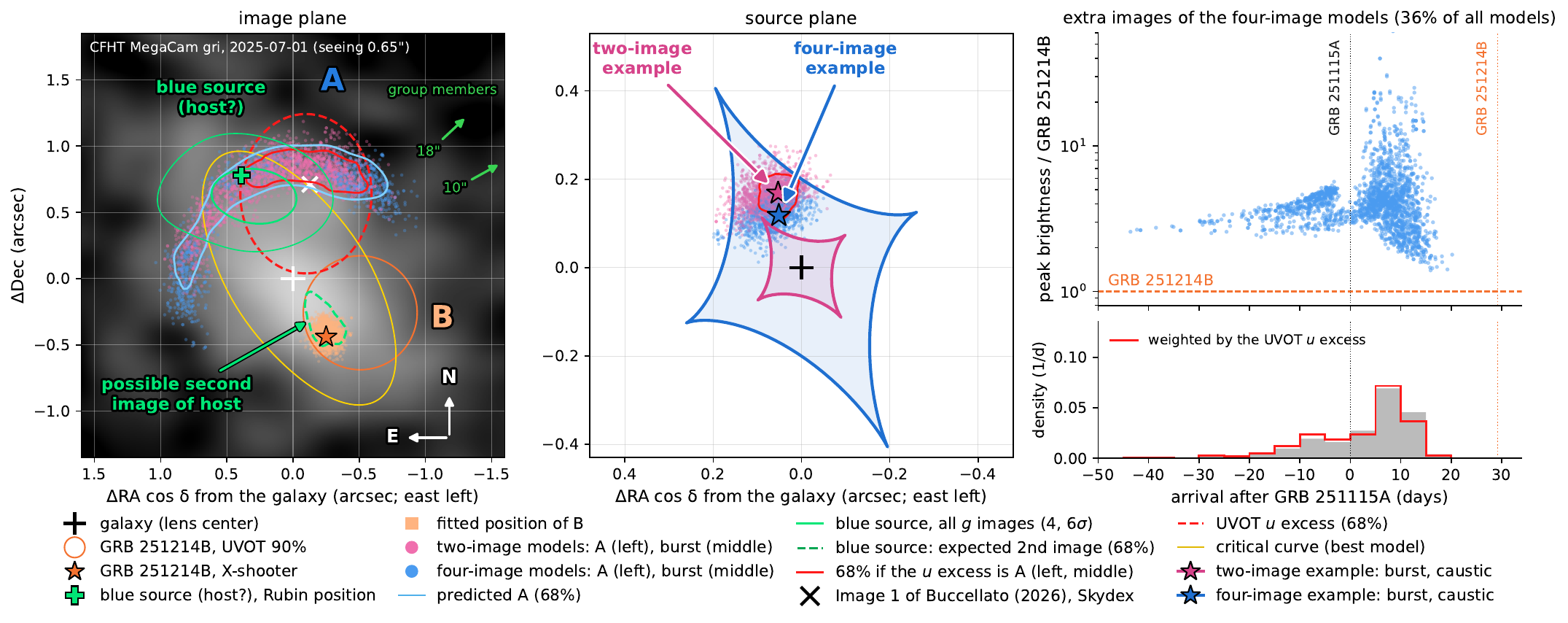}
\caption{{Lens fit (singular isothermal ellipsoid with external shear, $z_{\rm S}=2.6$) to the lens center, the position of B, the delay and the
flux ratio. Each point is one posterior model. Left: image plane. The size of the blue source contours is set by the $1.1''$ resolution (Section~\ref{sec:second}). Middle: source plane, with one typical model of each kind. The burst is outside the small caustic of the rounder lens, but inside
the large caustic of the flatter one. Every other model has its own caustic (not shown). Right: the two extra images of the four-image models; delays include $1-\kappa_{\rm ext}$. Gray: all four-image models. Solid red (all panels): models weighted by the
agreement of A with the UVOT $u$ excess (Section~\ref{sec:uvotA}).} \label{fig:lenssky}}
\end{figure*}

\paragraph{Elliptical lens with external shear, fitted {to the delay and the flux ratio}.} {The singular isothermal ellipsoid is the flattened version of the SIS, and the external shear describes the stretching of the images by the gravity of neighboring galaxies. We use this model because the light of the galaxy is clearly elongated and it has close neighbors.  Compared to the SIS model, it can also produce four images.} {It is also the most complex model we can use given the data: it already has more free parameters than the delay, the flux ratio and the positions of the lens and \grbB{} can constrain, so we need priors on the shape of the lens and the shear.} {We use \texttt{lenstronomy} \citep{Birrer2018,Birrer2021} to fit this model} to {four measurements: (1) the time delay, i.e.\ the model must have an image A that arrives 29.2348~d before B; (2) the flux ratio, $|\mu_A/\mu_B|=r=3.14^{+0.26}_{-0.23}$ (Section~\ref{sec:specratio}); (3) the lens center, from the images taken before the bursts ($\pm0.05''$); and (4) the position of image B, from the VLT/X-shooter images ($\pm0.06''$; see below). The measured delay is practically exact, but we allow the model delay to vary slightly around its value because of the uncertainties of the external convergence (4.2\%, see below) and of $H_0$ (1\%). For the same geometry the delay grows as $\theta_{\rm E}^2$, so it constrains the mass of the lens. The position of A is an outcome of the fit.}

\emph{Position of B from X-shooter.} The VLT/X-shooter acquisition images, taken 0.66~d after \grbB{}, contain the galaxy and the afterglow. We fit them with the galaxy, with its shape fixed to that of the images taken before the bursts, and a point sourced. The $g'$, $r'$ and $z'$ images give the same position, and $r'$ and $z'$ together place the afterglow at $(-0.25\pm0.06, -0.44\pm0.06)''$ (east, north) from the Legacy Survey position, $0.51\pm0.07''$ (3.7~kpc) from the center of the galaxy. The point source contributes $39\pm5\%$ ($r'$) and $31\pm5\%$ ($z'$) of the light. The position is within the UVOT error circle and $0.1''$ from that of \citet{skydex508}, who identified the south-western component of the $z'$ image with the afterglow.

{The priors are uniform in $\theta_{\rm E}$ (0.2--2.5$''$) and in the axis ratio $q$ (0.4--1), and Gaussian in the position angle, around that of the light ($41\pm4^\circ$ east of north, axis ratio 0.48, from the CFHT image of Figure~\ref{fig:imaging}; we use $\sigma=25^\circ$). We take $z_{\rm L}=0.70\pm0.07$, $z_{\rm S}=2.6$ and $H_0=67.4$~km~s$^{-1}$~Mpc$^{-1}$. The galaxy is likely a member of a poor group: four galaxies with photometric redshifts consistent with $z\approx0.7$ lie within $30''$, where 0.7 are expected. From their luminosities we estimate an external shear of $|\gamma|\approx0.03$ (Gaussian prior, $\pm0.015$ per component) and an external convergence of $\kappa_{\rm ext}=0.05\pm0.04$. The convergence does not change the image positions or the flux ratio, but shortens the delays by $1-\kappa_{\rm ext}$ (the mass-sheet degeneracy; \citealt{Falco1985}). We sample the posterior with \texttt{dynesty} \citep{Speagle2020}.}

{We find $\theta_{\rm E}=0.71\pm0.09''$, an SIS-equivalent velocity dispersion of $206^{+14}_{-12}$~km~s$^{-1}$, and magnifications $\mu_A=3.7^{+2.1}_{-1.1}$ and $\mu_B=1.2^{+0.7}_{-0.3}$. The axis ratio and the shear are weakly constrained beyond their priors. Image A is predicted $0.86\pm0.06''$ from the lens center and $1.25^{+0.15}_{-0.13}{}''$ from B, mostly north and north-east of the galaxy (Figure~\ref{fig:lenssky}); Image~1 of \citet{skydex508} lies within $0.3''$ of the predicted position in 31\% of the samples. \citetalias{Buccellato2026} fit the same lens family and find $\theta_{\rm E}=0.65$--$0.73''$, consistent with ours. The results change little if we ignore the neighbors, or if $z_{\rm S}$ is 3.6 or free ($\theta_{\rm E}=0.70$--$0.75''$, $\mu_A=3.4$--3.8). About 36\% of the solutions produce four images (33--55\% in these variants). With the less precise UVOT position of B ($\pm0.2''$) in place of the X-shooter one, the fit gives consistent but much weaker constraints, $\theta_{\rm E}=0.81\pm0.25''$.}

\paragraph{A mass model from the galaxy's light.} {
The lens models derive their masses from the delay and they cannot address if the mass is enough for the lensing.
Here we estimate it from the light of the galaxy alone. (1) \emph{Stars.}
At $z_{\rm L}=0.70$ the $W1$ and $K_s$ bands sample the rest-frame near-infrared, dominated by the old, low-mass stars
that hold most of the stellar mass. The luminosity and a typical mass-to-light ratio give $\log M_*/M_\odot=10.9\pm0.2$
(Chabrier initial mass function, or $\times1.6$ for a Salpeter-like one). (2) \emph{Dark matter.} The stellar-to-halo mass
relation of \citet{Moster2013} gives a halo of $\log M_{200}/M_\odot=12.6^{+0.9}_{-0.4}$, with the concentration from
\citet{Diemer2019}. (3) \emph{Lensing.} We project the stars (a S\'ersic profile) and the halo (an NFW profile) on the sky;
$\theta_{\rm E}$ is the radius inside which the mean surface density equals
$\Sigma_{\rm cr}=c^2D_{\rm S}/(4\pi G D_{\rm L}D_{\rm LS})$. From 1500 random draws ($z_{\rm S}=2.6$, external shear
$|\gamma|<0.1$) we find $\theta_{\rm E}=0.47^{+0.51}_{-0.21}{}''$, or an SIS-equivalent $\sigma_v=168^{+75}_{-42}$~km~s$^{-1}$,
with more than half of the mass inside $\theta_{\rm E}$ in stars. The galaxy is thus massive enough: an SIS needs $0.47''$ for the
delay and ratio, and the elliptical fit gives $0.71''$, within $1\sigma$. }

\paragraph{Additional images.}\label{sec:extra} 
{
A caustic is a curve in the source plane (at the GRB) where the magnification becomes formally infinite and marks the limit where the number of lensed images changes by two. 
The geometry of the images and the model of the lens is not well constrained. This means the size of the caustic and the position of the source relative to it are poorly constrained{ (Figure~\ref{fig:lenssky}, middle)}. It is thus possible that we have four images.}

{In the four-image solutions of the elliptical lens fit (36\% of the realizations), the two extra images are 0.9--1.8 times as bright as \grbA{}, and 90\% arrive between 14~d before and 14~d after \grbA{} (Figure~\ref{fig:lenssky}). With image A at the UVOT excess (Section~\ref{sec:uvotA}) the range is similar. No GBM trigger between 2025 August and 2026 January matches in position and time except {GRB~251126B \citep{GCN43003}, which is unlikely to be an image (see below)}. As an extra image need not have triggered GBM, we searched the continuous GBM data from 70~d before to 23~d after \grbA{} with the \texttt{targeted search} \citep{Blackburn2015,Kocevski2018,Goldstein2019}. This covered 55\% of that time (the rest being Earth occultation or SAA passages) and would have detected a copy brighter than $\approx15\%$ of \grbA{}. None of the 39 candidates near the LAT position resembles \grbA{}: the best, 60~d before \grbA{} (chance probability 0.003), is 9 times fainter than \grbA{}, fainter than any predicted extra image, and BAT, pointed $25^\circ$ from the position, did not trigger on it}. All model-predicted extra images are brighter than the limit, and all arrive inside the searched window. {GBM and Swift/BAT  together cover 59\% of the window, so both extra images would be missed with probability $\approx0.17$;} the non-detection disfavors, but does not exclude, the four-image solutions. {We also searched the continuous Swift/BAT rate data (4 channel binned lightcurves) for a signal with the shape of \grbA{}. The galaxy was in the BAT field of view, and not behind the Earth, for 14\% of the window; no extra image was found. No GBM candidate falls in the BAT event data saved by GUANO \citep{Tohuvavohu2020}, and the one nearby Swift burst, GRB~251116C, lies $5.2^\circ$ away \citep{GCN42726}.} The GRBs detected and localized by the InterPlanetary Network (IPN) in the same interval were also checked, and none is a counterpart. {Konus-Wind, which did not trigger on either burst, also searched its data for counterparts and found none\footnote{\url{https://gcn.gsfc.nasa.gov/konus.html}; \url{https://gcn.nasa.gov}}.}

\paragraph{{GRB~251126B.}} {GBM triggered on GRB~251126B 11.5~d after \grbA{}, inside the window of extra
images (Figure~\ref{fig:lenssky}), at a position  consistent with the galaxy and with a consistent
duration ($T_{90}=15.1\pm1.9$~s). We find that this GRB is unlikely to be an extra image. Its fluence is 10 times lower than that of \grbA{}, and no four-image
solution of an isothermal lens, for a wide range of parameters, that fit \grbA{} and \grbB{} gives an image at this time fainter than 0.3 times \grbA{}. 

\section{Implications if the pair is lensed} \label{sec:impl}

If the pair is lensed, the lens models of Section~\ref{sec:lens} give the magnification of the source, its
redshift follows from the prompt emission, and the first image should have had a counterpart at other wavelengths.

\subsection{Magnification and energetics} \label{sec:magn}
{In our fitted lens model (the singular isothermal ellipsoid with external shear, Section~\ref{sec:lens}),} the leading image is magnified by $\mu_A=3.7^{+2.1}_{-1.1}$ and the trailing one by $\mu_B=1.2^{+0.7}_{-0.3}$. The intrinsic 10--1000~keV fluence of
the source is then $F_{\rm A}/\mu_A\approx1.0\times10^{-6}$~erg~cm$^{-2}$ (with $F_{\rm A}$ from Section~\ref{sec:obs}). {Corrected in the same way, the isotropic-equivalent energy is $E_{\rm iso}/\mu_A\approx$$1.9$$\times10^{52}$~erg ($z_{\rm S}=2.6$).}

\subsection{{Two lines of sight to one source}} \label{sec:twolines}
The rays that form the two images leave the source
$\delta=|\boldsymbol\theta_{\rm A}-\boldsymbol\theta_{\rm B}|\,(D_{\rm L}/D_{\rm LS})\,(1+z_{\rm L})/(1+z_{\rm S})$
apart \citep{PernaKeeton2009}. For our lens model $\delta=(4.4^{+0.7}_{-0.6})\times10^{-6}$~rad$\approx1''$, meaning only
a fraction $\approx1.3\times10^{-3}\,(\Gamma/300)$ of the $\sim1/\Gamma$ patch of the jet that an observer sees, will be different for the two lines of sight. The two views would differ noticeably only for $\Gamma\gtrsim1/\delta\approx2\times10^5$. In other words  the similarity of the two bursts gives no meaningful constraint on the Lorentz factor. Any difference between them (in flux ratio, spectrum or pulse shape) must therefore
arise on the way, e.g.\ from microlensing, or in the instruments.

\subsection{Redshift of the source} \label{sec:z} 
{Without a spectroscopic redshift, we estimate the redshift of the source from empirical relations for the prompt emission. We de-magnify \grbA{}, and use the lag--luminosity relation \citep{Norris2000,Ukwatta2010,Veres2021}, with the lag of $160\pm52$~ms between 25--50 and 100--300~keV (the energy bands defining the relation in \citealt{Norris2000} are different than those of Section~\ref{sec:lc}, hence the longer lag), to recover $z=3.5^{+1.4}_{-1.1}$. The \citet{Amati2006} relation between the spectral peak energy and $E_{\rm iso}$ gives only a weak constraint, $z=3.3\pm1.9$. The UVOT $u$-band detection of the afterglow of \grbB{} ($u=17.76\pm0.08$) disfavors $z\gtrsim3$, where hydrogen absorption in the host and along the line of sight \citep{Madau1995} would suppress the $u$ band. Combined, $z=2.5^{+0.4}_{-0.6}$ (68\%; 1.4--3.2 at 95\%; Figure~\ref{fig:zsum} in Appendix~\ref{app:redshift}), behind the galaxy at $z\approx0.7$. The lens fits use $z_{\rm S}=2.6$.}

\subsection{A test of the weak equivalence principle} \label{sec:wep}
{The deflection of light and the Shapiro delay are proportional to $(1+\gamma_{\rm PPN})/2$, where $\gamma_{\rm PPN}=1$ in general relativity \citep{Will2014}. If $\gamma_{\rm PPN}$ depended on
the photon energy, against the weak equivalence principle, the delay between the images would differ between two energy bands by} $\delta(\Delta t)=\frac12\Delta\gamma_{\rm PPN}\,\Delta t_{\rm Sh}$, where $\Delta t_{\rm Sh}$ is the
difference of the potential (Shapiro) terms of the two lightcurves{: $\Delta t_{\rm Sh}=\Delta t$ for an isothermal lens, and
$\approx1.25$--0.83$\,\Delta t$ for power-law profiles with slopes $\gamma'=1.8$--2.2. We measured the delay in the four standard
BAT bands with the four-pulse shape of Section~\ref{sec:bayes}, fitting \grbA{} (GBM) and \grbB{} (BAT). The fits give the residual shift $t_{\rm res}$, the small remainder relative to the
29-day difference of the trigger times, which is the same for all bands ($t_{\rm res}$ is the $\Delta t$ of
Table~\ref{tab:bayes}; here $\Delta t$ is the full delay). The values are consistent with a constant ($\chi^2=3.4$ for dof=3; Figure~\ref{fig:banddelay}). 
A linear fit in $\log E$ gives
$\delta(\Delta t)=+9\pm56$~ms from $\approx20$ to $\approx190$~keV, or
$\Delta\gamma_{\rm PPN}=(+0.7\pm4.4)\times10^{-8}$ and $|\Delta\gamma_{\rm PPN}|<0.9\times10^{-7}$ (95\%; $<1.1\times10^{-7}$
for $\gamma'\le2.2$). The different responses of GBM and BAT within a band change the delays by only a few ms. Tests with
single bursts reach $10^{-8}$--$10^{-13}$ \citep{Gao2015,Nusser2016}, but they assume a poorly known potential along the line of sight and
do not cancel the intrinsic lags.}

Another departure from standard physics that would make the delay depend on energy is Lorentz invariance violation (LIV). Our observations do not yield constraints that are comparable to the best available values \citep{Vasileiou2013,LHAASO2024}.

{\begin{figure}
\plotone{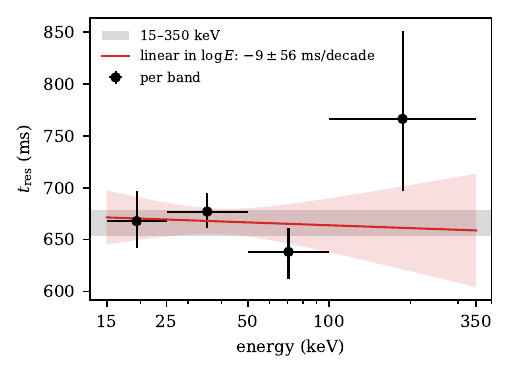}
\caption{The delay in the four standard BAT bands: residual shift $t_{\rm res}$ (relative to the
trigger-time difference; the $\Delta t$ of Table~\ref{tab:bayes}) of the BAT
counts of \grbB{} against the GBM counts of \grbA{}, fitted in each band with the four-pulse shape (posterior median
and 68\%; horizontal bars: the bands). Gray: 15--350~keV. Red: linear fit in $\log E$ ($\pm1\sigma$), which limits
an energy dependence of the lensing delay and hence $\Delta\gamma_{\rm PPN}$. \label{fig:banddelay}}
\end{figure}}

\subsection{The afterglow of the first image} \label{sec:agA}
{Without microlensing (Section~\ref{sec:micro}), the afterglow of \grbA{} should have been brighter than that of \grbB{} by $r$ at the same time after the burst (Figure~\ref{fig:xrt}). The X-ray decay of \grbB{} (Section~\ref{sec:obs}) scaled by $r=2.9$--3.4 predicts
$(8.2$--$9.7)\times10^{-13}$~erg~cm$^{-2}$~s$^{-1}$ for \grbA{} at the time of the XRT source~4 observation. Source 4 is fainter, $(3.6^{+1.6}_{-1.2})\times10^{-13}$, but only has
seven photons ($\approx0.5$ of them expected from the background), and the power law also overpredicts \grbB{} itself at 24~ks, by a factor of 1.6. 

{We compared the count rates directly, interpolating the XRT observations of \grbB{} to 36~ks: source~4 is $1.3^{+0.7}_{-0.5}$ times as
bright as \grbB{} at the same time after the burst (95\%: 0.4--3.0), below $r$ by $\approx1$--$2\sigma$. \citetalias{Buccellato2026} find a similar ratio.
For absorption is to be the cause of the discrepancy we would need $N_{\rm H,excess}\approx(1$--$2)\times10^{22}$~cm$^{-2}$, more than the XRT fit
allows ($<4.2\times10^{21}$~cm$^{-2}$, 90\%; \citealt{Evans2009}). At 96~ks \grbB{} was 2--3 times fainter than source~4, which tentatively
suggests that source~4 faded, as expected for an afterglow.}}

\begin{figure}
\plotone{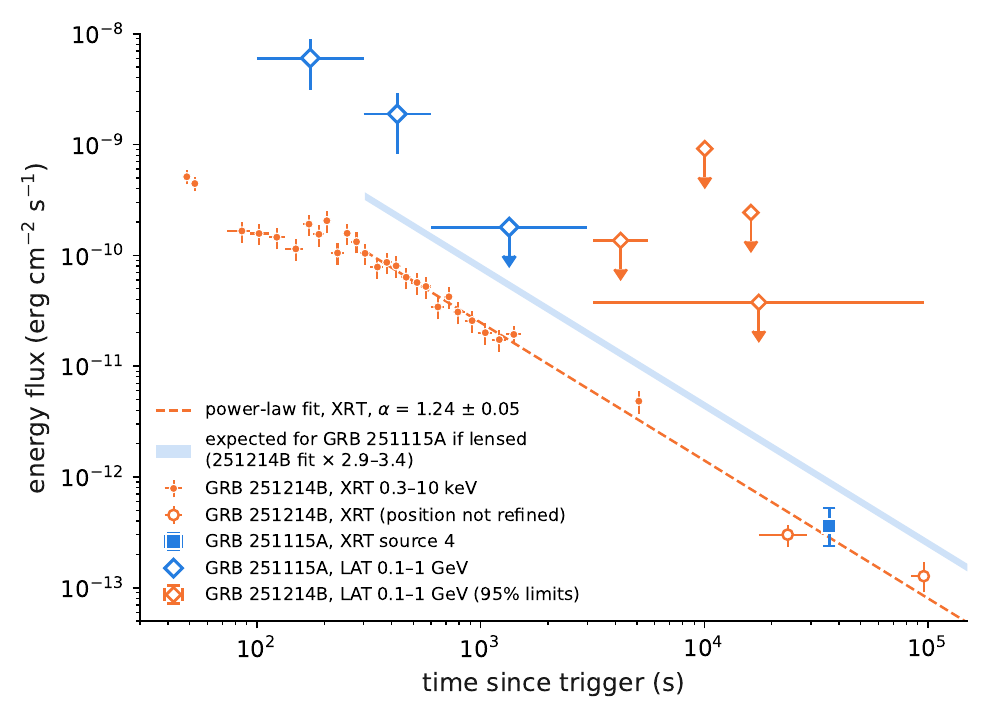}
\caption{{X-ray and GeV afterglows}: X-ray afterglow of \grbB{} (Swift/XRT, 0.3--10~keV, observed flux; orange) with a
power-law fit to the decay after 400~s (dashed), and the afterglow expected for \grbA{} if the pair is lensed (the
fit multiplied by the {flux ratio $r=2.9$--3.4, blue band). {Open circles: less certain fluxes (source position on the detector not measured).} Square: {observed flux of} XRT source~4 of \grbA{}
\citep{GCN42733}. {Blue diamonds: the LAT energy flux of \grbA{}.} {Orange diamonds: 95\% upper limits for \grbB{}  (photon index fixed at $-2$), while its position was in the LAT field of view (at the trigger it was  $97^\circ$ from the LAT boresight)}.} \label{fig:xrt}}
\end{figure}

{\subsection{Microlensing} \label{sec:micro} Each image is seen through the stars of the lens galaxy, and each star is itself a small gravitational lens. A star of $1\,M_\odot$ has an Einstein radius of $\approx2$~microarcseconds (hence the name microlensing), or $\approx4\times10^{16}\,(M/M_\odot)^{1/2}$~cm projected on the source plane, larger than the gamma-ray emitting region. The star splits the image further, into parts far too close to be resolved, and only the change in brightness is observed. Each image can therefore be magnified by an additional, independent microlensing factor, so the prompt-emission flux ratio may differ from the macro-model ratio $\mu_A/\mu_B$, as in the flux-ratio anomalies of lensed quasars \citep{ChangRefsdal1979,MaoSchneider1998}, and constrains the lens model considerably less than its formal error suggests. As the emitting region stays small during the burst, such a factor would be nearly constant, consistent with the ratio being the same in time and energy within $\sim15\%$.

{The afterglow, however, expands and appears as a growing ring. Its magnification changes with time and peaks when the ring crosses a star \citep{LoebPerna1998}. Its size reaches the Einstein radius of a $1\,M_\odot$ star after $\approx5$~days; only later should the flux ratio approach the macro-model value. The X-ray lightcurve of \grbB{} shows no such peak, but in simulations with random star fields (50--80\% of the convergence in stars) only $\approx4$--9\% of the sightlines give a feature detectable by XRT. Microlensing could still have changed the
flux of \grbB{} by up to a factor of $\approx3$--4 (95\%) between 86~s and 96~ks.}

{The host galaxy is much larger than the Einstein radius of a star and is not affected, so its lensed image, once detected, would give the
macro-model ratio. With $0.56^{+0.12}_{-0.24}$ of the mass inside $\theta_{\rm E}$ in stars (Section~\ref{sec:lens}), microlensing typically changes the
prompt ratio by a factor of 1.5--2. A difference between the two ratios would therefore point to microlensing or to dark-matter substructure in the lens.}{ The existing observations cannot test this: the host images are not resolved, and the afterglow of GRB 251115A has at most one X-ray detection, with seven photons.}

\subsection{Millilensing by compact objects} \label{sec:milli}
A compact object of $10^3$--$10^5\,M_\odot$ near one of the lines of sight would split that image into two, with a delay of 0.1--10~s, and add a fainter echo to its lightcurve. Adding a delayed, scaled copy of the four-pulse shape to one image at a time (Section~\ref{sec:bayes}), we find no echo: at
delays of {0.2--8~s its flux is below 1--18\%} of the image. If a fraction $f_{\rm c}$ of the dark matter, with
convergence $\approx0.2$ and $\approx0.5$ at the two images (half of the isothermal value), were in such objects, the
two images would show $\approx3.0\,f_{\rm c}$ detectable echoes for masses of $3\times10^3$--$6\times10^4$$\,M_\odot$
(isolated point lenses). Their absence disfavors $f_{\rm c}=1$ only at the 95\% level, but a few more lensed bursts
would make this a test of compact dark matter inside a galaxy. Stars give delays of $\sim10~\mu$s, unresolved here.

\subsection{A UVOT counterpart of the first image?} \label{sec:uvotA} {\citetalias{Buccellato2026} report a $3$--$4\sigma$ $u$-band excess near the position in the UVOT image of the tiling (1039~s at $T_0+10.05$~h, $7.4'$ off-axis). Our independent analysis gives $u_{\rm AB}=21.62\pm0.32$ at $(-0.10\pm0.33, +0.64\pm0.40)''$ (east, north) from the galaxy center, {$1.1''$} from B, significant at $\approx2.6$--$2.9\sigma$. With a $3''$ PSF it cannot be separated from the galaxy ($u\gtrsim24$) or from B, but it agrees with the lens model: {59\%} of the samples place A within its 68\% error ellipse. It is, however, too bright as \grbB{} was fainter than $u=22.68$ at 2.9~h (Mephisto{; \citealt{GCN43134}}), which with $r=3.1$ predicts $u\gtrsim22.8$--23.2 for A at 10~h, 1.2--1.5~mag fainter than observed. {The excess is not steady light of the galaxy or of the blue source of Section~\ref{sec:second}: the Rubin $u$ image, taken before the bursts, has $u>23.0$  within $2.5''$ of its position, at least 1.4~mag fainter. It is thus either a transient or a noise fluctuation.} If the excess is image A, the $u$ band of B is suppressed by $\gtrsim1.2$~mag more than that of A, which needs $\Delta A_V\approx0.4$--0.6~mag of dust in the lens along the path of B, in line with the reddening and absorption of B.}

The afterglow of \grbB{} is absorbed in X-rays and, from its Mephisto $g-z$ color \citep{GCN43134}, $\approx1.7$~mag redder than expected. Dust and gas in the lens, whose center image B passes at $0.51\pm0.07''$ (3--4~kpc), could explain this with $A_V\approx1.6$--1.8~mag \citep{Pei1992} and $N_{\rm H}\approx2\times10^{22}$~cm$^{-2}$, and would affect image A differently. Absorption in the host is equally possible.

\subsection{{A blue source near the predicted first image}} \label{sec:second}
{{The images show a faint blue source $\approx0.9''$ north-east of the center of the lens galaxy, in the region where the lens model predicts image A. The first hints came from the $g$-band offset in the Legacy Survey (Section~\ref{sec:galaxy}) and from FORS2.} Along the FORS2 slit (159~d after
\grbA{}) a disc plus a point source $1.0''$ north-east of the center, bluer than the galaxy, fits better than a disc
alone ($\approx3.5\sigma$). The slit covers the predicted position of A in $\approx57\%$ of the samples. 
{The images of Rubin Data Preview 2 \citep{RubinDP2}, taken in 2025 June--September, before both bursts, confirm this source. A fit of the galaxy and a point source to the $ugrizy$ images places it at $(+0.39\pm0.07, +0.78\pm0.07)''$ (east, north) from the Legacy Survey position of the galaxy, with $g=24.7\pm0.2$ ($\approx6\sigma$) and $r=25.2\pm0.3$ ($\approx3.5\sigma$); it is not detected in the other bands.  In the Legacy Survey $g$ image alone the source appears at the same place, at $3.4\sigma$ (Figure~\ref{fig:imaging} shows the combined $g$ image). A joint fit of the Subaru and Legacy Survey images, without Rubin, gives a consistent position, $(+0.8\pm0.4, +1.1\pm0.4)''$, and $g\approx24.6\pm0.3$. The source is bluer than the galaxy ($g-r\approx-0.5\pm0.4$, compared with 1.5) and lies on the opposite side of the galaxy from \grbB{}. As it was there before the bursts, it is not the afterglow. The source could be the lensed GRB host galaxy or part of the lensing galaxy, or a small companion. A spectral measurement would be needed to distinguish these possibilities. If it is the lensed GRB host, the lens model predicts a second, fainter image of it near \grbB{} (typically $0.16''$ away; Figure~\ref{fig:lenssky}), with $g\approx26.9$ (26.0--28.4), about 0.13 times as bright. This is too faint and too close to the lens galaxy for the present images, but deep imaging at $\lesssim0.1''$ resolution, e.g.\ with HST, could detect it and confirm the lensing.}

\subsection{Prospects for a time-delay distance} \label{sec:h0}
The unique promise of the gravitational lensing time delay is the measurement of the Hubble constant, $H_0$ \citep{Refsdal1964}. {The time delay measurement alone is not sufficient: accurate positions, redshifts and lens mass models are also needed.} Imaging at $\lesssim0.1''$ resolution would measure the image (GRB host galaxy) and
lens positions. With these positions and a lens model, the delay would give the time-delay distance (Section~\ref{sec:lens}), and with the spectroscopic redshifts of the lens and the source, $H_0$. Given accurate positions, the precision would be set by the lens model and the line-of-sight mass (the mass-sheet degeneracy;
\citealt{Falco1985}), which {can add up to $\approx10\%$}{; for the group around the lens, $\kappa_{\rm ext}\approx0.05\pm0.04$ (Section~\ref{sec:lens}), so the group must be characterized, e.g.\ with spectroscopic redshifts of its members}. The 0.03~s uncertainty of the time delay measurement has virtually no contribution to the $H_0$ error. 

{In a mock analysis we placed image A at the blue source (Section~\ref{sec:second}) and image B at its X-shooter position (Section~\ref{sec:lens})}, and refitted the elliptical isothermal lens with external shear, with priors on the axis ratio, position angle ($\pm0.1$, $\pm10^\circ$) and the weak shear ($\pm0.006$) around the true values of the simulation, {with the lens and source redshifts known, and with assumed $H_0=67.4$~km~s$^{-1}$~Mpc$^{-1}$.} This assumes that the blue source is an image of the host and, for simplicity, that image A lies close to its center. The data only require A to be somewhere within the host image and, if the UVOT excess is image A, also within the UVOT error ellipse  (Figure~\ref{fig:lenssky}). With the image and lens positions measured to $0.005''$ (e.g. as with HST astrometry), $H_0$ is recovered to $\pm4\%$ ({Figure~\ref{fig:h0forecast}}). If astrometric precision is $0.02''$ then $\pm15\%$; if $0.05''$ then $\pm31\%$ and if $0.1''$ then $\pm48\%$. These precisions refer to the position of the burst, not of the center of the host. The burst is currently located only by the afterglow of \grbB{}, to $\pm0.06''$, so sharp images of the host help fully only if the burst can be placed more precisely within it. With the slope of the mass profile free ($\gamma'=1.7$--2.3) the $0.005''$ case degrades to $\pm16\%$, and the median is 17\% too high, so the profile must be constrained independently. This can be done e.g. from extended arcs of the lensed host or from stellar kinematics. This exercise   illustrates what deep imaging would allow for $H_0$ measurement. 

{\begin{figure}
\centering
\includegraphics[width=\columnwidth]{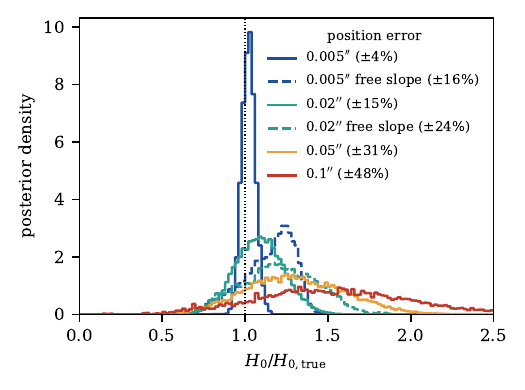}
\caption{Forecast posteriors of $H_0$ (relative to the input value of the mock, 67.4~km~s$^{-1}$~Mpc$^{-1}$) from the mock lens analysis with image A at the blue source and image B at its X-shooter position, for image and lens positions measured to $0.005''$--$0.1''$. Solid: isothermal profile; dashed: slope of the profile free ($\gamma'=1.7$--2.3). The 68\% half-widths are given in the legend.}
\label{fig:h0forecast}
\end{figure}}

\section{Conclusions} \label{sec:concl}
{We tested the hypothesis that \grbA{} and \grbB{} are two images of one lensed burst with the Fermi and Swift
data: the positions, lightcurves, spectra and flux ratio all behave as lensing requires, and an unrelated burst would
rarely match this well.} Our main findings are:
\begin{enumerate}[leftmargin=*]
\item \emph{Position and lightcurves.} The UVOT afterglow of \grbB{} lies $2'$ from the center of the LAT error circle
of \grbA{}. The two lightcurves have the same, relatively complex structure (a broad first episode with a shoulder, a separated sharp pulse and a soft tail) and are consistent with one shape scaled by a constant factor.
\item \emph{Significance} (Table~\ref{tab:signif}). {A common lightcurve shape is preferred over independent shapes by $\ln{\rm BF}=+7.4$ (photon-flux pulse fit), {$+23.6$} (temporal benchmark) and {$+29.6$} (four pulse fit). An unrelated burst matches the lightcurve and spectrum of \grbA{} with $p=(0.5$--$1.1)\times10^{-7}$ {($5.2$--$5.3\sigma$), and also the position and time with $p=(0.7$--$1.6)\times10^{-11}$ ($6.6$--$6.8\sigma$ pre-trial; $\approx5\sigma$ after correcting for a search with a $\pm1$~yr delay window)}. The pair is lensed with probability $>0.9998$ for strong-lensing fractions of $10^{-4}$--$10^{-3}$.}
\item \emph{Flux ratio and spectra.} The photon-flux ratio is {$F_{\rm A}/F_{\rm B}=3.14^{+0.26}_{-0.23}$ from the joint spectral fit ($3.33^{+0.52}_{-0.42}$ in the
photon-flux pulse fit)}, with no significant energy dependence. The
spectra of \grbB{} are consistent with those of \grbA{}, including the hard-to-soft evolution and the spectral lags. Interestingly a joint spectral fit is possible across GRBs separated by a month.
\item \emph{Delay.} The barycentric delay is 29.2348~d ($2525886.51$~s). It is measured to $\pm0.01$~s ($\pm0.03$~s between count-based fits), a fractional precision of $\sim10^{-8}$, about $10^6$ times better than the delays of lensed supernovae.
\item \emph{Lens.} The galaxy is massive enough to be the lens. An isothermal lens with $\sigma_v\approx160$--210~km~s$^{-1}$
would produce the delay and ratio, but it would place \grbB{} $0.23''$ from the galaxy (for $z_{\rm S}=2.6$), and we measure $0.51\pm0.07''$. An elliptical lens with external shear fitted to the delay, the flux ratio and the positions of the
galaxy and of \grbB{} has $\theta_{\rm E}\approx0.7''$, magnifies the first image {$\approx4$} times and predicts it
$\approx0.9''$ north-east of the galaxy. Rubin images from before the bursts show a faint blue source there, which may be the lensed host galaxy.
\item \emph{Further images.} In about a third of these models two further images, 0.9--1.8 times as bright as
\grbA{}, would have arrived within weeks of it. No GBM trigger matches them ({GRB~251126B}, the only candidate in
position and time, is {10 times fainter than \grbA{}}), and a search of the continuous GBM data found no copy
brighter than $\approx15\%$ of \grbA{} while the source was visible.
\item \emph{Source.} Empirical relations and the UVOT $u$ detection place
 the source at {$z=2.5^{+0.4}_{-0.6}$}, behind the galaxy at $z_{\rm phot}\approx0.70$; the intrinsic
fluence, $\approx10^{-6}$~erg~cm$^{-2}$, is ordinary. 
The two images view the source along directions only
$4\times10^{-6}$~rad ($\sim1''$) apart. {The delay is the same in four energy bands, which limits a violation of the weak equivalence
principle to {$|\Delta\gamma_{\rm PPN}|<0.9\times10^{-7}$} between $\approx20$ and $\approx190$~keV.}

\end{enumerate}
The gamma-ray data strongly favor a common origin of the two lightcurves. {With the {burst} and lens positions measured to $\sim0.005''$ and spectroscopic redshifts,}
the delay would give $H_0$ to $\approx4$--16\%, limited by the lens model rather than by the delay.

Lensing echoes of transients are a rare confluence of light, gravity, timing precision and fortunate geometric alignment.  Lensed GRBs have been sought since  the  GRBs were discovered, as proof of their cosmological origin. More than three decades of searches in the BATSE, Konus-Wind, Swift and GBM data found no convincing galaxy-scale pair. With a lensing fraction of order $10^{-4}$--$10^{-3}$ and $\gtrsim10^4$ bursts detected, the first lensed pair was always expected to be right around the corner and considerable effort was put into the hunt for them (including by some of the authors). We are delighted that \grbA{}/\grbB{}, found by C. Buccellato, will surely end this hunt; we appreciate that the search was published openly, and hope that this characterization of the gamma-ray signal adds to the discovery and helps unleash the potential of lensed transients.

\begin{acknowledgments}
This work made use of data supplied by the HEASARC and of GCN Circulars.
{We thank the Fermi and Swift teams for public data access.} {We used Claude Opus 5.5 and 5.6 (Anthropic) for help with coding and analysis.} {The UAH co-authors gratefully acknowledge NASA funding from cooperative agreement 80NSSC25M0084. The USRA co-authors gratefully acknowledge NASA funding from cooperative agreement 80NSSC24M0035. N.F.\ acknowledges financial support from UNAM-DGAPA-PAPIIT through grant IN112525.} 

{Based on observations obtained with MegaPrime/MegaCam, a joint project of CFHT and CEA/DAPNIA, at the Canada-France-Hawai`i Telescope, which is operated by the National Research Council of Canada, the Institut National des Sciences de l'Univers of the Centre National de la Recherche Scientifique of France, and the University of Hawai`i (program 25AH32, PI: R.~Wainscoat); on data collected at the Subaru Telescope (program S24B-UH036-A, PI: J.~Kleyna) and obtained from the SMOKA \citep{Baba2002}, which is operated by the Astronomy Data Center, National Astronomical Observatory of Japan; and on observations collected at the European Southern Observatory under ESO programmes 114.27PZ.015 and 114.27PZ.016. We are honored and grateful for the opportunity of observing the Universe from Maunakea, which has cultural, historical, and natural significance in Hawai`i. This research used the facilities of the Canadian Astronomy Data Centre and data from the DESI Legacy Imaging Surveys (full acknowledgment: \url{https://www.legacysurvey.org/acknowledgment/}). This publication is based in part on proprietary Rubin Observatory Legacy Survey of Space and Time (LSST) data, and was prepared in accordance with the Rubin Observatory data rights and access policies. This material is based upon work supported in part by the National Science Foundation through Cooperative Agreements AST-1258333 and AST-2241526 and Cooperative Support Agreements AST-1202910 and 2211468 managed by the Association of Universities for Research in Astronomy (AURA), and the Department of Energy under Contract No.\ DE-AC02-76SF00515 with the SLAC National Accelerator Laboratory managed by Stanford University. Additional Rubin Observatory funding comes from private donations, grants to universities, and in-kind support from LSST-DA Institutional Members.}
\end{acknowledgments}

\facilities{Fermi (GBM, LAT), Swift (BAT, XRT, UVOT){, VLT (FORS2, X-shooter), CFHT (MegaCam), Subaru (HSC), Rubin:Simonyi (LSSTCam), Rubin:USDAC}}

\software{Gamma-ray Data Tools \citep{GDT}, \texttt{astropy}, \texttt{numpy}, \texttt{scipy}, \texttt{matplotlib}, \texttt{healpy}, \texttt{bilby} \citep{Ashton2019},
\texttt{dynesty} \citep{Speagle2020}{, \texttt{XSPEC}, \texttt{lenstronomy} \citep{Birrer2018,Birrer2021}, \texttt{emcee} \citep{ForemanMackey2013}}}

\clearpage
\appendix
{\section{Additional lightcurves} \label{app:multires}\label{app:fits}\label{app:ctimetop}
Figure~\ref{fig:ccf} shows the comparison of Figure~\ref{fig:match} at 64 and 128~ms (Table~\ref{tab:ccf} and Section~\ref{sec:bcat}). Figure~\ref{fig:ctimetop} shows the bursts that come closest to \grbA{} in the energy-resolved test of Section~\ref{sec:chance}.} {Figure~\ref{fig:ampbench} shows the photon-flux pulse fit (Section~\ref{sec:bayes}).}

{\begin{figure}
\plotone{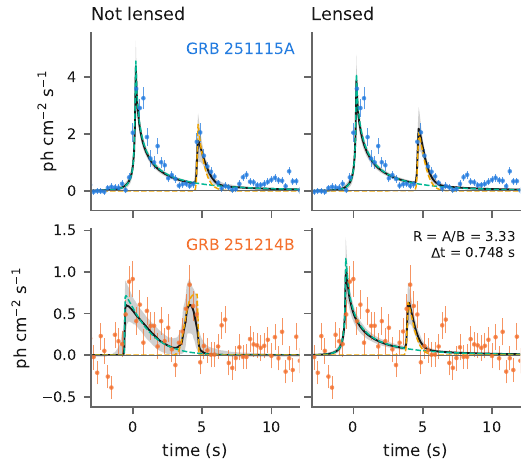}
\caption{{The photon-flux pulse fit}: photon-flux ( 50--300~keV) lightcurves of \grbA{} (top) and \grbB{}
(bottom), fitted with two N96 pulses. Left: the bursts fitted independently. Right: the
lensed model, one set of pulses for both bursts.  $\ln{\rm BF}=+7.4$; $r=3.33^{+0.52}_{-0.42}$, $\Delta t=0.748^{+0.022}_{-0.026}$~s. \label{fig:ampbench}}
\end{figure}}

\begin{figure*}
\plotone{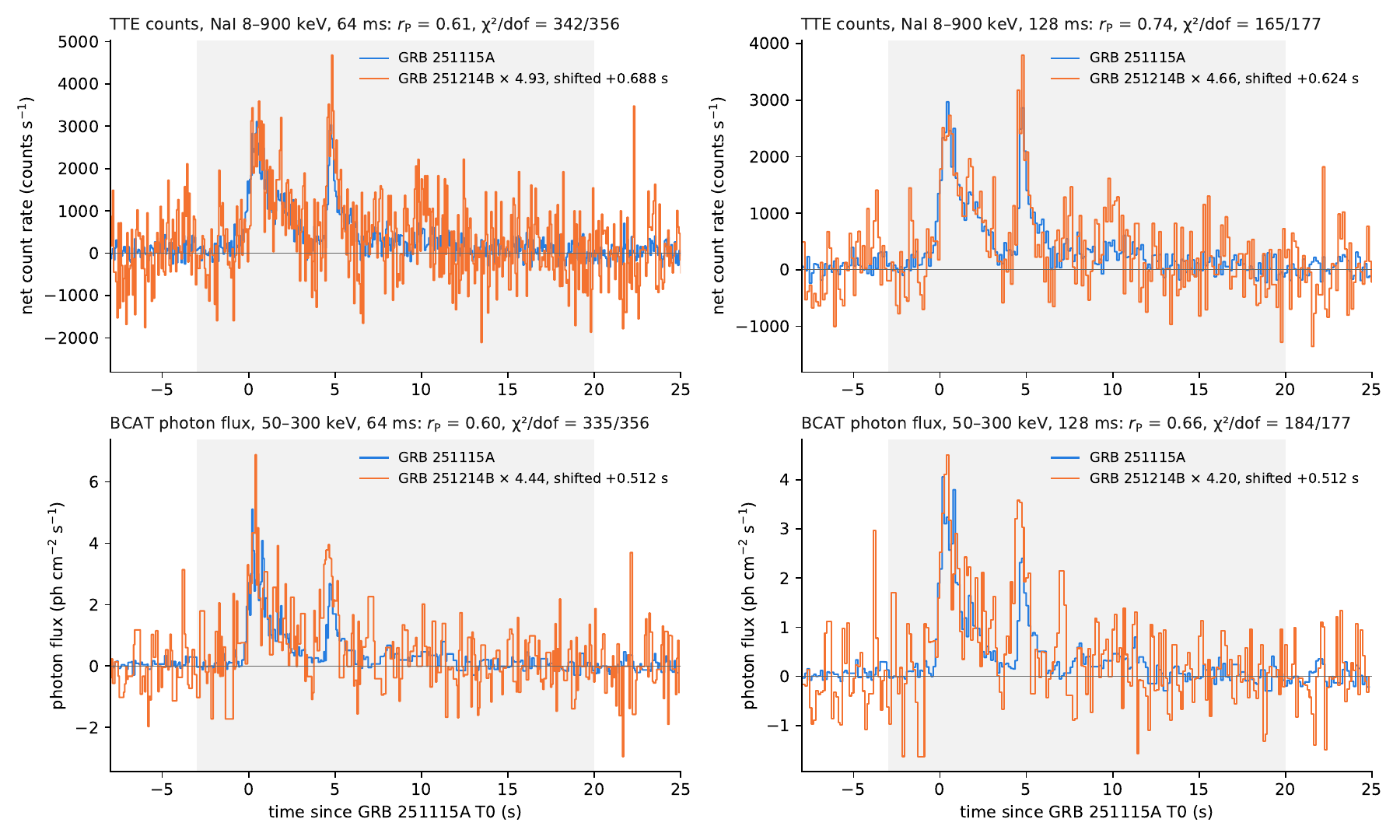}
\caption{As Figure~\ref{fig:match}, at 64~ms (left) and 128~ms (right). Top: background-subtracted NaI 8--900~keV
count rates; bottom: burst-catalog photon flux in 50--300~keV. \grbB{} (orange) is shifted by the best lag{ (maximum correlation; Table~\ref{tab:ccf})} and
multiplied by the fitted ratio. Shading marks the fit window. \label{fig:ccf}}
\end{figure*}

\begin{figure*}
\plotone{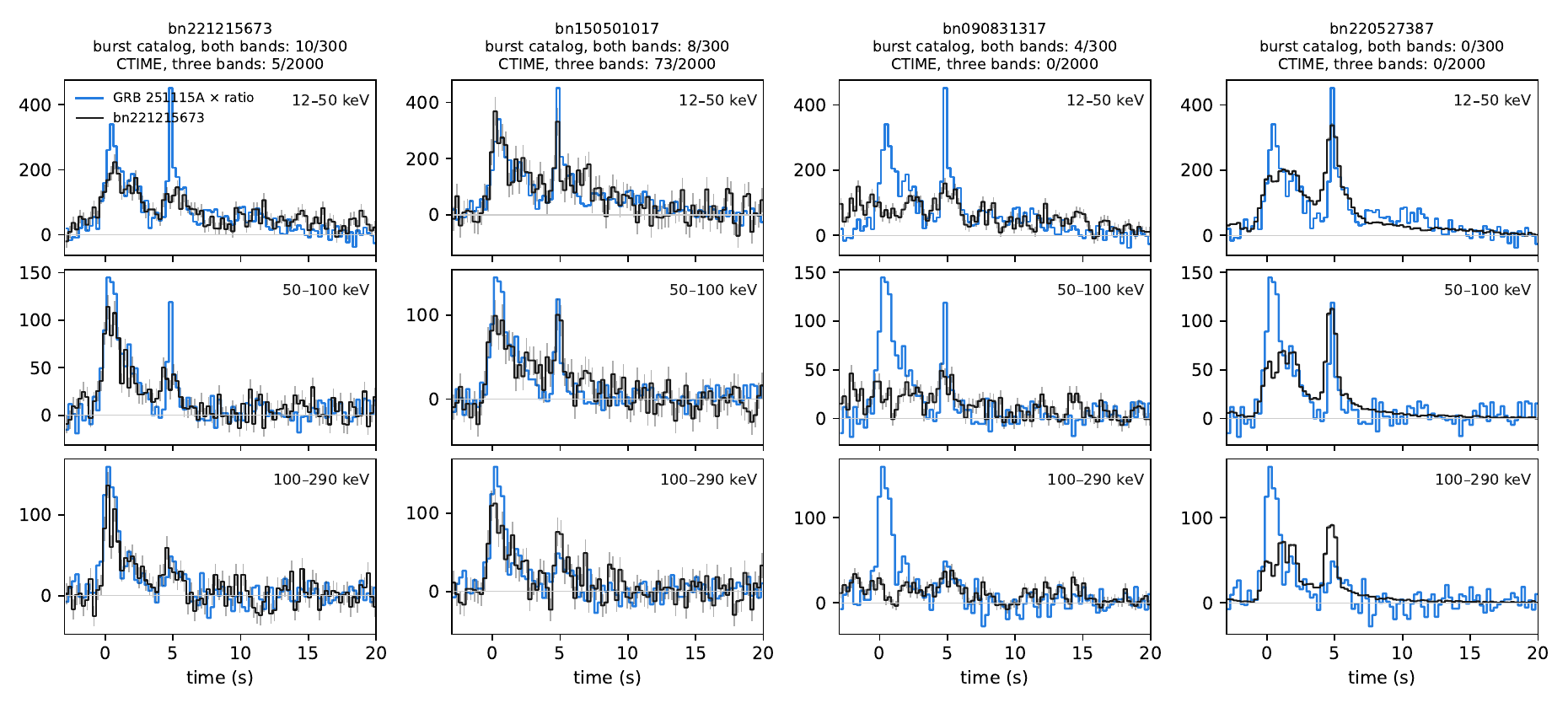}
\caption{{The closest unrelated matches in the energy-resolved test (black; scaled to \grbB{} in each band, before
the noise), with \grbA{} multiplied by the count ratio of the pair (blue): the three bursts that pass the photon-flux
test in both bands most often, and bn220527387, which never passes it with \grbA{} as the template but is the only
burst that passes in both bands when \grbB{} is the template and the population is scaled to \grbA{} (10 of 300
realizations). Titles give the number of realizations that pass each test.} {The other three bursts lie $65^\circ$--$138^\circ$
from the LAT position of \grbA{}. bn220527387 lies 
$8.6^\circ$ from \grbA{}, far outside of their localization uncertainties. All four are unrelated sources.} \label{fig:ctimetop}}
\end{figure*}

{\section{Redshift of the source} \label{app:redshift}
Figure~\ref{fig:zsum} shows the redshift estimates of the source from the prompt emission (Section~\ref{sec:z}).}

{\begin{figure}
\plotone{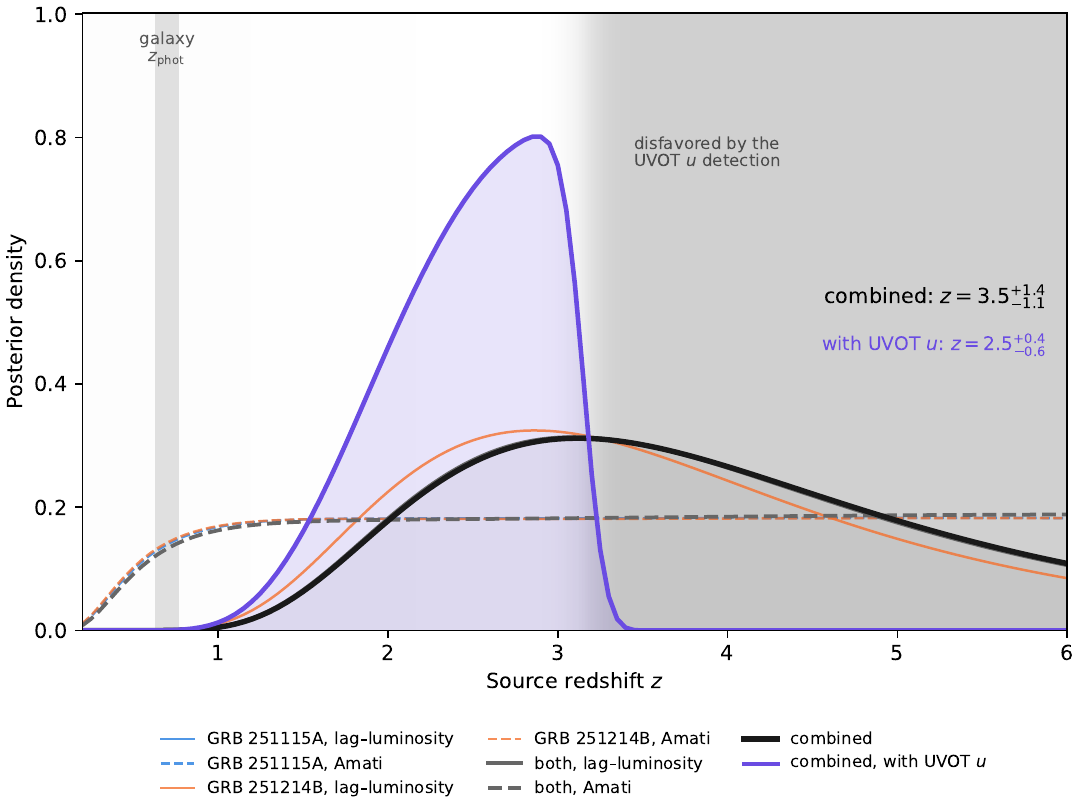}
\caption{Redshift of the source from the prompt emission. Thin lines: lag--luminosity relation of the
\citet{Norris2000} form (solid) and \citet{Amati2006} relation (dashed) for \grbA{} (blue) and \grbB{} (orange), each
divided by the magnification of its image from the lens fit; gray: both images fitted together, per relation; black:
both relations combined; purple: combined with the likelihood of the UVOT $u$-band detection of the afterglow
(gray shading: the region it disfavors, darker where the likelihood is lower). Flat prior on $0.2<z<6$. Gray band: photometric redshift of the galaxy. \label{fig:zsum}}
\end{figure}}

\bibliography{refs}{}

\begin{thebibliography}{}
\expandafter\ifx\csname natexlab\endcsname\relax\def\natexlab#1{#1}\fi
\providecommand{\url}[1]{\href{#1}{#1}}
\providecommand{\dodoi}[1]{doi:~\href{http://doi.org/#1}{\nolinkurl{#1}}}
\providecommand{\doeprint}[1]{\href{http://ascl.net/#1}{\nolinkurl{http://ascl.net/#1}}}
\providecommand{\doarXiv}[1]{\href{https://arxiv.org/abs/#1}{\nolinkurl{https://arxiv.org/abs/#1}}}

\bibitem[{B. {Ahlgren} \& J. {Larsson}(2020){Ahlgren} \&
  {Larsson}}]{Ahlgren2020}
{Ahlgren}, B., \& {Larsson}, J. 2020, \bibinfo{title}{A Search for Lensed
  Gamma-Ray Bursts in 11 yr of Observations by Fermi GBM,} ApJ, 897, 178

\bibitem[{L. {Amati}(2006){Amati}}]{Amati2006}
{Amati}, L. 2006, \bibinfo{title}{The E$_{p,i}$-E$_{iso}$ correlation in
  gamma-ray bursts: updated observational status, re-analysis and main
  implications,} \mnras, 372, 233

\bibitem[{G. {Ashton} {et~al.}(2019){Ashton}, {H{\"u}bner}, {Lasky},
  {et~al.}}]{Ashton2019}
{Ashton}, G., {H{\"u}bner}, M., {Lasky}, P.~D., {et~al.} 2019,
  \bibinfo{title}{BILBY: A User-friendly Bayesian Inference Library for
  Gravitational-wave Astronomy,} ApJS, 241, 27

\bibitem[{H. {Baba} {et~al.}(2002){Baba}, {Yasuda}, {Ichikawa}, {Yagi},
  {et~al.}}]{Baba2002}
{Baba}, H., {Yasuda}, N., {Ichikawa}, S.-I., {Yagi}, M., {et~al.} 2002,
  \bibinfo{title}{{Development of the Subaru-Mitaka-Okayama-Kiso Archive
  System},} in Astronomical Society of the Pacific Conference Series, Vol. 281,
  Astronomical Data Analysis Software and Systems XI, ed. D.~A. {Bohlender},
  D.~{Durand}, \& T.~H. {Handley}, 298

\bibitem[{S. {Bala} {et~al.}(2026){Bala}, {Veres}, {Goldstein}, {Sonawane},
  {Samanta}, \& {Iyyani}}]{Bala2026}
{Bala}, S., {Veres}, P., {Goldstein}, A., {et~al.} 2026,
  \bibinfo{title}{{Fastest or Significant: A Systematic Framework for
  Validating Global Minimum Variability Timescale Measurements of Gamma-ray
  Bursts},} \apj, \dodoi{10.3847/1538-4357/ae3d31}

\bibitem[{S. {Birrer} \& A. {Amara}(2018){Birrer} \& {Amara}}]{Birrer2018}
{Birrer}, S., \& {Amara}, A. 2018, \bibinfo{title}{lenstronomy: Multi-purpose
  gravitational lens modelling software package,} Physics of the Dark Universe,
  22, 189

\bibitem[{S. {Birrer} {et~al.}(2021){Birrer} {et~al.}}]{Birrer2021}
{Birrer}, S., {et~al.} 2021, \bibinfo{title}{lenstronomy II: A gravitational
  lensing software ecosystem,} The Journal of Open Source Software, 6, 3283

\bibitem[{L. {Blackburn} {et~al.}(2015){Blackburn}, {Briggs}, {Camp},
  {et~al.}}]{Blackburn2015}
{Blackburn}, L., {Briggs}, M.~S., {Camp}, J., {et~al.} 2015,
  \bibinfo{title}{High-energy Electromagnetic Offline Follow-up of LIGO-Virgo
  Gravitational-wave Binary Coalescence Candidate Events,} \apjs, 217, 8,
  \dodoi{10.1088/0067-0049/217/1/8}

\bibitem[{J.~S. {Bloom}(2022){Bloom}}]{Bloom2022}
{Bloom}, J.~S. 2022, \bibinfo{title}{Testing a Galactic Lensing Hypothesis with
  the Prompt Emission of GRB 221009A,} Research Notes of the American
  Astronomical Society, 6, 220, \dodoi{10.3847/2515-5172/ac9b5a}

\bibitem[{C. {Buccellato}(2026){Buccellato}}]{skydex508}
{Buccellato}, C. 2026, GRB 251115A / GRB 251214B: candidate multi-day
  galaxy-scale lensed GRB pair,, \url{https://skydex.org/pr/508}

\bibitem[{C. {Buccellato} {et~al.}(2026){Buccellato}, {Guillochon}, {Bloom},
  {Wolk}, \& {Mathur}}]{Buccellato2026}
{Buccellato}, C., {Guillochon}, J., {Bloom}, J.~S., {Wolk}, J., \& {Mathur}, V.
  2026, GRB 251115A and GRB 251214B: A Candidate Pair of Gravitationally Lensed
  Gamma-Ray Bursts 29.2 Days Apart,, Valency Hub,
  \url{https://hub.valency.io/works/W_nfkk3krz}

\bibitem[{D.~N. {Burrows} {et~al.}(2025){Burrows}, {Osborne}, {Page}, {Brivio},
  {D'Ai}, {Campana}, {Lanava}, {Dichiara}, \& {Evans}}]{GCN43112}
{Burrows}, D.~N., {Osborne}, J.~P., {Page}, K.~L., {et~al.} 2025,
  \bibinfo{title}{{GRB 251214B: Swift-XRT refined Analysis},} GRB Coordinates
  Network, 43112.
\newblock \url{https://gcn.nasa.gov/circulars/43112}

\bibitem[{K. {Chang} \& S. {Refsdal}(1979){Chang} \&
  {Refsdal}}]{ChangRefsdal1979}
{Chang}, K., \& {Refsdal}, S. 1979, \bibinfo{title}{Flux variations of QSO
  0957+561 A, B and image splitting by stars near the light path,} Nature, 282,
  561

\bibitem[{M. {Daf{\v c}{\'\i}kov{\'a}} \& C. {Meegan}(2025){Daf{\v
  c}{\'\i}kov{\'a}} \& {Meegan}}]{GCN43120}
{Daf{\v c}{\'\i}kov{\'a}}, M., \& {Meegan}, C. 2025, GRB 251214B: Fermi GBM
  Observation,, GCN Circular 43120

\bibitem[{A. {de Ugarte Postigo} {et~al.}(2025){de Ugarte Postigo}
  {et~al.}}]{GCN43131}
{de Ugarte Postigo}, A., {et~al.} 2025, GRB 251214B: VLT/X-shooter
  observations,, GCN Circular 43131

\bibitem[{J. {DeLaunay} {et~al.}(2025){DeLaunay} {et~al.}}]{GCN42726}
{DeLaunay}, J., {et~al.} 2025, GRB 251116C: Swift/BAT arcminute localization of
  a burst,, GCN Circular 42726

\bibitem[{S. {Dhawan} {et~al.}(2020){Dhawan} {et~al.}}]{Dhawan2020}
{Dhawan}, S., {et~al.} 2020, \bibinfo{title}{Magnification, dust, and
  time-delay constraints from the first resolved strongly lensed Type Ia
  supernova iPTF16geu,} \mnras, 491, 2639

\bibitem[{B. {Diemer} \& M. {Joyce}(2019){Diemer} \& {Joyce}}]{Diemer2019}
{Diemer}, B., \& {Joyce}, M. 2019, \bibinfo{title}{{An Accurate Physical Model
  for Halo Concentrations},} \apj, 871, 168, \dodoi{10.3847/1538-4357/aafad6}

\bibitem[{P.~A. {Evans} {et~al.}(2007){Evans}, {Beardmore}, {Page},
  {et~al.}}]{Evans2007}
{Evans}, P.~A., {Beardmore}, A.~P., {Page}, K.~L., {et~al.} 2007,
  \bibinfo{title}{An online repository of Swift/XRT light curves of
  {$\gamma$}-ray bursts,} \aap, 469, 379, \dodoi{10.1051/0004-6361:20077530}

\bibitem[{P.~A. {Evans} {et~al.}(2009){Evans}, {Beardmore}, {Page},
  {et~al.}}]{Evans2009}
{Evans}, P.~A., {Beardmore}, A.~P., {Page}, K.~L., {et~al.} 2009,
  \bibinfo{title}{Methods and results of an automatic analysis of a complete
  sample of Swift-XRT observations of GRBs,} \mnras, 397, 1177,
  \dodoi{10.1111/j.1365-2966.2009.14913.x}

\bibitem[{P.~A. {Evans} {et~al.}(2025){Evans} {et~al.}}]{GCN42733}
{Evans}, P.~A., {et~al.} 2025, GRB 251115A: Swift-XRT observations,, GCN
  Circular 42733

\bibitem[{E.~E. {Falco} {et~al.}(1985){Falco}, {Gorenstein}, \&
  {Shapiro}}]{Falco1985}
{Falco}, E.~E., {Gorenstein}, M.~V., \& {Shapiro}, I.~I. 1985,
  \bibinfo{title}{On model-dependent bounds on H0 from gravitational images:
  application to Q0957+561 A, B,} ApJL, 289, L1

\bibitem[{Fermi GBM Team(2025{\natexlab{a}})}]{GCN42692}
Fermi GBM Team. 2025{\natexlab{a}}, GRB 251115A: Fermi GBM Final Real-time
  Localization,, GCN Circular 42692

\bibitem[{Fermi GBM Team(2025{\natexlab{b}})}]{GCN43088}
Fermi GBM Team. 2025{\natexlab{b}}, GRB 251214B: Fermi GBM Final Real-time
  Localization,, GCN Circular 43088

\bibitem[{Fermi GBM Team(2025{\natexlab{c}})}]{GCN43003}
Fermi GBM Team. 2025{\natexlab{c}}, GRB 251126B: Fermi GBM Final Localization,,
  GCN Circular 43003

\bibitem[{D. {Foreman-Mackey} {et~al.}(2013){Foreman-Mackey}, {Hogg}, {Lang},
  \& {Goodman}}]{ForemanMackey2013}
{Foreman-Mackey}, D., {Hogg}, D.~W., {Lang}, D., \& {Goodman}, J. 2013,
  \bibinfo{title}{emcee: The MCMC Hammer,} PASP, 125, 306,
  \dodoi{10.1086/670067}

\bibitem[{S.~Y. {Fu} {et~al.}(2025){Fu} {et~al.}}]{GCN43097}
{Fu}, S.~Y., {et~al.} 2025, GRB 251214B: Xinglong-2.16m optical observation,,
  GCN Circular 43097

\bibitem[{H. {Gao} {et~al.}(2015){Gao}, {Wu}, \& {M{\'e}sz{\'a}ros}}]{Gao2015}
{Gao}, H., {Wu}, X.-F., \& {M{\'e}sz{\'a}ros}, P. 2015, \bibinfo{title}{Cosmic
  transients test Einstein's equivalence principle out to GeV energies,} ApJ,
  810, 121, \dodoi{10.1088/0004-637X/810/2/121}

\bibitem[{A. {Goldstein} {et~al.}(2019){Goldstein}, {Hamburg}, {Wood},
  {et~al.}}]{Goldstein2019}
{Goldstein}, A., {Hamburg}, R., {Wood}, J., {et~al.} 2019, Updates to the Fermi
  GBM Targeted Sub-threshold Search in Preparation for the Third Observing Run
  of LIGO/Virgo, \doarXiv{1903.12597}

\bibitem[{A. {Goldstein} {et~al.}(2024){Goldstein} {et~al.}}]{GDT}
{Goldstein}, A., {et~al.} 2024, The Gamma-ray Data Tools,,
  \url{https://github.com/USRA-STI/gdt-fermi}

\bibitem[{V.~Z. {Golkhou} \& N.~R. {Butler}(2014){Golkhou} \&
  {Butler}}]{Golkhou2014}
{Golkhou}, V.~Z., \& {Butler}, N.~R. 2014, \bibinfo{title}{{Uncovering the
  Intrinsic Variability of Gamma-Ray Bursts},} \apj, 787, 90,
  \dodoi{10.1088/0004-637X/787/1/90}

\bibitem[{V.~Z. {Golkhou} {et~al.}(2015){Golkhou}, {Butler}, \&
  {Littlejohns}}]{Golkhou2015}
{Golkhou}, V.~Z., {Butler}, N.~R., \& {Littlejohns}, O.~M. 2015,
  \bibinfo{title}{{The Energy Dependence of GRB Minimum Variability
  Timescales},} \apj, 811, 93, \dodoi{10.1088/0004-637X/811/2/93}

\bibitem[{J. {Goodman} \& J. {Weare}(2010){Goodman} \&
  {Weare}}]{GoodmanWeare2010}
{Goodman}, J., \& {Weare}, J. 2010, \bibinfo{title}{{Ensemble samplers with
  affine invariance},} Communications in Applied Mathematics and Computational
  Science, 5, 65, \dodoi{10.2140/camcos.2010.5.65}

\bibitem[{O.~A. {Gress} {et~al.}(2025){Gress} {et~al.}}]{GCN43095}
{Gress}, O.~A., {et~al.} 2025, GRB 251214B: MASTER optical afterglow
  detection,, GCN Circular 43095

\bibitem[{A. {Gupta} {et~al.}(2025){Gupta} {et~al.}}]{GCN43100}
{Gupta}, A., {et~al.} 2025, GRB 251214B: 1.3m DFOT optical detection,, GCN
  Circular 43100

\bibitem[{R. {Gupta} {et~al.}(2025){Gupta} {et~al.}}]{GCN43129}
{Gupta}, R., {et~al.} 2025, GRB 251214B: Swift-BAT refined analysis,, GCN
  Circular 43129

\bibitem[{A. {Holzmann Airasca} {et~al.}(2025){Holzmann Airasca}
  {et~al.}}]{GCN42696}
{Holzmann Airasca}, A., {et~al.} 2025, GRB 251115A: Fermi-LAT detection,, GCN
  Circular 42696

\bibitem[{K. {Hurley} {et~al.}(2019){Hurley}, {Tsvetkova}, {Svinkin},
  {et~al.}}]{Hurley2019}
{Hurley}, K., {Tsvetkova}, A.~E., {Svinkin}, D.~S., {et~al.} 2019,
  \bibinfo{title}{A Search for Gravitationally Lensed Gamma-Ray Bursts in the
  Data of the Interplanetary Network and Konus-Wind,} ApJ, 871, 121

\bibitem[{A. {Jameson} {et~al.}(2025){Jameson} {et~al.}}]{GCN42792}
{Jameson}, A., {et~al.} 2025, GRB 251115A: Fermi GBM Observation,, GCN Circular
  42792

\bibitem[{Z. {Kang} {et~al.}(2025){Kang} {et~al.}}]{GCN43093}
{Kang}, Z., {et~al.} 2025, GRB 251214B: SVOM/C-GFT optical observations,, GCN
  Circular 43093

\bibitem[{R.~E. {Kass} \& A.~E. {Raftery}(1995){Kass} \&
  {Raftery}}]{KassRaftery1995}
{Kass}, R.~E., \& {Raftery}, A.~E. 1995, \bibinfo{title}{Bayes Factors,}
  Journal of the American Statistical Association, 90, 773

\bibitem[{P.~L. {Kelly} {et~al.}(2023){Kelly} {et~al.}}]{Kelly2023}
{Kelly}, P.~L., {et~al.} 2023, \bibinfo{title}{Constraints on the Hubble
  constant from supernova Refsdal's reappearance,} Science, 380, eabh1322

\bibitem[{D. {Kocevski} {et~al.}(2018){Kocevski}, {Burns}, {Goldstein},
  {et~al.}}]{Kocevski2018}
{Kocevski}, D., {Burns}, E., {Goldstein}, A., {et~al.} 2018,
  \bibinfo{title}{Analysis of Sub-threshold Short Gamma-Ray Bursts in Fermi GBM
  Data,} \apj, 862, 152, \dodoi{10.3847/1538-4357/aacb7b}

\bibitem[{N.~P.~M. {Kuin} \& R. {Eyles-Ferris}(2025){Kuin} \&
  {Eyles-Ferris}}]{GCN43105}
{Kuin}, N.~P.~M., \& {Eyles-Ferris}, R. 2025, GRB 251214B: Swift/UVOT
  Detection,, GCN Circular 43105

\bibitem[{A.~J. {Levan} {et~al.}(2025){Levan}, {Gompertz}, {Smith}, {Ravasio},
  {Lamb}, \& {Tanvir}}]{Levan2025}
{Levan}, A.~J., {Gompertz}, B.~P., {Smith}, G.~P., {et~al.} 2025,
  \bibinfo{title}{Gravitational Lensing in gamma-ray bursts,} arXiv e-prints

\bibitem[{ {LHAASO Collaboration}(2024){LHAASO Collaboration}}]{LHAASO2024}
{LHAASO Collaboration}. 2024, \bibinfo{title}{Stringent tests of Lorentz
  invariance violation from LHAASO observations of GRB 221009A,} PhRvL, 133,
  071501, \dodoi{10.1103/PhysRevLett.133.071501}

\bibitem[{A. {Lien} {et~al.}(2016){Lien}, {Sakamoto}, {Barthelmy},
  {et~al.}}]{Lien2016}
{Lien}, A., {Sakamoto}, T., {Barthelmy}, S.~D., {et~al.} 2016,
  \bibinfo{title}{{The Third Swift Burst Alert Telescope Gamma-Ray Burst
  Catalog},} \apj, 829, 7, \dodoi{10.3847/0004-637X/829/1/7}

\bibitem[{W. {Lin} {et~al.}(2025){Lin} {et~al.}}]{GCN43134}
{Lin}, W., {et~al.} 2025, GRB 251214B: 1.6m Mephisto observations with newly
  installed mosaic cameras,, GCN Circular 43134

\bibitem[{V. {Lipunov} {et~al.}(2025){Lipunov} {et~al.}}]{GCN42694}
{Lipunov}, V., {et~al.} 2025, Fermi GRB 251115A: Global MASTER-Net observations
  report,, GCN Circular 42694

\bibitem[{A. {Loeb} \& R. {Perna}(1998){Loeb} \& {Perna}}]{LoebPerna1998}
{Loeb}, A., \& {Perna}, R. 1998, \bibinfo{title}{{Microlensing of Gamma-Ray
  Burst Afterglows},} \apj, 495, 597, \dodoi{10.1086/305337}

\bibitem[{X.-H. {Luo} {et~al.}(2025){Luo}, {Wang}, \& {Xiong}}]{GCN43113}
{Luo}, X.-H., {Wang}, C.-W., \& {Xiong}, S.-L. 2025, GRB 251214B: GECAM-B
  observation of a long burst,, GCN Circular 43113

\bibitem[{P. {Madau}(1995){Madau}}]{Madau1995}
{Madau}, P. 1995, \bibinfo{title}{Radiative transfer in a clumpy universe: the
  colors of high-redshift galaxies,} ApJ, 441, 18, \dodoi{10.1086/175332}

\bibitem[{S. {Mao}(1992){Mao}}]{Mao1992}
{Mao}, S. 1992, \bibinfo{title}{Gravitational Lensing of Gamma-Ray Bursts,}
  ApJL, 389, L41

\bibitem[{S. {Mao} \& P. {Schneider}(1998){Mao} \&
  {Schneider}}]{MaoSchneider1998}
{Mao}, S., \& {Schneider}, P. 1998, \bibinfo{title}{Evidence for substructure
  in lens galaxies?} MNRAS, 295, 587

\bibitem[{G.~F. {Marani} {et~al.}(1999){Marani}, {Nemiroff}, {Norris},
  {Hurley}, \& {Bonnell}}]{Marani1999}
{Marani}, G.~F., {Nemiroff}, R.~J., {Norris}, J.~P., {Hurley}, K., \&
  {Bonnell}, J.~T. 1999, \bibinfo{title}{Gravitationally Lensed Gamma-Ray
  Bursts as Probes of Dark Compact Objects,} ApJL, 512, L13

\bibitem[{B.~P. {Moster} {et~al.}(2013){Moster}, {Naab}, \&
  {White}}]{Moster2013}
{Moster}, B.~P., {Naab}, T., \& {White}, S.~D.~M. 2013,
  \bibinfo{title}{{Galactic star formation and accretion histories from
  matching galaxies to dark matter haloes},} \mnras, 428, 3121,
  \dodoi{10.1093/mnras/sts261}

\bibitem[{R.~J. {Nemiroff} {et~al.}(1994){Nemiroff}, {Wickramasinghe},
  {Norris}, {Kouveliotou}, {Fishman}, {Meegan}, {Wilson}, \&
  {Paciesas}}]{Nemiroff1994}
{Nemiroff}, R.~J., {Wickramasinghe}, W. A. D.~T., {Norris}, J.~P., {et~al.}
  1994, \bibinfo{title}{Null Result in Gamma-Ray Burst Lensed Echo Search,}
  ApJ, 432, 478

\bibitem[{J.~P. {Norris} {et~al.}(2005){Norris}, {Bonnell}, {Kazanas},
  {et~al.}}]{Norris2005}
{Norris}, J.~P., {Bonnell}, J.~T., {Kazanas}, D., {et~al.} 2005,
  \bibinfo{title}{Long-Lag, Wide-Pulse Gamma-Ray Bursts,} ApJ, 627, 324

\bibitem[{J.~P. {Norris} {et~al.}(2000){Norris}, {Marani}, \&
  {Bonnell}}]{Norris2000}
{Norris}, J.~P., {Marani}, G.~F., \& {Bonnell}, J.~T. 2000,
  \bibinfo{title}{{Connection between Energy-dependent Lags and Peak Luminosity
  in Gamma-Ray Bursts},} \apj, 534, 248, \dodoi{10.1086/308725}

\bibitem[{J.~P. {Norris} {et~al.}(1996){Norris}, {Nemiroff}, {Bonnell},
  {et~al.}}]{Norris1996}
{Norris}, J.~P., {Nemiroff}, R.~J., {Bonnell}, J.~T., {et~al.} 1996,
  \bibinfo{title}{Attributes of Pulses in Long Bright Gamma-Ray Bursts,} ApJ,
  459, 393

\bibitem[{ {NSF-DOE Vera C. Rubin Observatory}(2026){NSF-DOE Vera C. Rubin
  Observatory}}]{RubinDP2}
{NSF-DOE Vera C. Rubin Observatory}. 2026, Legacy Survey of Space and Time Data
  Preview 2,, \url{https://doi.org/10.71929/rubin/3382528}
  \dodoi{10.71929/rubin/3382528}

\bibitem[{A. {Nusser}(2016){Nusser}}]{Nusser2016}
{Nusser}, A. 2016, \bibinfo{title}{Testing Einstein's equivalence principle
  with fast radio bursts using the gravitational potential of the large-scale
  structure,} ApJL, 821, L2, \dodoi{10.3847/2041-8205/821/1/L2}

\bibitem[{M. {Oguri}(2019){Oguri}}]{Oguri2019}
{Oguri}, M. 2019, \bibinfo{title}{{Strong gravitational lensing of explosive
  transients},} Reports on Progress in Physics, 82, 126901,
  \dodoi{10.1088/1361-6633/ab4fc5}

\bibitem[{B. {Paczy{\'n}ski}(1986){Paczy{\'n}ski}}]{Paczynski1986}
{Paczy{\'n}ski}, B. 1986, \bibinfo{title}{Gamma-ray bursters at cosmological
  distances,} ApJL, 308, L43

\bibitem[{K.~L. {Page} {et~al.}(2025){Page} {et~al.}}]{GCN43089}
{Page}, K.~L., {et~al.} 2025, GRB 251214B: Swift detection of a burst with an
  optical counterpart,, GCN Circular 43089

\bibitem[{J. {Paynter} {et~al.}(2021){Paynter}, {Webster}, \&
  {Thrane}}]{Paynter2021}
{Paynter}, J., {Webster}, R., \& {Thrane}, E. 2021, \bibinfo{title}{Evidence
  for an intermediate-mass black hole from a gravitationally lensed gamma-ray
  burst,} Nature Astronomy, 5, 560

\bibitem[{Y.~C. {Pei}(1992){Pei}}]{Pei1992}
{Pei}, Y.~C. 1992, \bibinfo{title}{Interstellar dust from the Milky Way to the
  Magellanic Clouds,} ApJ, 395, 130, \dodoi{10.1086/171637}

\bibitem[{I. {P{\'e}rez-Fournon} {et~al.}(2025){P{\'e}rez-Fournon}
  {et~al.}}]{GCN43123}
{P{\'e}rez-Fournon}, I., {et~al.} 2025, GRB 251214B: LCO detection of the
  optical counterpart,, GCN Circular 43123

\bibitem[{R. {Perna} \& C.~R. {Keeton}(2009){Perna} \&
  {Keeton}}]{PernaKeeton2009}
{Perna}, R., \& {Keeton}, C.~R. 2009, \bibinfo{title}{Gravitational lensing of
  anisotropic sources,} MNRAS, 397, 1084.
\newblock \doarXiv{0904.3935}

\bibitem[{J.~D.~R. {Pierel} {et~al.}(2024){Pierel} {et~al.}}]{Pierel2024}
{Pierel}, J.~D.~R., {et~al.} 2024, \bibinfo{title}{JWST Photometric Time-delay
  and Magnification Measurements for the Triply Imaged Type Ia ``SN H0pe'' at z
  = 1.78,} \apj, 967, 50

\bibitem[{ {Planck Collaboration} {et~al.}(2020{\natexlab{a}}){Planck
  Collaboration}, {Aghanim}, {et~al.}}]{Planck2020VI}
{Planck Collaboration}, {Aghanim}, N., {et~al.} 2020{\natexlab{a}},
  \bibinfo{title}{Planck 2018 results. VI. Cosmological parameters,} A\&A, 641,
  A6, \dodoi{10.1051/0004-6361/201833910}

\bibitem[{ {Planck Collaboration} {et~al.}(2020{\natexlab{b}}){Planck
  Collaboration}, {Aghanim}, {et~al.}}]{Planck2020}
{Planck Collaboration}, {Aghanim}, N., {et~al.} 2020{\natexlab{b}},
  \bibinfo{title}{Planck 2018 results. I. Overview and the cosmological legacy
  of Planck,} A\&A, 641, A1, \dodoi{10.1051/0004-6361/201833880}

\bibitem[{S. {Refsdal}(1964){Refsdal}}]{Refsdal1964}
{Refsdal}, S. 1964, \bibinfo{title}{On the possibility of determining Hubble's
  parameter and the masses of galaxies from the gravitational lens effect,}
  MNRAS, 128, 307

\bibitem[{D. {Ryczanowski} {et~al.}(2026){Ryczanowski}, {Jones}, {Gompertz}, \&
  {Smith}}]{Ryczanowski2026}
{Ryczanowski}, D., {Jones}, B.~P., {Gompertz}, B.~P., \& {Smith}, G.~P. 2026,
  \bibinfo{title}{An archival search for gamma-ray bursts gravitationally
  lensed by galaxy clusters,} \mnras, 548, stag663,
  \dodoi{10.1093/mnras/stag663}

\bibitem[{J.~S. {Speagle}(2020){Speagle}}]{Speagle2020}
{Speagle}, J.~S. 2020, \bibinfo{title}{DYNESTY: a dynamic nested sampling
  package for estimating Bayesian posteriors and evidences,} MNRAS, 493, 3132

\bibitem[{E. {Thrane} \& C. {Talbot}(2019){Thrane} \& {Talbot}}]{Thrane2019}
{Thrane}, E., \& {Talbot}, C. 2019, \bibinfo{title}{An introduction to Bayesian
  inference in gravitational-wave astronomy,} PASA, 36, e010

\bibitem[{A. {Tohuvavohu} {et~al.}(2020){Tohuvavohu}, {Kennea}, {DeLaunay},
  {et~al.}}]{Tohuvavohu2020}
{Tohuvavohu}, A., {Kennea}, J.~A., {DeLaunay}, J., {et~al.} 2020,
  \bibinfo{title}{Gamma-Ray Urgent Archiver for Novel Opportunities (GUANO):
  Swift/BAT Event Data Dumps on Demand to Enable Sensitive Subthreshold GRB
  Searches,} ApJ, 900, 35

\bibitem[{T. {Treu} \& P.~J. {Marshall}(2016){Treu} \&
  {Marshall}}]{TreuMarshall2016}
{Treu}, T., \& {Marshall}, P.~J. 2016, \bibinfo{title}{Time delay cosmography,}
  A\&A Rev., 24, 11

\bibitem[{T.~N. {Ukwatta} {et~al.}(2010){Ukwatta}, {Stamatikos}, {Dhuga},
  {Sakamoto}, {Barthelmy}, {Eskandarian}, {Gehrels}, {Maximon}, {Norris}, \&
  {Parke}}]{Ukwatta2010}
{Ukwatta}, T.~N., {Stamatikos}, M., {Dhuga}, K.~S., {et~al.} 2010,
  \bibinfo{title}{{Spectral Lags and the Lag-Luminosity Relation: An
  Investigation with Swift BAT Gamma-ray Bursts},} \apj, 711, 1073,
  \dodoi{10.1088/0004-637X/711/2/1073}

\bibitem[{V. {Vasileiou} {et~al.}(2013){Vasileiou}, {Jacholkowska}, {Piron},
  {Bolmont}, {Couturier}, {Granot}, {Stecker}, {Cohen-Tanugi}, \&
  {Longo}}]{Vasileiou2013}
{Vasileiou}, V., {Jacholkowska}, A., {Piron}, F., {et~al.} 2013,
  \bibinfo{title}{Constraints on Lorentz invariance violation from Fermi-Large
  Area Telescope observations of gamma-ray bursts,} PhRvD, 87, 122001,
  \dodoi{10.1103/PhysRevD.87.122001}

\bibitem[{P. {Veres} {et~al.}(2009){Veres}, {Bagoly}, {Horv{\'a}th},
  {M{\'e}sz{\'a}ros}, \& {Bal{\'a}zs}}]{Veres2009}
{Veres}, P., {Bagoly}, Z., {Horv{\'a}th}, I., {M{\'e}sz{\'a}ros}, A., \&
  {Bal{\'a}zs}, L.~G. 2009, \bibinfo{title}{A search for gravitational lensing
  effects in Fermi {GRB} data,} in 2009 Fermi Symposium, eConf Proceedings
  C091122

\bibitem[{P. {Veres} {et~al.}(2021){Veres}, {Bhat}, {Fraija}, \&
  {Lesage}}]{Veres2021}
{Veres}, P., {Bhat}, N., {Fraija}, N., \& {Lesage}, S. 2021,
  \bibinfo{title}{Fermi-GBM Observations of GRB 210812A: Signatures of a
  Million Solar Mass Gravitational Lens,} ApJL, 921, L30

\bibitem[{ {@vibecadding}(2026){@vibecadding}}]{xpost}
{@vibecadding}. 2026, Post on X announcing the candidate lensed GRB pair GRB
  251115A / GRB 251214B,,
  \url{https://x.com/vibecadding/status/2131507876560830596}

\bibitem[{A.~A. {Volnova} {et~al.}(2025){Volnova} {et~al.}}]{GCN43124}
{Volnova}, A.~A., {et~al.} 2025, GRB 251214B: AbAO optical observations,, GCN
  Circular 43124

\bibitem[{A. {von Kienlin} {et~al.}(2020){von Kienlin}
  {et~al.}}]{vonKienlin2020}
{von Kienlin}, A., {et~al.} 2020, \bibinfo{title}{The Fourth Fermi-GBM
  Gamma-Ray Burst Catalog: A Decade of Data,} ApJ, 893, 46

\bibitem[{A.~M. {Watson} {et~al.}(2025){Watson} {et~al.}}]{GCN43103}
{Watson}, A.~M., {et~al.} 2025, GRB 251214B: COLIBR{\'I} observations of the
  afterglow,, GCN Circular 43103

\bibitem[{C.~M. {Will}(2014){Will}}]{Will2014}
{Will}, C.~M. 2014, \bibinfo{title}{The Confrontation between General
  Relativity and Experiment,} Living Reviews in Relativity, 17, 4,
  \dodoi{10.12942/lrr-2014-4}

\end{thebibliography}
\bibliographystyle{aasjournalv7}

\end{document}